\documentclass[12pt,a4paper]{article}
\usepackage[utf8]{inputenc}
\usepackage{amsmath,amssymb,amsfonts,amsthm,yhmath}
\usepackage{geometry}
\usepackage{longtable}
\usepackage{array}
\usepackage{mathrsfs,mathtools}
\usepackage{hyperref}
\usepackage{tikz-cd}
\usepackage{authblk} 
\usepackage{xcolor}

\newcommand{\xr}{x}

\newtheorem{theorem}{Theorem}[section]
\newtheorem{definition}[theorem]{Definition}
\newtheorem{lemma}[theorem]{Lemma}
\newtheorem{proposition}[theorem]{Proposition}
\newtheorem{corollary}[theorem]{Corollary}
\newtheorem{remark}[theorem]{Remark}
\newtheorem{example}[theorem]{Example}

\newif\iflagrangian
\lagrangianfalse

\newcommand{\R}{\mathbb{R}}

\let\dd\diff

\newcommand*{\liedv}[1]{\mathcal{L}_{#1}} 

\newcommand{\pder}[2]{ \frac{\partial #1}{\partial #2} }

\newcommand{\Sp}{\mathrm{Sp}}
\newcommand{\GL}{\mathrm{GL}}
\newcommand{\SL}{\mathrm{SL}}
\newcommand{\Or}{\mathrm{O}}
\newcommand{\Un}{\mathrm{U}}
\newcommand{\Id}{\mathrm{I}}
\newcommand{\gfrak}{\mathfrak{g}}
\newcommand{\spfrak}{\mathfrak{sp}}

\DeclareMathOperator{\Stab}{Stab}
\DeclareMathOperator{\Sym}{Sym}

\newcommand{\dbar}{{\mathchar'26\mkern-12mu\mathrm{d}}}

\title{Almost cosymplectic structures of higher order and dissipative dynamics with several clocks}
\author[1]{Jaime Bajo}
\author[2,3,4]{Manuel~de~León}
\author[5]{Asier~López-Gordón}
\author[6]{Xuefeng~Zhao}
\affil[1]{Department of Mathematics, ETH Z\"urich, Switzerland}
\affil[2]{Instituto de Ciencias Matemáticas (ICMAT-CSIC), Madrid, Spain}
\affil[3]{Real Academia de Ciencias Exactas, Físicas y Naturales de España, Madrid, Spain}
\affil[4]{Great Bay University, Dongguan, Guangdong, P.~R.~China}
\affil[5]{Faculty of Physics and Applied Informatics, University of Lodz, Poland}
\affil[6]{College of Mathematics, Jilin University, Changchun, P.~R.~China}

\date{}

\begin{document}
	\maketitle

\begin{abstract}
\noindent Contact and cocontact geometry describe dissipative and
time-dependent mechanical systems with a single action variable and a
single time. Many driven dissipative systems, however, involve several
control protocols or incommensurate forcings, and come in families
depending on conserved parameters. We study uniform
$m$-co-$q$-contact structures, a class of almost cosymplectic
structures of higher order given by a two-form $\omega$, $m$ closed
one-forms (clocks), and $q$ one-forms satisfying
$\dd\lambda_i=\omega$ (action variables); this class contains
contact, cocontact, and uniform $q$-contact geometry. We show that
additional action variables produce no new local dynamics: a uniform
$m$-co-$q$-contact Hamiltonian system is locally a $(q-1)$-parameter
family of single-action systems whose parameters are clocks with zero
rate, and the local real-valued parameters extend to global
real-valued first integrals precisely when the closed
forms $\lambda_i-\lambda_1$ are exact. We apply the
framework to driving protocols in the thermodynamics of small
systems, where each control parameter has its own clock and the work
splits canonically, and to parameter-dependent families of
dissipative systems. We also extend the Darboux theorem, describe the
induced Jacobi structure, characterize isotropic, coisotropic, and
Legendrian submanifolds, and identify these structures as
$G$-structures with constant intrinsic torsion, locally modeled on
$H_{2n+1}\times\mathbb R^{m+q-1}$, whose lattice quotients provide compact examples.
\end{abstract}


\section{Introduction}

Many dissipative systems of interest are driven by several external
protocols at once, such as the stiffness, the position, and the
temperature of an optical trap, or by several incommensurate periodic
forcings, and they often come in families depending on conserved
parameters. Contact geometry describes dissipation through a single
action variable
\cite{bravetti2017contact,BravettiCruzTapias2017,deLeon2019contact,deLeon2019review,gaset2020contact},
and cocontact geometry adds a single explicit time
\cite{deLeon2022cocontact}; they extend, respectively, the symplectic
description of autonomous Hamiltonian mechanics
\cite{arnold1988mathematical} and the cosymplectic description of
time-dependent Hamiltonian systems
\cite{Albert1989,CantrijnDeLeonLacomba1992,CappellettiMontano2013,deLeon2017cosymplectic}.
The $k$-contact and $k$-cocontact geometries
\cite{Gaset2020framework,Lucas,Rivas1} were designed for field
theories with $k$ independent variables, while uniform $q$-contact
structures \cite{blair2006darboux,finamore2024contact} carry several
action variables but no clocks. None of these settings directly
accommodates several independent clocks together with several action
variables in a Hamiltonian system with a scalar Hamiltonian.

Such situations are common. Nesterov's accelerated-gradient ODE
$\ddot x+\frac3t\dot x+\nabla f(x)=0$, $t>0$
\cite{SuBoydCandes2016}, is the cocontact Hamiltonian system on
$(0,\infty)\times T^*Q\times\mathbb R$ with
$H=\frac12|p|^2+f(q)+\frac3t\,s$, in line with the optimization
algorithms inspired by variational and dissipative geometry
\cite{Bravetti2019optimization,FrancaJordanVidal2021,WibisonoWilsonJordan2016}.
Dissipative systems driven by $m$ incommensurate periodic forcings are
the counterpart, with dissipation, of lifting time to a torus in the
theory of quasi-periodic oscillations \cite{NayfehMook1979}. In
stochastic thermodynamics, protocols involve several control
parameters \cite{Seifert2012}, and the energy balance splits into the
work supplied through each parameter \cite{Sekimoto2010} and the heat
released to the medium. Families of dissipative systems depending on
conserved parameters appear, for instance, with an uncertain damping
coefficient or with the relative phase of a biharmonic driving in the
ratchet effect. Further natural settings are contact and
port-thermodynamics
\cite{bravetti2018contact,vanderSchaftMaschke2018,royal}, electrical
circuits and control \cite{goto2016contact,ramirez2017partial},
infinite-horizon optimal control with discounting, whose
Hamilton--Jacobi--Bellman equation is of contact type
\cite{BardiCapuzzo1997}, and structure-preserving numerical
integration \cite{Vermeeren2019}.

In this paper we show that a natural class of almost cosymplectic
structures of higher order \cite{deLeonBajo2025thermodynamical}
provides such a framework. We consider a partially cosymplectic
structure $(\omega,\tau_1,\ldots,\tau_m,\lambda_1,\ldots,\lambda_q)$
of order $m+q$ on a $(2n+m+q)$-dimensional manifold, with $m\geq0$ and
$q\geq0$, such that
\[
\dd\tau_j=0,\qquad \dd\lambda_i=\omega,\qquad j=1,\ldots,m,\quad i=1,\ldots,q.
\]
We call this a \emph{uniform $m$-co-$q$-contact structure}. It recovers
uniform $q$-contact geometry when $m=0$ and cocontact geometry when
$m=q=1$. In Darboux coordinates, where $\tau_j=\dd t_j$ and
$\lambda_i=\dd s_i-\sum_a p_a\,\dd q^a$, the variables $t_j$ are
external clocks advancing at prescribed rates $a_j=\tau_j(X_H)$, the
variables $s_i$ are action variables, and the energy balance
$X_H(H)=-H\sum_iR_i(H)+\sum_ja_j\,R_{\tau_j}(H)$ separates dissipation
from the work done through each clock. The definition is intrinsic:
the closed forms $\tau_j$ need not be exact, which covers clocks on a
torus $\mathbb T^m$ and compact examples. The structures considered in
the paper are summarized in Table~\ref{tab:geometric-structures}.

\paragraph{Main contributions.}
\begin{enumerate}
\item[(i)] \emph{A unified framework with clocks.} Uniform
$m$-co-$q$-contact structures add to uniform $q$-contact geometry
$m$ closed one-forms that need not be exact. This covers cocontact
geometry, products with $\mathbb R^m$, and genuinely non-product
situations such as clocks on a torus $\mathbb T^m$. We extend the
Darboux theorem to this setting
(Theorem~\ref{thm:darboux}, which for $m\geq1$ and $q\geq1$ can also be
deduced from \cite{blair2006darboux}, see
Remark~\ref{rem:darboux_from_BDTK}), compute the
Schouten--Nijenhuis brackets of the associated bivector in terms
of the defining one-forms (Theorem~\ref{main1}), and obtain the
induced Jacobi structure explicitly
(Proposition~\ref{prop:jacobi_structure}). We
also characterize isotropic and Legendrian submanifolds by the
pullbacks of the structural forms, and coisotropic submanifolds
by the coisotropy of $TN\cap\xi$ in the symplectic distribution
$(\xi,\omega|_\xi)$ (Proposition~\ref{prop:coisotropic}).
\item[(ii)] \emph{Additional action variables carry no new local
dynamics.} For $q>1$, a uniform $m$-co-$q$-contact Hamiltonian
system is locally a $(q-1)$-parameter family of systems with a
single action variable, the parameters being clocks with zero rate
(Propositions~\ref{prop:parameter_families}
and~\ref{prop:frozen_clocks}). More precisely, for the scalar
Hamiltonian dynamics with prescribed clock rates, the closed forms
$\lambda_i-\lambda_1$ define an invariant foliation
$\mathcal K=\bigcap_{i=2}^q\ker(\lambda_i-\lambda_1)$
whose leaves carry uniform $m$-co-$1$-contact structures, and
the dynamics restricts to the Hamiltonian dynamics of the
restricted Hamiltonian (Proposition~\ref{Pro5} and
Corollary~\ref{cor:reduction_and_derivative_dependence}).
The foliation $\mathcal K$ is always defined, whereas the first
integrals $s_i-s_1$ extend globally exactly when
$\lambda_i-\lambda_1$ is exact. We also discuss non-constant clock
rates (Remark~\ref{rem:nonconstant_rates}) and vector-valued
Hamiltonians, for which the parameters $s_i-s_1$ are no longer
conserved but drift according to the differences of the
Hamiltonians (Remark~\ref{rem:vector_Hamiltonians}).
\item[(iii)] \emph{Constant intrinsic torsion and a Heisenberg-type
local model.} Uniform $m$-co-$q$-contact structures are the almost
cosymplectic structures with a specific constant intrinsic torsion,
locally modeled on the nilpotent Lie group
$H_{2n+1}\times\mathbb R^{m+q-1}$, where $H_{2n+1}$ is the
Heisenberg group (Theorem~\ref{thm:Glocalmodel}); for $k\geq2$,
uniform and standard (field-theoretic) $k$-contact structures are
different $G$-structures (Proposition~\ref{prop:Gksymplectic} and
Remark~\ref{rem:Guniform_vs_standard}). Along the way, we show that
almost cosymplectic structures of order $N$ on a
$(2n+N)$-dimensional manifold are exactly the
$\Sp(2n,\mathbb R)\times\{\Id_N\}$-structures, identify their
intrinsic torsion with the pair $(\dd\omega,(\dd\eta_A)_A)$
(Proposition~\ref{prop:Gtorsion}), and explain the change of forms
used in the reduction of the dynamics by a
$\GL(m+q,\mathbb R)$-regauging of the one-forms
(Proposition~\ref{prop:Gregauging}). We also compute the
structure groups of the associated Jacobi, $q$-general,
$k$-contact, and $k$-cocontact structures, and relate the reductions
to $\Un(n)\times\{\Id_N\}$ to Blair's metric $f$-structures with
complemented frames. Lattices in the nilpotent model provide
compact uniform $m$-co-$q$-contact manifolds (compact
nilmanifolds) on which the closed forms $\tau_j$ and
$\lambda_i-\lambda_1$ are not exact
(Remark~\ref{rem:uniformLocalHomogeneity}).
\item[(iv)] \emph{Applications.} The two kinds of additional one-forms
have a direct physical meaning: the closed forms $\tau_j$ model
driving protocols in the thermodynamics of small systems, with a
canonical splitting of the work among the control parameters
(Section~\ref{sec:protocols}), and the extra primitives
$\lambda_i$, $i\geq2$, model families of dissipative systems
depending on conserved parameters (Section~\ref{sec:parameters}).
\end{enumerate}

\paragraph{Relation to previous work.}
Almost cosymplectic structures of higher order were considered in
\cite{deLeonBajo2025thermodynamical} in connection with
thermodynamical systems. The relation between differential forms
and brackets of functions has been studied in several settings
encompassing contact and cosymplectic geometry: Jany\v{s}ka and
Modugno \cite{Janyska2009Brackets} developed a covariant and
contravariant description of generalized structures on
odd-dimensional manifolds, and de Le\'on, Gr\`acia,
Izquierdo-L\'opez, Mart\'inez-Mu\~noz, and Rivas
\cite{deLeon2026Poisson} obtained a general framework for
constructing Poisson and Jacobi structures from nondegenerate
two-covariant tensors, including criteria for almost cosymplectic
structures of higher order. The bivector studied in
Section~\ref{sec:dual} places the structures considered here within
that framework. The $q$-contact structures of
\cite{finamore2024contact,finamore2024quasiconformal} are defined by
one-forms whose exterior derivatives have a common kernel and are
nondegenerate on a common complementary distribution; the uniform
case, characterized by the equality of these exterior derivatives,
corresponds to the generalized $k$-contact structures considered by
Almeida \cite{almeida2018contact} in the study of contact Anosov
actions, and closely related structures were studied by Blair,
Di Terlizzi, and Konderak \cite{blair2006darboux}, who established a
Darboux theorem for generalized contact manifolds. The broader theory
of $k$-contact geometry includes Hamiltonian vector fields associated
with vector-valued Hamiltonians \cite{Gaset2020framework,Lucas}, and
its nonautonomous field-theoretic extension is $k$-cocontact
geometry \cite{Rivas1}.

Some of the ingredients used in this paper are thus already available
in the literature, and we build on them. The local normal form of
uniform $q$-contact structures goes back to Blair, Di Terlizzi, and
Konderak \cite{blair2006darboux} (see also
\cite[Prop.~2.20]{finamore2024contact}); the Hamiltonian vector
field associated with a scalar Hamiltonian on a uniform $q$-contact
manifold was introduced in \cite{zhao2026complete} (see also
\cite{deLeon2026geometric}); a general criterion for the bivector
of an almost cosymplectic structure of higher order to define a
Jacobi structure was obtained in \cite{deLeon2026Poisson}, of which
Proposition~\ref{prop:jacobi_structure} is a particular case; and the
$q$-contact Herglotz equations, together with their equivalence with
the Hamiltonian dynamics for $m=0$, were established in
\cite{leok2026noether}.

\begingroup
\small
\setlength{\tabcolsep}{4pt}
\renewcommand{\arraystretch}{1.25}

\begin{longtable}{@{}
    >{\raggedright\arraybackslash}p{0.24\textwidth}
    >{\raggedright\arraybackslash}p{0.27\textwidth}
    >{\raggedright\arraybackslash}p{0.45\textwidth}
    @{}}

\caption{Overview of the geometric structures considered
in this paper. Here $\omega$ denotes a $2$-form and $\lambda_i, \eta_i, \tau_i$ $1$-forms on a manifold $M$.}
\label{tab:geometric-structures}\\

\hline
\textbf{Structure}
&
\textbf{Defining data}
&
\textbf{Main conditions}
\\
\hline
\endfirsthead

\multicolumn{3}{c}{
    \tablename~\thetable\ (continued)
}\\
\hline
\textbf{Structure}
&
\textbf{Defining data}
&
\textbf{Main conditions}
\\
\hline
\endhead

\hline
\multicolumn{3}{r}{Continued on the next page}\\
\endfoot

\hline
\endlastfoot

Almost cosymplectic structure of order $q$
&
$\omega\in\Omega^2(M)$,
$\eta_1,\ldots,\eta_q\in\Omega^1(M)$
&
$\omega^n\wedge\eta_1\wedge\cdots\wedge\eta_q\neq0$\qquad
$\omega^{n+1}=0$\qquad\qquad
$\dim M=2n+q$
\\
\hline

Partially cosymplectic structure of order $q$
&
$\omega\in\Omega^2(M)$,
$\eta_1,\ldots,\eta_q\in\Omega^1(M)$
&
Almost cosymplectic and $\dd\omega=0$.
\\
\hline

Uniform $q$-contact structure
&
$\omega\in\Omega^2(M)$,
$\lambda_1,\ldots,\lambda_q\in\Omega^1(M)$
&
Almost cosymplectic and
$\dd\lambda_i=\omega\quad \forall\, i$
\\
\hline

Uniform $m$-co-$q$-contact structure
&
$\omega\in\Omega^2(M)$,
$\tau_1,\ldots,\tau_m,\lambda_1,\ldots,\lambda_q\in\Omega^1(M)$
&
Almost cosymplectic of order $m+q$
satisfying $\dd\tau_j=0$ and $\dd\lambda_i=\omega\quad \forall\, i,j$.
\\
\end{longtable}
\endgroup

\paragraph{Organization of the paper.}
Section~\ref{sec:almost_cosymplectic} recalls almost and partially
cosymplectic structures of higher order, computes the brackets of their
Reeb vector fields, introduces $q$-general structures and the uniform
subclass, and proves the Darboux theorem;
Section~\ref{subsec:generalized_cocontact} relates uniform structures
to $k$-contact and generalized $(m,k)$-cocontact structures
(Table~\ref{tab:geometric-structures-2}). Section~\ref{sec:dual}
develops the contravariant description through the bivector
$\Lambda$, computes its Schouten brackets with itself and with the
Reeb vector fields, and obtains the Jacobi structure in the uniform
case. Section~\ref{sec:submanifolds} characterizes isotropic,
coisotropic, and Legendrian submanifolds.
Section~\ref{sec:hamiltonian} studies Hamiltonian vector fields,
relates them to $k$-contact and Jacobi Hamiltonian vector fields,
proves the reduction to the leaves of the invariant foliation
$\mathcal K$, and discusses global first integrals, non-constant clock
rates, and vector-valued Hamiltonians.
Section~\ref{sec:applications} applies the framework to driving
protocols in the thermodynamics of small systems, where we derive the
first law with a canonical splitting of the work and a
Kelvin--Planck-type passivity inequality, and to parameter-dependent
families of dissipative systems, with examples including a colloidal
particle in a moving optical trap and the ratchet effect. Finally,
Section~\ref{sec:Gstructures} interprets all the structures of the
paper as $G$-structures, identifies the intrinsic torsion, shows that
uniform structures have constant intrinsic torsion and a
Heisenberg-type local model, and compares the uniform and
field-theoretic $k$-contact structures; Table~\ref{tab:Gstructures}
summarizes the results.

\section{Almost cosymplectic manifolds}\label{sec:almost_cosymplectic}

The specific conditions required to define an almost cosymplectic manifold of order $q$ are linear algebraic in nature and can be characterized by several equivalent statements, as the following proposition shows.

    \begin{proposition}\label{prop:equiavelent_defs_almost_cosymp}
Let $\omega$ be a $2$-form and let $\eta_1,\ldots,\eta_q$ be
$1$-forms on a $(2n+q)$-dimensional manifold $M$. The following
statements are equivalent:
\begin{enumerate}
    \item[$(1)$] $\omega^n\wedge\eta_1\wedge\cdots\wedge\eta_q$ is a
    volume form and $\omega^{n+1}=0$.

    \item[$(2)$]$
    \ker\omega\cap\ker\eta_1\cap\cdots\cap\ker\eta_q
    =\{0\}$ and $ \operatorname{rank}(\omega)=2n.
    $

    \item[$(3)$] The vector bundle morphism
    $\flat:TM\longrightarrow T^*M$ defined by
    \[
    \flat(v)=\iota_v\omega+
    \sum_{i=1}^q\eta_i(v)\eta_i
    \]
    is an isomorphism, and there exist vector fields
    $R_1,\ldots,R_q$ satisfying
    \[
    \eta_i(R_j)=\delta_{ij},
    \qquad
    \iota_{R_j}\omega=0,
    \qquad 1\leq i,j\leq q.
    \]

    \item[$(4)$] The cotangent bundle admits the Whitney sum decomposition
    \begin{equation}\label{eq:decomposition_cotangent}
    T^*M
    =
    \flat_\omega(TM)
    \oplus\langle\eta_1\rangle
    \oplus\cdots\oplus\langle\eta_q\rangle,
    \end{equation}
    where $\flat_\omega:TM\to T^*M$ is defined by
    $\flat_\omega(v)=\iota_v\omega$.
\end{enumerate}
\end{proposition}

\begin{proof}
We prove the equivalence of statements (1), (2), and (3), and then
establish the equivalence between (2) and (4).

\begin{itemize}
    \item[$(1)\Rightarrow(2).$]
    Since $\omega^n\wedge\eta_1\wedge\cdots\wedge\eta_q$ is a
    volume form, we have $\omega^n\neq0$. Together with
    $\omega^{n+1}=0$, this implies
    $\operatorname{rank}(\omega)=2n$.

    Let $v\in TM$ satisfy
    \[
    \iota_v\omega=0,
    \qquad
    \eta_i(v)=0,\quad i=1,\ldots,q.
    \]
    By the identity relating contraction and exterior products of forms,
    \[
    \begin{aligned}
    \iota_v\bigl(
    \omega^n\wedge\eta_1\wedge\cdots\wedge\eta_q
    \bigr)=0.
    \end{aligned}
    \]
    Since contraction with a volume form is injective on each
    tangent space, it follows that $v=0$. Hence
    \[
    \ker\omega\cap\bigcap_{i=1}^q\ker\eta_i=\{0\}.
    \]

    \item[$(2)\Rightarrow(3).$]
    Suppose that $\flat(v)=0$. Evaluating this $1$-form on $v$ gives
    \[
    0=\flat(v)(v)
    =\omega(v,v)+\sum_{i=1}^q\eta_i(v)^2
    =\sum_{i=1}^q\eta_i(v)^2.
    \]
    Therefore $\eta_i(v)=0$ for every $i$. The equation
    $\flat(v)=0$ then yields $\iota_v\omega=0$. By the first part of statement (2),
    we obtain $v=0$. Thus $\flat$ is injective and, since $TM$
    and $T^*M$ have the same rank, it is a vector bundle
    isomorphism.

    Set
    \[
    \mathcal R=\ker\omega,
    \qquad
    \xi=\bigcap_{i=1}^q\ker\eta_i.
    \]
    Since $\operatorname{rank}(\omega)=2n$, the distribution
    $\mathcal R$ has rank $q$. Since $\flat$ is an isomorphism, the restriction
    \[
    \flat|_{\mathcal R}:\mathcal R\longrightarrow \langle \eta_1,\ldots, \eta_q\rangle, \qquad
    v\longmapsto
    \sum_{i=1}^q\eta_i(v)\eta_i
    \]
    is injective. Since $\langle \eta_1,\ldots, \eta_q\rangle$ has rank at most $q$, this
    restriction is an isomorphism and the $1$-forms are linearly independent.

    Thus, taking $R_i=\flat|_{\mathcal{R}}^{-1}(\eta_i)$, $i=1,\ldots,q$, we conclude that $R_i=\flat^{-1}(\eta_i)$ and
    \[
    \eta_i(R_j)=\delta_{ij}, \qquad 
    \iota_{R_j}\omega=0.
    \]
    In particular, since $\flat|_\mathcal{R}$ is an isomorphism, $\mathcal{R}=\langle R_1,\ldots, R_q\rangle$.

    \item[$(3)\Rightarrow(1).$]
    Let
    \[
    \xi=\bigcap_{i=1}^q\ker\eta_i,
    \qquad
    \mathcal R=\operatorname{span}\{R_1,\ldots,R_q\}.
    \]
    The relations $\eta_i(R_j)=\delta_{ij}$ imply
    \[
    TM=\xi\oplus\mathcal R.
    \]
    Indeed, the vector fields $R_1,\ldots,R_q$ are pointwise
    linearly independent, $\xi\cap\mathcal R=\{0\}$ and $\xi$ has rank at least $2n$.

    We claim that $\omega|_\xi$ is nondegenerate. Let $v\in\xi$
    satisfy $\iota_v\omega|_\xi=0$. Since
    $\iota_{R_j}\omega=0$ for every $j$ and
    $TM=\xi\oplus\mathcal R$, it follows that
    $\iota_v\omega=0$ on all of $TM$. Furthermore,
    $\eta_i(v)=0$ for every $i$, so $\flat(v)=0$. Since $\flat$
    is an isomorphism, $v=0$.

    Thus $\omega|_\xi$ is a nondegenerate $2$-form on the
    $2n$-dimensional distribution $\xi$. Consequently,
    $\omega^n$ is nonzero on $\xi$, and since $\mathcal{R}\subset \mathrm{ker}(\omega)$,
    \[
    \omega^{n+1}=0.
    \]
    Since $\eta_1,\ldots,\eta_q$ restrict to the dual basis
    on $\mathcal R$ determined by $R_1,\ldots,R_q$, the form
    \[
    \omega^n\wedge\eta_1\wedge\cdots\wedge\eta_q
    \]
    is nowhere vanishing. Hence it is a volume form, proving
    statement (1).

    \item[$(2)\Leftrightarrow(4).$]
    Suppose first that statement (2) holds. By a standard linear algebra fact about $2$-forms, we have
    \[
    \operatorname{im}(\flat_\omega)
    =\operatorname{Ann}(\ker\omega),
    \]
    where $\operatorname{Ann}(\ker\omega)$ denotes the
    annihilator of $\ker\omega$ in $T^*M$.

    The condition
    \[
    \ker\omega\cap\bigcap_{i=1}^q\ker\eta_i=\{0\}
    \]
    implies that the restrictions of
    $\eta_1,\ldots,\eta_q$ to $\ker\omega$ form a basis of
    $(\ker\omega)^*$. Therefore,
    \[
    T^*M
    =
    \operatorname{Ann}(\ker\omega)
    \oplus\langle\eta_1\rangle
    \oplus\cdots\oplus\langle\eta_q\rangle,
    \]
    which is precisely statement (4).

    Conversely, suppose that the decomposition in statement (4)
    holds. Since $\dim M=2n+q$ and the last $q$ summands are
    linearly independent, we obtain
    \[
    \operatorname{rank}(\flat_\omega)=2n,
    \]
    and hence $\operatorname{rank}(\omega)=2n$.
    Moreover, using that  $\operatorname{im}(\flat_\omega)
    =\operatorname{Ann}(\ker\omega)$, the direct sum decomposition implies that the
    restrictions of $\eta_1,\ldots,\eta_q$ to $\ker\omega$
    are linearly independent. Since $\dim\ker\omega=q$, these
    restrictions form a basis of $(\ker\omega)^*$. It follows
    that
    \[
    \ker\omega\cap\bigcap_{i=1}^q\ker\eta_i=\{0\}.
    \]
    Thus statement (2) holds.
\end{itemize}
\end{proof}


\begin{definition}
Let $M$ be a $(2n+q)$-dimensional manifold, let $\omega$ be a
$2$-form on $M$, and let $\eta_1,\ldots,\eta_q$ be $1$-forms
on $M$. If the equivalent conditions of
Proposition~\ref{prop:equiavelent_defs_almost_cosymp} hold, then
the tuple $(\omega,\eta_1,\ldots,\eta_q)$ is called an
\emph{almost cosymplectic structure of order $q$} on $M$.\footnote{In
the Riemannian literature (see, e.g.,
\cite{GoldbergYano1969,Olszak1981}) the term \emph{almost
cosymplectic} is used for almost contact metric manifolds whose
fundamental $2$-form and $1$-form are closed. Here, following
\cite{deLeonBajo2025thermodynamical,deLeon2026Poisson}, no
closedness condition is imposed.} The vector field $R_i$ uniquely determined
by
\[
\flat(R_i)=\eta_i
\]
is called the \emph{$i$-th Reeb vector field}.

A \emph{partially cosymplectic structure of order $q$} on $M$ is an almost cosymplectic structure $(\omega,\eta_1,\ldots,\eta_q)$ of order $q$ such that $\omega$ is closed. An almost (respectively, partially) cosymplectic manifold of order
$q$ is a manifold endowed with an almost (respectively, partially)
cosymplectic structure of order $q$.
\end{definition}


The Reeb vector fields satisfy
\[
\eta_i(R_j)=\delta_{ij},
\qquad
\iota_{R_j}\omega=0,
\qquad
1\leq i,j\leq q.
\]

\begin{example}
Symplectic manifolds are precisely the partially cosymplectic
manifolds of order $0$. Co-orientable contact manifolds and
cosymplectic manifolds are examples of partially cosymplectic
manifolds of order $1$.

\end{example}

\begin{definition}
    Let $(M,\omega,\eta_1,\ldots,\eta_q)$ be an almost
    cosymplectic manifold of order $q$, and let
    $R_1,\ldots,R_q$ be its Reeb vector fields. The distributions
    \[
        \xi=\bigcap_{i=1}^q\ker\eta_i,
        \qquad
        \mathcal R=\operatorname{span}\{R_1,\ldots,R_q\}
    \]
    are called the \emph{horizontal distribution} and the
    \emph{vertical (or Reeb) distribution}, respectively.
\end{definition}

\begin{remark}\label{Genaral}
Whenever the equivalent conditions of
Proposition~\ref{prop:equiavelent_defs_almost_cosymp} hold, we have shown that
\[
\mathcal R
=
\ker\omega.
\]
We have also proven that 
\[
TM=\xi\oplus \mathcal{R}.
\]
\end{remark}

\begin{proposition}\label{prop:properties_Reebs}
Let $(M,\omega,\eta_1,\ldots,\eta_q)$ be a partially cosymplectic
manifold of order $q$, with Reeb vector fields
$R_1,\ldots,R_q$. Then
\begin{equation}\label{Rij}
[R_i,R_j]
=
-\sum_{k=1}^q \dd\eta_k(R_i,R_j)R_k,
\qquad 1\leq i,j\leq q.
\end{equation}
Consequently, $\mathcal R$ is involutive, and the Reeb vector fields
commute pairwise if and only if
    \begin{equation}\label{eq:vanishing}
       \dd\eta_k(R_i,R_j)=0,
        \qquad 1\leq i,j,k\leq q.
    \end{equation}
\end{proposition}

\begin{proof}
Recall that in a partially cosymplectic manifold of order $q$, $\dd\omega=0$. Since
$\iota_{R_i}\omega=0$, Cartan's formula gives
\[
\mathcal L_{R_i}\omega
=\dd(\iota_{R_i}\omega)+\iota_{R_i}\dd\omega=0.
\]
Using the identity
\[
\iota_{[R_i,R_j]}\omega
=
\mathcal L_{R_i}(\iota_{R_j}\omega)
-\iota_{R_j}(\mathcal L_{R_i}\omega),
\]
we obtain
\[
\iota_{[R_i,R_j]}\omega=0.
\]
Therefore,
\[
[R_i,R_j]\in\ker\omega
=\operatorname{span}\{R_1,\ldots,R_q\}.
\]

On the other hand, the defining identity for the exterior
derivative gives
\[
\begin{aligned}
\dd\eta_k(R_i,R_j)
&=R_i\bigl(\eta_k(R_j)\bigr)
-R_j\bigl(\eta_k(R_i)\bigr)
-\eta_k([R_i,R_j])\\
&=-\eta_k([R_i,R_j]),
\end{aligned}
\]
because $\eta_k(R_j)=\delta_{kj}$ is constant. Hence
\[
\eta_k([R_i,R_j])=-\dd\eta_k(R_i,R_j).
\]
Expanding $[R_i,R_j]$ in the frame
$R_1,\ldots,R_q$ of $\ker\omega$, whose dual coframe is given by $\eta_1,\ldots,\eta_q$, yields
\[
[R_i,R_j]
=
-\sum_{k=1}^q \dd\eta_k(R_i,R_j)R_k,
\]
as claimed.
\end{proof}




A more general type of geometric structure was introduced in
\cite{deLeon2026geometric}, as follows.

\begin{definition}[$q$-general manifolds]\label{def:qgeneral}
    Let $n,q$ be positive integers, and let $M$ be a
    $(2n+q)$-dimensional differentiable manifold. A
    \emph{$q$-general structure} on $M$ consists of a collection
    $\vec{\lambda}=(\lambda_1,\ldots,\lambda_q)$ of pointwise
    linearly independent, nowhere-vanishing $1$-forms, a
    collection $\vec{\omega}=(\Omega_1,\ldots,\Omega_n)$ of
    nowhere-vanishing $2$-forms, and a splitting
    \[
        TM=\mathcal R\oplus\xi
    \]
    of the tangent bundle, satisfying the following conditions:
    \begin{enumerate}
        \item[(i)] The distribution $\xi$ is given by
        \[
            \xi=\bigcap_{i=1}^q\ker\lambda_i.
        \]

        \item[(ii)] For every $j=1,\ldots,n$, the restriction
        $\Omega_j|_\xi$ is nondegenerate.

        \item[(iii)] For every $j=1,\ldots,n$,
        \[
            \ker\Omega_j=\mathcal R.
        \]
    \end{enumerate}
    A manifold endowed with a $q$-general structure is called
    a \emph{$q$-general manifold}.
\end{definition}

\begin{remark}
    Following \cite{deLeon2026geometric}, the number of
    $2$-forms in a $q$-general structure is taken equal to $n$,
    half the rank of the horizontal distribution $\xi$. This
    choice plays no role in what follows: all the statements
    below about $q$-general structures remain valid, with the
    same proofs, for an arbitrary finite family
    $\Omega_1,\ldots,\Omega_r$ satisfying conditions (ii) and
    (iii).
\end{remark}

\begin{remark}\label{rem:qgeneral_almost_cosymplectic}
    Every almost cosymplectic structure of order $q$ on a
    $(2n+q)$-dimensional manifold $M$ determines a natural
    associated $q$-general structure. Indeed, given
    $(\omega,\eta_1,\ldots,\eta_q)$, set
    \[
        \vec{\lambda}=(\eta_1,\ldots,\eta_q),
        \qquad
        \vec{\omega}=(\underbrace{\omega,\ldots,\omega}_{n
        \text{ copies}}),
    \]
    and define
    \[
        \xi=\bigcap_{i=1}^q\ker\eta_i,
        \qquad
        \mathcal R=\ker\omega
        =\operatorname{span}\{R_1,\ldots,R_q\}.
    \]
    By Proposition~\ref{prop:equiavelent_defs_almost_cosymp}, we have
    \[
        TM=\mathcal R\oplus\xi,
    \]
    and $\omega|_\xi$ is nondegenerate. Hence all the defining
    conditions of a $q$-general structure are satisfied.

    Conversely, suppose that a $q$-general structure satisfies
    $\Omega_1=\cdots=\Omega_n=\omega$. Then
    \[
        (\omega,\lambda_1,\ldots,\lambda_q)
    \]
    is an almost cosymplectic structure of order $q$.
    Indeed, the splitting $TM=\mathcal R\oplus\xi$, together
    with $\xi=\bigcap_{i=1}^q\ker\lambda_i$, implies that
    the restrictions of $\lambda_1,\ldots,\lambda_q$ to
    $\mathcal R$ form a basis of $\mathcal R^*$. Moreover,
    $\ker\omega=\mathcal R$ and $\omega|_\xi$ is
    nondegenerate. Therefore,
    \[
        \operatorname{rank}(\omega)=2n,
        \qquad
        \ker\omega\cap\bigcap_{i=1}^q\ker\lambda_i=\{0\}.
    \]
    Proposition~\ref{prop:equiavelent_defs_almost_cosymp}
    then yields the desired conclusion.

    Thus, almost cosymplectic structures of order $q$ are
    naturally identified with those $q$-general structures
    for which all the $2$-forms $\Omega_1,\ldots,\Omega_n$
    coincide, with the common $2$-form and the $1$-forms
    determining the corresponding almost cosymplectic
    structure.
    
    More generally, a $q$-general structure
    $(\vec{\omega},\vec{\lambda},\mathcal R,\xi)$ determines
    $n$ almost cosymplectic structures of order $q$,
    \[
        (\Omega_j,\lambda_1,\ldots,\lambda_q),
        \qquad j=1,\ldots,n,
    \]
    all inducing the same splitting
    \[
        TM=\mathcal R\oplus\xi.
    \]
\end{remark}

Next, we introduce a special class of almost cosymplectic structures
of order $q$, characterized by additional geometric properties.

\begin{definition}\label{def:uniform_mq}
A \emph{uniform $m$-co-$q$-contact manifold} is a partially
cosymplectic manifold
\(
(M,\omega,\tau_1,\ldots,\tau_m,\lambda_1,\ldots,\lambda_q)
\)
of order $m+q$ such that
\[
\dd\tau_j=0,\qquad \dd\lambda_i=\omega,\qquad j=1,\ldots,m, \qquad i=1,\ldots,q.
\]
\end{definition}


It is worth noting that, by Proposition~\ref{prop:properties_Reebs}, all the Reeb vector fields of a uniform $m$-co-$q$-contact manifold commute pairwise, since $\dd\tau_j=0$, $\dd\lambda_i=\omega$ and every Reeb vector field lies in $\ker\omega$.

\begin{remark}
When $q=1$, a uniform $m$-co-$1$-contact structure is also called
a \emph{uniform $m$-clock cocontact structure}; this terminology
avoids confusion with the $k$-cocontact structures of
\cite{Rivas1}, which involve $k$ closed one-forms and $k$ contact
forms (see Definition~\ref{def:k-cocontact}). In particular, when $m=1$ and
$q=1$, the structure
\[
(M,\omega,\tau,\lambda)
\]
is a cocontact structure in the sense of
\cite{deLeon2022cocontact}.

When $m=0$, a uniform $m$-co-$q$-contact structure reduces to a
uniform $q$-contact structure \cite{finamore2024contact,leok2026noether,zhao2026complete}, characterized by
\[
\dd\lambda_i=\omega,\qquad i=1,\ldots,q.
\]
\end{remark}

\begin{example}
    Let $(M,\omega,\lambda_1,\ldots,\lambda_q)$ be a uniform
    $q$-contact manifold of dimension $2n+q$. Consider the
    distributions
    \[
        \xi=\bigcap_{i=1}^q\ker\lambda_i,
        \qquad
        \mathcal R=\operatorname{span}\{R_1,\ldots,R_q\},
    \]
    where $R_1,\ldots,R_q$ are the Reeb vector fields. Recall that
    \[
        \lambda_i(R_j)=\delta_{ij},\qquad
        [R_i,R_j]=0,\qquad
        \dd\lambda_i=\omega,\quad i=1,\ldots,q.
    \]

    We construct a uniform $m$-co-$q$-contact structure on
    \[
        \widetilde M:=\mathbb R^m\times M.
    \]
    Let
    \[
        \pi_1:\widetilde M\to\mathbb R^m,
        \qquad
        \pi_2:\widetilde M\to M
    \]
    denote the canonical projections. Write
    $(t_1,\ldots,t_m)$ for the standard coordinates on
    $\mathbb R^m$, and define
    \[
        \widetilde\tau_j:=\pi_1^*(\dd t_j),
        \qquad j=1,\ldots,m,
    \]
    together with
    \[
        \widetilde\omega:=\pi_2^*\omega,
        \qquad
        \widetilde\lambda_i:=\pi_2^*\lambda_i,
        \qquad i=1,\ldots,q.
    \]
    Since $\dd\widetilde\tau_j=0$ and
    \[
        \dd\widetilde\lambda_i
        =\pi_2^*(\dd\lambda_i)
        =\pi_2^*\omega
        =\widetilde\omega,
    \]
    the tuple
    \[
        (\widetilde M,\widetilde\omega,
        \widetilde\tau_1,\ldots,\widetilde\tau_m,
        \widetilde\lambda_1,\ldots,\widetilde\lambda_q)
    \]
    is a uniform $m$-co-$q$-contact manifold of dimension
    $2n+q+m$. Notice that the nondegeneracy condition on $\widetilde{M}$ follows from that of the $q$-contact structure on $M$.
\end{example}

One of the main features of uniform $m$-co-$q$-contact structures
is the existence of a Darboux theorem. An analogous result was established
in \cite{blair2006darboux}, where the corresponding structure was
called a \emph{generalized contact manifold with a parallelizable
null bundle}. We provide a direct proof using similar techniques.

\begin{theorem}[Darboux theorem for uniform $m$-co-$q$-contact manifolds]
\label{thm:darboux}
Let
\[
(M,\omega,\tau_1,\ldots,\tau_m,\lambda_1,\ldots,\lambda_q)
\]
be a uniform $m$-co-$q$-contact manifold of dimension $2n+q+m$.
Around every point $x\in M$, there exists a local coordinate chart
\[
(t_1,\ldots,t_m,q^1,\ldots,q^n,p_1,\ldots,p_n,
s_1,\ldots,s_q)
\]
such that
\[
\tau_j=\dd t_j,\qquad j=1,\ldots,m,
\]
and
\[
\lambda_i=\dd s_i-\sum_{a=1}^n p_a\,\dd q^a,
\qquad i=1,\ldots,q.
\]
Consequently,
\[
\omega=\dd\lambda_i
=\sum_{a=1}^n \dd q^a\wedge \dd p_a,
\qquad i=1,\ldots,q.
\]
In these coordinates, the Reeb vector fields are
\[
R_{\tau_j}=\frac{\partial}{\partial t_j},
\qquad
R_i=\frac{\partial}{\partial s_i},
\qquad
j=1,\ldots,m,\quad i=1,\ldots,q.
\]
\end{theorem}

\begin{proof}
Let
\[
\mathcal R
=
\operatorname{span}
\{R_{\tau_1},\ldots,R_{\tau_m},R_1,\ldots,R_q\}
=\ker\omega
\]
be the Reeb distribution. Since $\dd\tau_j=0$, $\dd\lambda_i=\omega$ and all the Reeb vector
fields lie in $\ker\omega$, they commute pairwise by
Proposition~\ref{prop:properties_Reebs}. They are pointwise linearly independent because they are
dual to the linearly independent $1$-forms
\[
\tau_1,\ldots,\tau_m,\lambda_1,\ldots,\lambda_q.
\]
The simultaneous straightening theorem for pointwise linearly
independent commuting vector fields therefore provides local coordinates
\[
(t_1,\ldots,t_m,s_1,\ldots,s_q,x^1,\ldots,x^{2n})
\]
such that
\[
R_{\tau_j}=\frac{\partial}{\partial t_j},
\qquad
R_i=\frac{\partial}{\partial s_i}.
\]

Since $\iota_{R_{\tau_j}}\omega=0$ and
$\iota_{R_i}\omega=0$, Cartan's formula gives
\[
\mathcal L_{R_{\tau_j}}\omega
=\dd(\iota_{R_{\tau_j}}\omega)
+\iota_{R_{\tau_j}}\dd\omega=0
\]
and
\[
\mathcal L_{R_i}\omega
=\dd(\iota_{R_i}\omega)+\iota_{R_i}\dd\omega=0.
\]
Hence $\omega$ is independent of the coordinates $t_j$ and $s_i$. Since its contraction with the Reeb vector fields is zero, $\omega$ has no terms involving $\dd t_j$ or $\dd s_i$ in its coordinate expression. In addition, its restriction to a local frame transversal to the Reeb distribution
is nondegenerate, because $\ker\omega=\mathcal R$. Thus, it induces
a symplectic form on the $2n$-dimensional transversal distribution generated by $\pder{}{x^i}$, $i=1,\ldots, 2n$.

Since $\omega$ is independent of the coordinates $t_j,s_i$, by the Darboux theorem, after a local change of the transverse
coordinates, we may assume that
\[
\omega=\sum_{a=1}^n \dd q^a\wedge \dd p_a.
\]

For every $i=1,\ldots,q$, the identity $\dd\lambda_i=\omega$
implies
\[
\dd\left(\lambda_i+\sum_{a=1}^n p_a\,\dd q^a\right)=0.
\]
By the Poincaré lemma, after restricting to a sufficiently small
neighborhood of $x$, there exists a smooth function $f_i$ such that
\[
\lambda_i+\sum_{a=1}^n p_a\,\dd q^a=\dd f_i.
\]
Similarly, since $\dd\tau_j=0$, there exists a smooth function $g_j$
such that
\[
\tau_j=\dd g_j,\qquad j=1,\ldots,m.
\]

The defining relations of the Reeb vector fields are
\[
\lambda_i(R_{\tau_j})=0,\qquad
\lambda_i(R_j)=\delta_{ij},
\]
and
\[
\tau_j(R_i)=0,\qquad
\tau_j(R_{\tau_k})=\delta_{jk}.
\]
Using the expressions for $\lambda_i$ and $\tau_j$, we obtain
\[
\frac{\partial f_i}{\partial t_j}=0,\qquad
\frac{\partial f_i}{\partial s_j}=\delta_{ij},
\]
and
\[
\frac{\partial g_j}{\partial s_i}=0,\qquad
\frac{\partial g_j}{\partial t_k}=\delta_{jk}.
\]
Consequently, there exist smooth functions $\phi_i$ and $\gamma_j$,
depending only on the transverse coordinates $(q,p)$, such that
\[
f_i=s_i+\phi_i(q,p),\qquad
g_j=t_j+\gamma_j(q,p).
\]

Now introduce new coordinates
\[
t'_j=g_j=t_j+\gamma_j(q,p),
\qquad
s'_i=f_i=s_i+\phi_i(q,p),
\]
while leaving the coordinates $(q^a,p_a)$ unchanged. This is a
valid local coordinate change: the Jacobian is block upper triangular with diagonal blocks equal to the identity.

In the new coordinates,
\[
\tau_j=\dd t'_j,
\]
and
\[
\lambda_i=\dd s'_i-\sum_{a=1}^n p_a\,\dd q^a.
\]
Furthermore, the Reeb vector fields take the form
\[
R_{\tau_j}=\frac{\partial}{\partial t'_j},
\qquad
R_i=\frac{\partial}{\partial s'_i},
\]
and
\[
\omega=\sum_{a=1}^n \dd q^a\wedge \dd p_a.
\]
Dropping the primes completes the proof.
\end{proof}

\begin{remark}\label{rem:darboux_from_BDTK}
    For $m=0$, Theorem~\ref{thm:darboux} is the Darboux theorem
    of Blair, Di Terlizzi, and Konderak \cite{blair2006darboux}
    for generalized contact manifolds with a parallelizable null
    bundle, whose defining $1$-forms all have the same exterior
    derivative (see also \cite[Prop.~2.20]{finamore2024contact}).
    The case $m\geq1$, $q\geq1$, can be deduced from it: the forms
    $\tau_j':=\tau_j+\lambda_1$, $j=1,\ldots,m$, together with
    $\lambda_1,\ldots,\lambda_q$, satisfy $\dd\tau_j'=\dd\lambda_i=\omega$,
    so \cite{blair2006darboux} gives coordinates with
    $\tau_j'=\dd z_j'-\sum_ap_a\dd q^a$ and
    $\lambda_i=\dd z_i-\sum_ap_a\dd q^a$; then
    $\tau_j=\dd(z_j'-z_1)$. This is a particular case of the
    constant regauging of Proposition~\ref{prop:Gregauging}.
    The direct proof given above is included for completeness.
\end{remark}

To conclude this section, we record an exact $2$-form naturally
associated with a uniform $m$-co-$q$-contact structure.

\begin{remark}
    \label{rem:symplectisation}
    Let
    \[
        (M,\omega,\tau_1,\ldots,\tau_m,
        \lambda_1,\ldots,\lambda_q)
    \]
    be a uniform $m$-co-$q$-contact manifold, $q>0$. Suppose that each
    $\tau_j$ is globally exact, so that
    \[
        \tau_j=\dd f_j,\qquad j=1,\ldots,m,
    \]
    for globally defined smooth functions $f_j\in C^\infty(M)$.
    Set
    \[
        f:=\sum_{j=1}^m f_j.
    \]
    Define the $2$-form
    \[
        \widetilde\omega
        :=
        e^{-f}\left(
        \omega+\frac{1}{q}
        \sum_{i=1}^q\lambda_i\wedge
        \sum_{j=1}^m\tau_j
        \right).
    \]
    Then $\widetilde\omega$ is exact. More precisely,
    \[
        \widetilde\omega
        =
        \dd\left(
        \frac{e^{-f}}{q}\sum_{i=1}^q\lambda_i
        \right).
    \]

    Indeed, using $\dd f=\sum_{j=1}^m\tau_j$ and
    $\dd\lambda_i=\omega$, we obtain
    \begin{align*}
        \dd\left(
        \frac{e^{-f}}{q}\sum_{i=1}^q\lambda_i
        \right)
        &=
        \frac{e^{-f}}{q}
        \left(
        -\dd f\wedge\sum_{i=1}^q\lambda_i
        +\sum_{i=1}^q \dd\lambda_i
        \right)\\
        &=
        e^{-f}\left(
        \omega
        -\frac{1}{q}\dd f\wedge\sum_{i=1}^q\lambda_i
        \right)\\
        &=
        e^{-f}\left(
        \omega+\frac{1}{q}
        \sum_{i=1}^q\lambda_i\wedge
        \sum_{j=1}^m\tau_j
        \right)\\
        &=\widetilde\omega.
    \end{align*}
    Hence $\widetilde\omega$ is globally exact and, in particular, closed.
    Notice, however, that exactness alone does not imply that
    $\widetilde\omega$ is symplectic. In fact, $\widetilde\omega$ is symplectic if
    and only if $m=q=1$. Indeed, $\omega$ has rank $2n$ and
    $\bigl(\sum_i\lambda_i\bigr)\wedge\bigl(\sum_j\tau_j\bigr)$ has
    rank at most $2$, so $\operatorname{rank}\widetilde\omega\leq 2n+2$.
    Since $\dim M=2n+m+q$ must be even for $\widetilde\omega$ to be
    nondegenerate, we need $m+q=2$ with $q\geq1$. If $(m,q)=(0,2)$,
    then $f=0$ and $\widetilde\omega=\omega$, which is degenerate. If
    $m=q=1$, then $\widetilde\omega=e^{-t}(\omega+\lambda\wedge\tau)$ in
    Darboux coordinates, and
    $\widetilde\omega^{n+1}=(n+1)e^{-(n+1)t}\,\omega^n\wedge\lambda\wedge\tau\neq0$.
    In this case $\widetilde\omega$ is the symplectization of the cocontact
    structure.
\end{remark}

\subsection{Generalized \texorpdfstring{$(m,k)$}{(m,k)}-cocontact structures}\label{subsec:generalized_cocontact}

Below, we explore the relationships between uniform
$m$-co-$q$-contact manifolds and other geometric structures, in particular with generalized $(m,k)$-cocontact structures. These structures and their relation with almost cosymplectic structures are summarized in Table~\ref{tab:geometric-structures-2}.

\begingroup
\small
\setlength{\tabcolsep}{4pt}
\renewcommand{\arraystretch}{1.25}

\begin{longtable}{@{}
    >{\raggedright\arraybackslash}p{0.25\textwidth}
    >{\raggedright\arraybackslash}p{0.45\textwidth}
    >{\raggedright\arraybackslash}p{0.26\textwidth}
    @{}}

\caption{Further geometric structures considered in this paper
and their relationship with almost cosymplectic structures.}
\label{tab:geometric-structures-2}\\

\hline
\textbf{Structure}
&
\textbf{Data and conditions}
&
\textbf{Relation}\\
\hline
\endfirsthead

\multicolumn{3}{c}{\tablename~\thetable\ (continued)}\\
\hline
\textbf{Structure}
&
\textbf{Data and conditions}
&
\textbf{Relation}\\
\hline
\endhead

\hline
\multicolumn{3}{r}{Continued on the next page}\\
\endfoot

\hline
\endlastfoot

$k$-contact structure
&
$\boldsymbol{\eta}\in\Omega^1(M,\mathbb R^k)$;
$\ker\boldsymbol{\eta}$ of corank $k$,
$\ker\dd\boldsymbol{\eta}$ of rank $k$,
$\ker\boldsymbol{\eta}\cap\ker\dd\boldsymbol{\eta}=0$.
&
Uniform $k$-contact structures are exactly
the $k$-contact forms with $\dd\eta^1=\cdots=\dd\eta^k$.\\
\hline

Generalized $(m,k)$-cocontact structure ($k$-cocontact if $m=k$)
&
$\boldsymbol{\tau}\in\Omega^1(M,\mathbb R^m)$ closed,
$\boldsymbol{\eta}\in\Omega^1(M,\mathbb R^k)$;
regularity and transversality conditions
on their kernels; see Definitions~\ref{def:k-cocontact}
and~\ref{def:generalized k-cocontact}.
&
Includes uniform $m$-co-$k$-contact structures.\\
\hline

$q$-general structure
&
$\lambda_1,\ldots,\lambda_q$ pointwise independent,
$\xi=\bigcap_i\ker\lambda_i$; two-forms $\Omega_a$ with
$\ker\Omega_a=\mathcal R$, nondegenerate on $\xi$.
&
Each $(\Omega_a,\lambda_1,\ldots,\lambda_q)$ is almost
cosymplectic of order $q$.\\
\hline

Jacobi structure
&
$(\Lambda,\mathcal E)$ with
$[\Lambda,\Lambda]=-2\mathcal E\wedge\Lambda$ and
$[\mathcal E,\Lambda]=0$.
&
Induced by a uniform $m$-co-$q$-contact structure,
with $\mathcal E=-\sum_{i=1}^{q}R_i$.\\

\end{longtable}
\endgroup

Throughout this subsection,
$(M,\omega,\tau_1,\ldots,\tau_m,\lambda_1,\ldots,\lambda_q)$
denotes a uniform $m$-co-$q$-contact manifold, as defined above.
Thus,
\[
    \dim M=2n+q+m,\qquad
    \dd\tau_j=0,\qquad
    \dd\lambda_i=\omega
\]
for all $i=1,\ldots,q$ and $j=1,\ldots,m$. Moreover,
\[
    \mathcal R=\ker\omega
    =\operatorname{span}
    \{R_{\tau_1},\ldots,R_{\tau_m},R_1,\ldots,R_q\},
\]
and
\[
    \xi
    =\bigcap_{j=1}^m\ker\tau_j
    \cap\bigcap_{i=1}^q\ker\lambda_i.
\]

Recall from \cite[Def.~2.14]{Lucas} that a
\emph{$k$-contact form} on a manifold $U$ is an
$\mathbb R^k$-valued $1$-form
$\boldsymbol\eta\in\Omega^1(U,\mathbb R^k)$ satisfying
the following conditions:
\begin{enumerate}
    \item[(1)] $\ker\boldsymbol\eta$ is a regular, nonzero
    distribution of corank $k$;

    \item[(2)] $\ker \dd\boldsymbol\eta$ is a regular
    distribution of rank $k$;

    \item[(3)] $\ker\boldsymbol\eta
    \cap\ker \dd\boldsymbol\eta=\{0\}$.
\end{enumerate}
Here, the kernels of vector-valued forms are understood as
the intersections of the kernels of their component forms.
The component $1$-forms of $\boldsymbol\eta$ define what
\cite{Gaset2020framework,Gaset} call a \emph{$k$-contact structure}.

We next recall the notion of a $k$-cocontact manifold
introduced in \cite{Rivas1}.

\begin{definition}\label{def:k-cocontact}
    A \emph{$k$-cocontact structure} on a manifold $M$
    consists of a family of $k$ closed differential
    $1$-forms
    \[
        \tau_1,\ldots,\tau_k\in\Omega^1(M)
    \]
    and a family of $k$ differential $1$-forms
    \[
        \eta_1,\ldots,\eta_k\in\Omega^1(M)
    \]
    satisfying the following conditions:
    \begin{enumerate}
        \item[(1)] $\bigcap_{i=1}^k\ker\eta_i$ is a
        regular distribution of corank $k$;

        \item[(2)] $\bigcap_{i=1}^k\ker\tau_i$ is a
        regular distribution of corank $k$;

        \item[(3)] $\bigcap_{i=1}^k\ker \dd\eta_i$ is a
        regular distribution of rank $2k$;

        \item[(4)] The distributions
        \[
            \bigcap_{i=1}^k\ker\eta_i
            \cap\bigcap_{i=1}^k\ker\tau_i,
        \]
        \[
            \bigcap_{i=1}^k\ker\eta_i
            \cap\bigcap_{i=1}^k\ker \dd\eta_i,
        \]
        and
        \[
            \bigcap_{i=1}^k\ker\tau_i
            \cap\bigcap_{i=1}^k\ker \dd\eta_i
        \]
        are regular distributions of corank $2k$, rank $k$,
        and rank $k$, respectively;

        \item[(5)] The intersection
        \[
            \bigcap_{i=1}^k\ker\eta_i
            \cap\bigcap_{i=1}^k\ker\tau_i
            \cap\bigcap_{i=1}^k\ker \dd\eta_i
        \]
        is the zero distribution.
    \end{enumerate}
    A manifold endowed with a $k$-cocontact structure is
    called a \emph{$k$-cocontact manifold}.
\end{definition}

We now introduce a generalization of this notion, which we
call a \emph{generalized $(m,k)$-cocontact structure}.

\begin{definition}\label{def:generalized k-cocontact}
    A \emph{generalized $(m,k)$-cocontact structure} on a
    manifold $M$ consists of a family of $m$ closed
    differential $1$-forms
    \[
        \tau_1,\ldots,\tau_m\in\Omega^1(M)
    \]
    and a family of $k$ differential $1$-forms
    \[
        \eta_1,\ldots,\eta_k\in\Omega^1(M)
    \]
    satisfying the following conditions:
    \begin{enumerate}
        \item[(1)] $\bigcap_{i=1}^k\ker\eta_i$ is a
        regular distribution of corank $k$;

        \item[(2)] $\bigcap_{j=1}^m\ker\tau_j$ is a
        regular distribution of corank $m$;

        \item[(3)] $\bigcap_{i=1}^k\ker \dd\eta_i$ is a
        regular distribution of rank $m+k$, called the Reeb distribution;

        \item[(4)] The distributions
        \[
            \bigcap_{i=1}^k\ker\eta_i
            \cap\bigcap_{j=1}^m\ker\tau_j,
        \]
        \[
            \bigcap_{i=1}^k\ker\eta_i
            \cap\bigcap_{i=1}^k\ker \dd\eta_i,
        \]
        and
        \[
            \bigcap_{j=1}^m\ker\tau_j
            \cap\bigcap_{i=1}^k\ker \dd\eta_i
        \]
        are regular distributions of corank $m+k$, rank $m$,
        and rank $k$, respectively;

        \item[(5)] The intersection
        \[
            \bigcap_{i=1}^k\ker\eta_i
            \cap\bigcap_{j=1}^m\ker\tau_j
            \cap\bigcap_{i=1}^k\ker \dd\eta_i
        \]
        is the zero distribution.
    \end{enumerate}
    A manifold endowed with a generalized $(m,k)$-cocontact
    structure is called a
    \emph{generalized $(m,k)$-cocontact manifold}.
\end{definition}

\begin{proposition}\label{prop:uniform_generalized_cocontact}
    Let
    $(M,\omega,\tau_1,\ldots,\tau_m,
    \lambda_1,\ldots,\lambda_q)$
    be a $(2n+q+m)$-dimensional uniform
    $m$-co-$q$-contact manifold. Set
    \[
        \boldsymbol\tau
        =\sum_{j=1}^m\tau_j\otimes e_j
        \in\Omega^1(M,\mathbb R^m),
        \qquad
        \boldsymbol\eta
        =\sum_{i=1}^q\lambda_i\otimes e_i
        \in\Omega^1(M,\mathbb R^q),
    \]
    where $e_1,\ldots,e_m$ and $e_1,\ldots,e_q$ denote the
    standard bases of $\mathbb R^m$ and $\mathbb R^q$,
    respectively.

    Then $(M,\boldsymbol\tau,\boldsymbol\eta)$ is a
    generalized $(m,q)$-cocontact manifold. In addition, its Reeb
    distribution is $\mathcal R$. 
\end{proposition}

\begin{proof}
    By the splitting
    \[
        TM=\xi\oplus
        \operatorname{span}
        \{R_{\tau_1},\ldots,R_{\tau_m}\}
        \oplus
        \operatorname{span}\{R_1,\ldots,R_q\},
    \]
    we have
    \[
        \ker\boldsymbol\eta
        =\xi\oplus
        \operatorname{span}
        \{R_{\tau_1},\ldots,R_{\tau_m}\},
    \]
    which is a regular distribution of corank $q$.
    Similarly,
    \[
        \ker\boldsymbol\tau
        =\xi\oplus\operatorname{span}\{R_1,\ldots,R_q\},
    \]
    which is a regular distribution of corank $m$.

    Since $\dd\lambda_i=\omega$ for every $i$, the common
    kernel of the $2$-forms $\dd\lambda_i$ is
    \[
        \ker \dd\boldsymbol\eta
        =\bigcap_{i=1}^q\ker \dd\lambda_i
        =\ker\omega=\mathcal R.
    \]
    Thus $\ker \dd\boldsymbol\eta$ is a regular distribution
    of rank $m+q$.

    Moreover,
    \[
        \ker\boldsymbol\tau\cap\ker\boldsymbol\eta=\xi,
    \]
    which is a regular distribution of corank $m+q$.
    Furthermore,
    \[
        \ker\boldsymbol\eta\cap\ker \dd\boldsymbol\eta
        =
        \operatorname{span}
        \{R_{\tau_1},\ldots,R_{\tau_m}\},
    \]
    which has rank $m$, and
    \[
        \ker\boldsymbol\tau\cap\ker \dd\boldsymbol\eta
        =
        \operatorname{span}\{R_1,\ldots,R_q\},
    \]
    which has rank $q$.

    Finally,
    \[
        \ker\boldsymbol\tau
        \cap\ker\boldsymbol\eta
        \cap\ker \dd\boldsymbol\eta
        =\xi\cap\mathcal R=\{0\}.
    \]
    Hence all the conditions in
    Definition~\ref{def:generalized k-cocontact} are satisfied.

\end{proof}

\begin{corollary}\label{cor:uniform_kcontact}
    The preceding proposition shows that a uniform
    $k$-contact manifold of dimension $2n+k$, $n\geq 1$ (the case $m=0$, $q=k$),
    determines a $k$-contact form in the sense of
    \cite[Def.~2.14]{Lucas}. When $m=q=k$, a uniform
    $k$-co-$k$-contact manifold is a $k$-cocontact manifold
    in the sense of Definition~\ref{def:k-cocontact}.
Conversely, if $\boldsymbol\eta=(\eta^1,\ldots,\eta^k)$ is a $k$-contact
form with $\dd\eta^1=\cdots=\dd\eta^k$, then
$(\dd\eta^1,\eta^1,\ldots,\eta^k)$ is a uniform $k$-contact structure.
Hence uniform $k$-contact structures are exactly the $k$-contact forms
whose components have the same exterior derivative.
\end{corollary}

\begin{proof}[Proof of the converse]
Put $\omega=\dd\eta^1$, which is closed. Since
$\ker\dd\boldsymbol\eta=\ker\omega$, conditions (1)--(3) give that
$\ker\omega$ has rank $k$ and $TM=\ker\boldsymbol\eta\oplus\ker\omega$;
in particular, $\eta^1,\ldots,\eta^k$ are pointwise linearly independent.
If $v\in\ker\boldsymbol\eta$ satisfies $\omega(v,w)=0$ for every
$w\in\ker\boldsymbol\eta$, then $\iota_v\omega$ vanishes on $TM$, so
$v\in\ker\boldsymbol\eta\cap\ker\omega=\{0\}$. Hence $\omega$ is
nondegenerate on $\ker\boldsymbol\eta$, which has rank $2n\geq2$, and
therefore $\omega^n\wedge\eta^1\wedge\cdots\wedge\eta^k\neq0$ and
$\omega^{n+1}=0$. Thus $(\omega,\eta^1,\ldots,\eta^k)$ is a partially
cosymplectic structure of order $k$ with $\dd\eta^i=\omega$ for all $i$,
that is, a uniform $k$-contact structure.
\end{proof}
	
   \section{Dual of an almost cosymplectic structure}\label{sec:dual}

We develop an alternative approach to the study of almost
cosymplectic structures of order $q$ in terms of contravariant
tensor fields. A systematic study of the bivector field arising
from this approach in more general geometric settings can be
found in \cite{deLeon2026Poisson}.

\begin{definition}\label{def:bivector}
    Let $(M,\omega,\eta_1,\ldots,\eta_q)$ be an almost
    cosymplectic manifold of order $q$. We define its associated
    bivector field $\Lambda\in\Gamma(\wedge^2 TM)$ by
    \[
        \Lambda(\alpha,\beta)
        :=
        -\omega\bigl(\flat^{-1}(\alpha),\flat^{-1}(\beta)\bigr),
        \qquad \alpha,\beta\in T^*M.
    \]
    Equivalently, $\Lambda$ is the skew-symmetric contravariant
    $2$-tensor determined by this formula.
\end{definition}

\begin{proposition}\label{prop:dualvectorspace}
    Let $(M,\omega,\eta_1,\ldots,\eta_q)$ be an almost
    cosymplectic manifold of order $q$, let $\Lambda$ be its
    associated bivector field, and let
    $R_1,\ldots,R_q$ be the Reeb vector fields. Define the vector
    bundle morphism
    $\sharp:T^*M\to TM$ by
    \begin{equation*}
        \sharp(\alpha)
        =
        \iota_\alpha\Lambda
        +\sum_{i=1}^q\alpha(R_i)R_i,
        \qquad \alpha\in T^*M,
    \end{equation*}
    where $\iota_\alpha\Lambda$ denotes contraction of the
    bivector $\Lambda$ by the covector $\alpha$, $\iota_\alpha\Lambda\coloneqq \Lambda(\alpha, \cdot)$. Then:
    \begin{enumerate}
        \item $\sharp=\flat^{-1}$; in particular, $\sharp$ is a
        vector bundle isomorphism.

        \item The bivector field $\Lambda$ satisfies
        \[
            \Lambda^n\wedge R_1\wedge\cdots\wedge R_q\neq0,
            \qquad
            \Lambda^{n+1}=0.
        \]
    \end{enumerate}
\end{proposition}

\begin{proof}
    \textit{(1)} We prove that
    \[
        \sharp\circ\flat=\operatorname{id}_{TM}.
    \]
    Since $\flat$ is an isomorphism, this will imply
    $\sharp=\flat^{-1}$.

    Recall that
    \[
        TM=\xi\oplus\mathcal R,
        \qquad
        \xi=\bigcap_{i=1}^q\ker\eta_i,
        \qquad
        \mathcal R=\operatorname{span}\{R_1,\ldots,R_q\}.
    \]
    It is therefore sufficient to verify the identity on $\xi$
    and on the Reeb vector fields.

    For each $i=1,\ldots,q$, we have
    \[
        \flat(R_i)=\eta_i,
        \qquad
        \iota_{\eta_i}\Lambda=0.
    \]
    The second identity follows from the definition of $\Lambda$
    and the fact that $\flat^{-1}(\eta_i)=R_i$ with
    $\iota_{R_i}\omega=0$. Consequently,
    \[
        \sharp(\flat(R_i))
        =\sharp(\eta_i)
        =\sum_{j=1}^q\eta_i(R_j)R_j
        =R_i.
    \]
    
    Now let $X\in\xi$. Since $\eta_i(X)=0$ for all $i$, we have
    \[
        \flat(X)=\iota_X\omega.
    \]
    Moreover, $\flat(X)(R_i)=\omega(X,R_i)=0$, so
    \[
        \sharp(\flat(X))
        =\iota_{\flat(X)}\Lambda.
    \]
    To prove that $\sharp(\flat(X))=X$, it suffices to show that
    every covector evaluates equally on these two vectors.

    First, for every $i=1,\ldots,q$,
    \[
        \eta_i\bigl(\sharp(\flat(X))\bigr)=0=\eta_i(X),
    \]
    because $\iota_{\eta_i}\Lambda=0$.

    Then it is enough to show it for $\beta\in\flat_\omega(TM)$, since
    \[
        T^*M
        =
        \flat_\omega(TM)
        \oplus\langle\eta_1\rangle
        \oplus\cdots\oplus\langle\eta_q\rangle.
    \]
    There exists $Y\in\xi$ such that
    $\beta=\flat_\omega(Y)=\flat(Y)$. By the definition of
    $\Lambda$,
    \[
    \begin{aligned}
        \beta\bigl(\sharp(\flat(X))\bigr)
        =\Lambda(\flat(X),\beta)
        =-\omega(X,Y)
        =\omega(Y,X)
        =\beta(X).
    \end{aligned}
    \]
    Therefore, $\sharp(\flat(X))=X$. Hence, $\sharp\circ\flat=\operatorname{id}_{TM}$, and
    $\sharp=\flat^{-1}$.

    \medskip
    \textit{(2)} Since $\sharp=\flat^{-1}$, the bivector $\Lambda$
    is nondegenerate on $\flat(\xi)=\flat_\omega(\xi)$, and it vanishes whenever one of its arguments is
    a covector in $\operatorname{span}\{\eta_1,\ldots,\eta_q\}$.
    Equivalently, $\Lambda$ has rank $2n$ and its characteristic
    distribution is $\xi$. Thus, $\Lambda^{n+1}=0$.
    Since
    $R_1,\ldots,R_q$ form the dual basis in $\mathcal R$ of $\eta_1,\ldots,\eta_q$, it follows that
    \[
        \Lambda^n\wedge R_1\wedge\cdots\wedge R_q\neq0.
    \]
    This proves the second statement.
\end{proof}
\begin{definition}
    Let $(M,\omega,\eta_1,\ldots,\eta_q)$ be an almost
    cosymplectic manifold of order $q$, with associated bivector
    field $\Lambda$. We define
    \[
        \sharp_\Lambda:T^*M\longrightarrow TM
    \]
    to be the vector bundle morphism given by
    \[
        \sharp_\Lambda(\alpha)=\iota_\alpha\Lambda,
        \qquad \alpha\in T^*M.
    \]
\end{definition}

The following proposition describes the images and kernels of
$\sharp_\Lambda$ and $\flat_\omega$ in terms of the Reeb vector
fields and the $1$-forms defining an almost cosymplectic structure
of order $q$.

\begin{proposition}\label{prop:ker_im_bunlde_maps}
    Let $(M,\omega,\eta_1,\ldots,\eta_q)$ be an almost
    cosymplectic manifold of order $q$, with Reeb vector fields
    $R_1,\ldots,R_q$ and associated bivector field $\Lambda$.
    Then
    \begin{align*}
        &\eta_j(R_i)=\delta_{ij},
        \qquad \iota_{R_i}\omega=0,
        \qquad \sharp_\Lambda(\eta_i)=0,\\
        &\ker\sharp_\Lambda
        =\operatorname{span}\{\eta_1,\ldots,\eta_q\},
        \qquad
        \operatorname{im}\sharp_\Lambda=\xi,\\
        &\flat_\omega(TM)
        =\bigcap_{i=1}^q\ker R_i,
        \qquad
        \ker\flat_\omega=\mathcal R,
    \end{align*}
    for all $i,j=1,\ldots,q$, where $\delta_{ij}$ is the
    Kronecker delta.
    Here $\ker R_i$ denotes the subbundle of $T^*M$
    consisting of covectors that annihilate $R_i$.
\end{proposition}

\begin{proof}
    The identities $\eta_j(R_i)=\delta_{ij}$ and
    $\iota_{R_i}\omega=0$ follow from the defining properties
    of the Reeb vector fields.
    Since $\flat^{-1}(\eta_i)=R_i$, the definition of
    $\Lambda$ gives $\Lambda(\eta_i,\beta)=0$ for every
    one-form $\beta$. Hence $\sharp_\Lambda(\eta_i)=0$.

    It follows that
    $\operatorname{span}\{\eta_1,\ldots,\eta_q\}
    \subseteq\ker\sharp_\Lambda$.
    Since $\Lambda^{n+1}=0$ and $\Lambda^n\neq0$, the bivector
    $\Lambda$ has rank $2n$, so
    $\dim\ker\sharp_\Lambda=q$.
    The forms $\eta_1,\ldots,\eta_q$ are pointwise linearly
    independent, and therefore
    $\ker\sharp_\Lambda
    =\operatorname{span}\{\eta_1,\ldots,\eta_q\}$.

    Since $\sharp_\Lambda(\eta_i)=0$ and $\Lambda$ is
    skew-symmetric, every vector in
    $\operatorname{im}\sharp_\Lambda$ is annihilated by all
    $\eta_i$. Thus $\operatorname{im}\sharp_\Lambda\subseteq\xi$.
    Both subbundles have rank $2n$, and hence
    $\operatorname{im}\sharp_\Lambda=\xi$.

    Finally, $\ker\flat_\omega=\ker\omega=\mathcal R$.
    For every $X\in TM$ and every $i=1,\ldots,q$, we have
    $\flat_\omega(X)(R_i)=\omega(X,R_i)=0$.
    Consequently,
    $\flat_\omega(TM)\subseteq\bigcap_{i=1}^q\ker R_i$.
    Both subbundles have rank $2n$, since
    $\operatorname{rank}\flat_\omega=2n$ and the Reeb vector
    fields are pointwise linearly independent. Therefore,
    $\flat_\omega(TM)=\bigcap_{i=1}^q\ker R_i$.
\end{proof}

The following proposition provides explicit expressions for the
projections associated with the Whitney sum decompositions of
$TM$ and $T^*M$ induced by an almost cosymplectic structure
of order $q$.

\begin{proposition}\label{prop:projectionFromStructure}
    Let $(M,\omega,\eta_1,\ldots,\eta_q)$ be an almost
    cosymplectic manifold of order $q$, with Reeb vector fields
    $R_1,\ldots,R_q$ and associated bivector field $\Lambda$.
    Then
    \[
        \mathrm{pr}_\xi:=\sharp_\Lambda\circ\flat_\omega:TM\longrightarrow TM
    \]
    and
    \[
        \mathrm{pr}^*_\xi:=\flat_\omega\circ\sharp_\Lambda:T^*M\longrightarrow T^*M
    \]
    are the bundle projections onto $\xi$ and
    $\flat_\omega(TM)$, respectively, with respect to the
    Whitney sum decompositions
    \[
        TM=\xi\oplus\mathcal R
    \]
    and
    \[
        T^*M
        =\flat_\omega(TM)
        \oplus\operatorname{span}\{\eta_1,\ldots,\eta_q\}.
    \]
\end{proposition}

\begin{proof}
    We first consider $\mathrm{pr}_\xi=\sharp_\Lambda\circ\flat_\omega$.
    For every $X\in TM$, Proposition~\ref{prop:dualvectorspace}
    gives
    \[
        X
        =\sharp(\flat(X))
        =\sharp_\Lambda(\flat_\omega(X))
        +\sum_{i=1}^q\eta_i(X)R_i.
    \]
    Therefore,
    \[
        \mathrm{pr}_\xi(X)=X-\sum_{i=1}^q\eta_i(X)R_i.
    \]
    This formula shows that $\mathrm{pr}_\xi(X)=X$ for $X\in\xi$ and
    $\mathrm{pr}_\xi(R_i)=0$ for every $i$. Hence $\mathrm{pr}_\xi$ is the projection onto
    $\xi$ along $\mathcal R$.

    We now consider $\mathrm{pr}^*_\xi=\flat_\omega\circ\sharp_\Lambda$. For every $\alpha \in T^*M$, again Proposition~\ref{prop:dualvectorspace}
    gives
    \[
        \alpha
        =\flat(\sharp(\alpha))
        =\flat_\omega(\sharp_\Lambda(\alpha))
        +\sum_{i=1}^q\alpha(R_i)\eta_i.
    \]
    Therefore,
    \[
    \mathrm{pr}^*_\xi(\alpha)=\alpha-\sum_{i=1}^q\alpha(R_i)\eta_i.
    \]
    Then by Proposition~\ref{prop:ker_im_bunlde_maps}, if $\alpha\in\flat_\omega(TM)$, $\mathrm{pr}^*_\xi(\alpha)=\alpha$. Furthermore, $\mathrm{pr}^*_\xi(\eta_i)=0$, $i=1,\ldots, q$, since $\sharp_\Lambda(\eta_i)=0$. Thus $\mathrm{pr}^*_\xi$ is the projection onto $\flat_\omega(TM)$ along
    $\operatorname{span}\{\eta_1,\ldots,\eta_q\}$.
\end{proof}

\begin{remark}
    The Whitney sum decompositions
    \[
        TM=\xi\oplus\mathcal R,
        \qquad
        T^*M
        =\flat_\omega(TM)
        \oplus\operatorname{span}\{\eta_1,\ldots,\eta_q\}
    \]
    are fiberwise dual. Indeed, $\xi$ is the annihilator of
    $\operatorname{span}\{\eta_1,\ldots,\eta_q\}$, while $\flat_\omega(TM)$ is the annihilator
    of $\mathcal R$ under the natural pairing between $T^*M$
    and $TM$.
\end{remark}

Finally, we collect some useful identities concerning the
evaluation of $\omega$, $\Lambda$, $\eta_i$, and $R_i$.

\begin{corollary}\label{cor:expressions_relating_covariant_contravariant}
    Let $(M,\omega,\eta_1,\ldots,\eta_q)$ be an almost
    cosymplectic manifold of order $q$, with Reeb vector fields
    $R_1,\ldots,R_q$ and associated bivector field $\Lambda$.
    Then for every $\alpha,\beta\in T^*M$ and $X,Y\in TM$, we have
    \begin{align*}
        \Lambda(\alpha,\beta)
        &=-\omega\bigl(
        \sharp_\Lambda(\alpha),\sharp_\Lambda(\beta)
        \bigr),\\
        \omega(X,Y)
        &=-\Lambda\bigl(
        \flat_\omega(X),\flat_\omega(Y)
        \bigr),\\
        \eta_i(\sharp(\alpha))
        &=\alpha(R_i),\\
        \flat(X)(R_i)
        &=\eta_i(X),\\
        \sharp_\Lambda(\alpha)
        &=\sharp(\alpha)-\sum_{i=1}^q\alpha(R_i)R_i,\\
        \flat_\omega(X)
        &=\flat(X)-\sum_{i=1}^q\eta_i(X)\eta_i.
    \end{align*}
\end{corollary}

Following the approach developed in \cite{Janyska2009Brackets},
we can calculate the Schouten--Nijenhuis
brackets of $\Lambda$ with itself and with the Reeb vector fields.
The first identity in the following result is equivalent to the
one established in \cite{deLeon2026Poisson}, although our
formulation uses the Schouten--Nijenhuis bracket directly rather
than its covariant counterpart.

We recall the definition of the Schouten--Nijenhuis bracket,
which extends the Lie bracket of vector fields to multivector
fields; see, for example, \cite{Marle1997}.

\begin{definition}[Schouten--Nijenhuis bracket]
    The Schouten--Nijenhuis bracket is the unique bilinear map
    \[
        [\cdot,\cdot]:
        \mathfrak{X}^\bullet(M)\times
        \mathfrak{X}^\bullet(M)
        \longrightarrow \mathfrak{X}^\bullet(M)
    \]
    satisfying the following properties:
    \begin{itemize}
        \item If $X\in\mathfrak{X}^k(M)$ and
        $Y\in\mathfrak{X}^\ell(M)$, then
        \[
            [X,Y]\in\mathfrak{X}^{k+\ell-1}(M).
        \]
        \item It satisfies graded skew-symmetry:
        \[
            [X,Y]
            =-(-1)^{(k-1)(\ell-1)}[Y,X].
        \]

        \item For $f,g\in \mathfrak{X}^0(M)\coloneqq \mathcal{C}^\infty(M)$, $[f,g]=0$, and for vector fields, it coincides with the standard
        Lie bracket.

        \item For $X\in\mathfrak{X}^k(M)$,
        $Y\in\mathfrak{X}^\ell(M)$, and
        $Z\in\mathfrak{X}^m(M)$, it satisfies the graded
        Leibniz identity
        \[
            [X,Y\wedge Z]
            =[X,Y]\wedge Z
            +(-1)^{(k-1)\ell}Y\wedge[X,Z].
        \]
    \end{itemize}
\end{definition}

One of the main properties of Schouten--Nijenhuis brackets is that they satisfy a graded Jacobi identity, see \cite{Marle1997}.

\paragraph{Sign convention.} Multivector fields are evaluated on
one-forms with the convention of \cite{Marle1997,Vaisman1994},
under which, for every bivector field $\Lambda$ and all
$f,g,h\in C^\infty(M)$,
\begin{equation}\label{eq:Schouten_convention}
    \frac12[\Lambda,\Lambda](\dd f,\dd g,\dd h)
    =\sum_{\mathrm{cyc}}\Lambda\bigl(\dd f,\dd\Lambda(\dd g,\dd h)\bigr).
\end{equation}
With this convention, a pair $(\Lambda,\mathcal E)$ defines a Jacobi
bracket $\{f,g\}=\Lambda(\dd f,\dd g)+f\mathcal E(g)-g\mathcal E(f)$ if and only if
$[\Lambda,\Lambda]=-2\mathcal E\wedge\Lambda$ and $[\mathcal E,\Lambda]=0$. Other
references, e.g.\ \cite{Lichnerowicz1978,deLeon2026Poisson}, use
the opposite sign in \eqref{eq:Schouten_convention}, so that the
same condition reads $[\Lambda,\Lambda]=2\mathcal E\wedge\Lambda$; the
Jacobi brackets are the same in both cases.

\begin{proposition}
    Let $[\cdot,\cdot]:\mathfrak{X}^\bullet(M)\times \mathfrak{X}^\bullet(M)\longrightarrow \mathfrak{X}^\bullet(M)$ be the Schouten--Nijenhuis bracket of $M$. Consider $X\in \mathfrak{X}^k(M)$, $Y\in \mathfrak{X}^\ell(M)$ and $Z\in \mathfrak{X}^m(M)$. Then,
    \[
    (-1)^{(k-1)(m-1)}[X,[Y,Z]]+(-1)^{(\ell-1)(k-1)}[Y,[Z,X]]+(-1)^{(m-1)(\ell-1)}[Z,[X,Y]]=0.
    \]
\end{proposition}

\begin{theorem}\label{main1}
Let $M$ be a $(2n+q)$-dimensional manifold, and let
$(\omega,\eta_1,\ldots,\eta_q)$ be a partially cosymplectic
structure of order $q$ on $M$. Let $\Lambda$ be its associated
bivector field, and let $R_1,\ldots,R_q$ be its Reeb vector
fields. Then
\begin{equation}\label{eq:schouten-Lambda}
    [\Lambda,\Lambda]
    =
    -2\sum_{j=1}^{q}
    R_j\wedge
    \left(
        \dd\eta_j\circ
        (\sharp_\Lambda\otimes\sharp_\Lambda)
    \right),
\end{equation}
and
\begin{equation}\label{eq:reeb-Lambda}
    [R_i,\Lambda]
    =
    -\sum_{j=1}^{q}
    R_j\wedge
    \sharp_\Lambda(\mathcal L_{R_i}\eta_j),
    \qquad i=1,\ldots,q.
\end{equation}
Here,
$\dd\eta_j\circ(\sharp_\Lambda\otimes\sharp_\Lambda)$
denotes the bivector field defined by
\[
    \left(
        \dd\eta_j\circ
        (\sharp_\Lambda\otimes\sharp_\Lambda)
    \right)(\alpha,\beta)
    =
    \dd\eta_j
    \bigl(\sharp_\Lambda(\alpha),
          \sharp_\Lambda(\beta)\bigr).
\]
\end{theorem}

\begin{proof}
Recall that, for every $\alpha\in\Omega^1(M)$,
\begin{equation}\label{eq:horizontal-contraction}
    \iota_{\sharp_\Lambda(\alpha)}\omega
    =
    \alpha-\sum_{j=1}^{q}\alpha(R_j)\eta_j,
    \qquad
    \eta_j\bigl(\sharp_\Lambda(\alpha)\bigr)=0.
\end{equation}
Moreover,
\begin{equation}\label{eq:omega-Lambda-relation}
    \omega\bigl(\sharp_\Lambda(\alpha),
                \sharp_\Lambda(\beta)\bigr)
    =
    -\Lambda(\alpha,\beta).
\end{equation}

We first prove \eqref{eq:schouten-Lambda}.
For $f,g\in C^\infty(M)$, write
\[
    X_f:=\sharp_\Lambda(\dd f),
    \qquad
    B(f,g):=\Lambda(\dd f,\dd g).
\]
Thus $X_f(g)=B(f,g)$ and
$\omega(X_f,X_g)=-B(f,g)$.

Since $\eta_j(X_f)=\eta_j(X_g)=0$, the definition of the
exterior derivative gives
\begin{equation}\label{eq:vertical-bracket}
    \eta_j([X_f,X_g])
    =
    -\dd\eta_j(X_f,X_g).
\end{equation}
Using \eqref{eq:horizontal-contraction}, we obtain
\begin{align}
    \omega([X_f,X_g],X_h)
    &=
    -\dd h([X_f,X_g])
    +\sum_{j=1}^{q}
       R_j(h)\eta_j([X_f,X_g])
    \notag\\
    &=
    -X_f\bigl(B(g,h)\bigr)
    +X_g\bigl(B(f,h)\bigr)
    -\sum_{j=1}^{q}
       R_j(h)\dd\eta_j(X_f,X_g).
    \label{eq:omega-bracket}
\end{align}

Let
\[
    J(f,g,h)
    :=
    \sum_{\mathrm{cyc}}
    X_f\bigl(B(g,h)\bigr),
\]
where the sum is taken over the cyclic permutations of
$(f,g,h)$. Since $\dd\omega=0$, equations
\eqref{eq:omega-Lambda-relation} and
\eqref{eq:omega-bracket} imply
\begin{align*}
    0
    &=
    \dd\omega(X_f,X_g,X_h)\\
    &=
    \sum_{\mathrm{cyc}}
    X_f\bigl(\omega(X_g,X_h)\bigr)
    -
    \sum_{\mathrm{cyc}}
    \omega([X_f,X_g],X_h)\\
    &=
    J(f,g,h)
    +
    \sum_{j=1}^{q}
    \Bigl(
        R_j(f)\dd\eta_j(X_g,X_h)
        +R_j(g)\dd\eta_j(X_h,X_f)
        +R_j(h)\dd\eta_j(X_f,X_g)
    \Bigr).
\end{align*}

With the Schouten--Nijenhuis bracket convention used here
(see \cite{Marle1997,Vaisman1994}), for every bivector field
$\Lambda$ one has
\begin{align*}
    \frac12[\Lambda,\Lambda]
    (\dd f,\dd g,\dd h)
    &= \sum_{\mathrm{cyc}}\Lambda\bigl(\dd f,\dd\Lambda(\dd g,\dd h)\bigr)
    =\sum_{\mathrm{cyc}}X_f\bigl(B(g,h)\bigr)=
    J(f,g,h).
\end{align*}
On the other hand,
\begin{align*}
    &
    \left[
        R_j\wedge
        \left(
            \dd\eta_j\circ
            (\sharp_\Lambda\otimes\sharp_\Lambda)
        \right)
    \right](\dd f,\dd g,\dd h)\\
    &\qquad=
        R_j(f)\dd\eta_j(X_g,X_h)
        +R_j(g)\dd\eta_j(X_h,X_f)
        +R_j(h)\dd\eta_j(X_f,X_g).
\end{align*}
Therefore, \eqref{eq:schouten-Lambda} holds when evaluated
on exact one-forms. Since every cotangent vector is the
differential of a locally defined smooth function at the
point under consideration, this proves
\eqref{eq:schouten-Lambda}.

We now prove \eqref{eq:reeb-Lambda}.
Fix $i\in\{1,\ldots,q\}$ and put $R:=R_i$.
Since $\iota_R\omega=0$ and $\dd\omega=0$, Cartan's formula
gives
\[
    \mathcal L_R\omega=0.
\]
For $\alpha\in\Omega^1(M)$, set
\[
    U_\alpha:=\sharp_\Lambda(\alpha),
    \qquad
    W_\alpha
    :=
    [R,U_\alpha]
    -
    \sharp_\Lambda(\mathcal L_R\alpha).
\]
Taking the Lie derivative of
\eqref{eq:horizontal-contraction} along $R$, and using
$\mathcal L_R\omega=0$ as well as $\flat_\omega(\sharp_\Lambda(\liedv{R}\alpha))=\liedv{R}\alpha-\sum_{j=1}^q\liedv{R}\alpha(R_j)\eta_j$, we obtain
\begin{equation}\label{eq:W-contraction}
    \iota_{W_\alpha}\omega
    =
    -\sum_{j=1}^{q}
    \alpha([R,R_j])\eta_j
    -
    \sum_{j=1}^{q}
    \alpha(R_j)\mathcal L_R\eta_j.
\end{equation}

For arbitrary $\alpha,\beta\in\Omega^1(M)$, the definition
of the Lie derivative of a bivector and
\eqref{eq:omega-Lambda-relation}, that is, $\Lambda(\alpha,\beta)=-\omega(U_\alpha,U_\beta)$, yield
\begin{align*}
    (\mathcal L_R\Lambda)(\alpha,\beta)
    &=
    R\bigl(\Lambda(\alpha,\beta)\bigr)
    -
    \Lambda(\mathcal L_R\alpha,\beta)
    -
    \Lambda(\alpha,\mathcal L_R\beta)\\
    &=
    -\omega(W_\alpha,U_\beta)
    -
    \omega(U_\alpha,W_\beta).
\end{align*}
Since $\eta_j(U_\alpha)=\eta_j(U_\beta)=0$,
equation \eqref{eq:W-contraction} gives
\begin{align*}
    (\mathcal L_R\Lambda)(\alpha,\beta)
    &=
    \sum_{j=1}^{q}
    \Bigl(
        \alpha(R_j)(\mathcal L_R\eta_j)(U_\beta)
        -
        \beta(R_j)(\mathcal L_R\eta_j)(U_\alpha)
    \Bigr)\\
    &=
    -\sum_{j=1}^{q}
    \Bigl(
        \alpha(R_j)
        \beta\bigl(\sharp_\Lambda(\mathcal L_R\eta_j)\bigr)
        -
        \beta(R_j)
        \alpha\bigl(\sharp_\Lambda(\mathcal L_R\eta_j)\bigr)
    \Bigr).
\end{align*}
In the last equality we used
\[
    \theta\bigl(\sharp_\Lambda(\beta)\bigr)
    =
    -\beta\bigl(\sharp_\Lambda(\theta)\bigr).
\]
Consequently,
\[
    \mathcal L_R\Lambda
    =
    -\sum_{j=1}^{q}
    R_j\wedge\sharp_\Lambda(\mathcal L_R\eta_j).
\]
Since $[R,\Lambda]=\mathcal L_R\Lambda$ (see, e.g.,
\cite{Vaisman1994}), this proves
\eqref{eq:reeb-Lambda}.
\end{proof}
Using the bivector field $\Lambda$ associated with an almost
cosymplectic structure of order $q$, we can define two brackets
on the space of smooth functions on $M$ as follows.

\begin{definition}
    Let $(M,\omega,\eta_1,\ldots,\eta_q)$ be an almost
    cosymplectic manifold of order $q$, with associated bivector
    field $\Lambda$ and Reeb vector fields
    $R_1,\ldots,R_q$. We define two brackets on
    $\mathcal{C}^\infty(M)$ by
    \begin{align*}
        \{\cdot,\cdot\}_1,\{\cdot,\cdot\}_2:
        \mathcal{C}^\infty(M)\times\mathcal{C}^\infty(M)
        &\longrightarrow\mathcal{C}^\infty(M),\\
        (f,g)&\longmapsto
        \{f,g\}_1:=\Lambda(\dd f,\dd g),\\
        (f,g)&\longmapsto
        \{f,g\}_2:=\Lambda(\dd f,\dd g)+f\mathcal E(g)-g\mathcal E(f),
    \end{align*}
    where
    \[
        \mathcal E:=-\sum_{i=1}^q R_i.
    \]
\end{definition}

\begin{lemma}
    In the setting of the preceding definition,
    $\{\cdot,\cdot\}_1$ is an almost Poisson bracket; that is,
    it is a bilinear, skew-symmetric bracket satisfying the
    Leibniz rule. Moreover, $\{\cdot,\cdot\}_2$ is bilinear
    and skew-symmetric.
\end{lemma}

\begin{proof}
    The bracket $\{\cdot,\cdot\}_1$ is induced by the bivector
    field $\Lambda$. Its bilinearity and skew-symmetry follow
    from the corresponding properties of $\Lambda$, while the
    Leibniz rule follows from the derivation property of the
    differential. See \cite{Crainic2021} for related background.

    The bilinearity of $\{\cdot,\cdot\}_2$ follows from the
    bilinearity of $\Lambda$ and the linearity of $\mathcal E$ as a
    differential operator on smooth functions. Its
    skew-symmetry follows from the skew-symmetry of $\Lambda$
    and the identity
    \[
        f\mathcal E(g)-g\mathcal E(f)
        =-\bigl(g\mathcal E(f)-f\mathcal E(g)\bigr).
    \]
    This completes the proof.
\end{proof}
    
\subsection{Jacobi structure of uniform \texorpdfstring{$m$}{m}-co-\texorpdfstring{$q$}{q}-contact manifolds}

In this subsection, we study the contravariant counterpart of a
uniform $m$-co-$q$-contact structure and show that it defines a
Jacobi structure.

Let
$(M,\omega,\tau_1,\ldots,\tau_m,\lambda_1,\ldots,\lambda_q)$
be a uniform $m$-co-$q$-contact manifold. By
Theorem~\ref{thm:darboux}, around every point of $M$ there exist
Darboux coordinates $(t_k,q^j,p_j,s_i)$, with $k=1,\ldots,m$, $j=1,\ldots,n$, $i=1,\ldots,q$,
such that
\[
\tau_k=\dd t_k,\qquad
\lambda_i=\dd s_i-\sum_{j=1}^n p_j\,\dd q^j,\qquad
\omega=\sum_{j=1}^n \dd q^j\wedge \dd p_j.
\]

In these coordinates, the bivector field $\Lambda$ associated with the
uniform $m$-co-$q$-contact structure reads
\[
\Lambda
=
\sum_{j=1}^n
\frac{\partial}{\partial p_j}
\wedge
\frac{\partial}{\partial q^j}
+
\sum_{j=1}^n p_j
\frac{\partial}{\partial p_j}
\wedge
\sum_{i=1}^q\frac{\partial}{\partial s_i}.
\]

\begin{remark}
By Theorem~\ref{main1}, the bivector field $\Lambda$ and the
vector field
\[
\mathcal E=-\sum_{i=1}^q\frac{\partial}{\partial s_i}
\]
satisfy the defining identities of a Jacobi structure. The
following proposition is also a particular case of the general
criterion obtained in \cite[Section~4.3]{deLeon2026Poisson} for
almost cosymplectic structures of higher order (with vanishing
one-form $\alpha$ and constant coefficients).
Alternatively, this can be verified directly using the Schouten--Nijenhuis bracket in local coordinates.
\end{remark}
\begin{proposition}\label{prop:jacobi_structure}
    Let
    $(M,\omega,\tau_1,\ldots,\tau_m,\lambda_1,\ldots,\lambda_q)$
    be a uniform $m$-co-$q$-contact manifold.
    Let $\Lambda$ be its associated bivector field, and set
    $\mathcal E=-\sum_{k=1}^{q}R_k$, where $R_k$ is the Reeb vector
    field associated with $\lambda_k$.
    Then $(\Lambda,\mathcal E)$ is a Jacobi structure on $M$.

\end{proposition}

\begin{proof}
Apply Theorem~\ref{main1} to the partially cosymplectic structure
$(\omega,\tau_1,\ldots,\tau_m,\lambda_1,\ldots,\lambda_q)$ of order $m+q$.
Since $\dd\tau_j=0$ and $\dd\lambda_i=\omega$,
\eqref{eq:schouten-Lambda} and \eqref{eq:omega-Lambda-relation} give
\[
[\Lambda,\Lambda]
=-2\sum_{i=1}^qR_i\wedge\bigl(\omega\circ(\sharp_\Lambda\otimes\sharp_\Lambda)\bigr)
=2\sum_{i=1}^qR_i\wedge\Lambda
=-2\,\mathcal E\wedge\Lambda .
\]
Moreover, for every Reeb vector field $R$ of the structure,
$\mathcal L_{R}\lambda_k=\dd(\lambda_k(R))+\iota_{R}\omega=0$ and
$\mathcal L_{R}\tau_j=\dd(\tau_j(R))+\iota_{R}\dd\tau_j=0$, so
\eqref{eq:reeb-Lambda} gives $[R,\Lambda]=0$. In particular
$[\mathcal E,\Lambda]=0$. By the criterion recalled after
\eqref{eq:Schouten_convention}, $(\Lambda,\mathcal E)$ is a Jacobi structure.
\end{proof}

The Jacobi bracket defined by
$(\Lambda,\mathcal E)$, with $\mathcal E=-\sum_{i=1}^qR_i$ as in
Proposition~\ref{prop:jacobi_structure} (only the Reeb vector fields of the
$\lambda_i$), is given by
$\{f,g\}_2=\Lambda(\dd f,\dd g)+f\mathcal E(g)-g\mathcal E(f)$. It is a Lie bracket and satisfies the generalized Leibniz identity
    \[
        \{f,gh\}_2
        =
        \{f,g\}_2h+g\{f,h\}_2 +\mathcal E(f)gh
 .    \]
In particular, the brackets between the Darboux coordinate
functions $(t_j,q^i,p_i,s_k)$ satisfy
\[
\begin{aligned}
    \{q^j,q^k\}_2&=0,
    &\{p_j,p_k\}_2&=0,
    &\{q^j,p_k\}_2&=-\delta^j_k,\\
    \{q^j,s_i\}_2&=-q^j,
    &\{p_j,s_i\}_2&=0,
    &\{s_i,s_h\}_2&=s_h-s_i,
    \\  
    \{t_l,s_i\}_2 & = -t_l, 
    &  \{t_l,q^i\}_2 &=  \{t_l,p_i\}_2 =  \{t_l,t_{l'}\}_2 = 0 .
\end{aligned}
\]
Thus, although $\sharp_\Lambda(\dd t_l)=0$, the coordinate
function $t_l$ need not commute with all functions under
the Jacobi bracket.

   \section{Submanifolds of almost cosymplectic manifolds}\label{sec:submanifolds}

Using the contravariant structure induced by an almost cosymplectic
structure of order $q$, we introduce the notion of an orthogonal
complement. This allows us to define isotropic, coisotropic, and
Legendrian submanifolds in this setting.

\begin{definition}\label{def:orthogonal_complement_almost_cosymplectic}
    Let $(M,\omega,\eta_1,\ldots,\eta_q)$ be an almost
    cosymplectic manifold of order $q$, and let $\Lambda$ be
    its associated bivector field. For each $x\in M$ and each
    vector subspace $V\subset T_xM$, we define the orthogonal
    complement of $V$ with respect to the almost cosymplectic
    structure of order $q$ by
    \[
        V^\perp:=\sharp_\Lambda(V^\circ),
    \]
    where
    \[
        V^\circ
        :=
        \{\alpha\in T_x^*M
        \mid \alpha(v)=0 \text{ for all }v\in V\}
    \]
    denotes the annihilator of $V$.
\end{definition}

\begin{definition}
    Let $(M,\omega,\eta_1,\ldots,\eta_q)$ be an almost
    cosymplectic manifold of order $q$, with associated
    bivector field $\Lambda$, and let $j:N\longrightarrow M$
    be a submanifold. We say that:
    \begin{enumerate}
        \item $N$ is \emph{coisotropic} if
        \[
            T_xN^\perp\subset T_xN
            \qquad\text{for all }x\in N.
        \]

        \item $N$ is \emph{isotropic} if
        \[
            T_xN\subset T_xN^\perp
            \qquad\text{for all }x\in N.
        \]

        \item $N$ is \emph{Legendrian} if
        \[
            T_xN=T_xN^\perp
            \qquad\text{for all }x\in N.
        \]
    \end{enumerate}
    We call
    \[
        TN^\perp:=\bigcup_{x\in N}T_xN^\perp
    \]
    the orthogonal complement of $N$ with respect to the
    almost cosymplectic structure of order $q$.
\end{definition}

\begin{remark}\label{rk:dimension_orthogonals_and_1forms}
    Let $j:N\longrightarrow M$ be as in the preceding
    definition. For every $x\in N$, the dimension of the
    orthogonal complement is given by
    \begin{align*}
        \dim(T_xN^\perp)
        &=
        \dim(T_xN^\circ)
        -
        \dim\left(
        \langle\eta_1|_x,\ldots,\eta_q|_x\rangle
        \cap T_xN^\circ
        \right)\\
        &=
        2n+q-\dim(T_xN)
        -
        \dim\left(
        \langle\eta_1|_x,\ldots,\eta_q|_x\rangle
        \cap T_xN^\circ
        \right).
    \end{align*}
    In particular, if
    $\eta_1|_x,\ldots,\eta_q|_x\in T_xN^\circ$, then
    \begin{equation}\label{eq:FormulaDimOrthogonalContining1Forms}
        \dim(T_xN^\perp)=2n-\dim(T_xN).
    \end{equation}
\end{remark}

\begin{remark}
    The set $TN^\perp$ need not be a vector bundle over $N$,
    since the dimension of its fibers may vary with $x$.
    It is a vector bundle whenever the rank of
    $\sharp_\Lambda|_{TN^\circ}$ is constant on $N$.
    In particular, if $j^*\eta_i=0$ for all $i=1,\ldots,q$,
    then
    \[
        \langle\eta_1|_x,\ldots,\eta_q|_x\rangle
        \subset T_xN^\circ
    \]
    for every $x\in N$, and by equation \eqref{eq:FormulaDimOrthogonalContining1Forms}, $TN^\perp$ has constant rank and it is a vector bundle
    over $N$.
\end{remark}

The following theorem characterizes isotropic and Legendrian
submanifolds in the setting of almost cosymplectic structures
of order $q$.

   \begin{theorem}
    Let $(M,\omega,\eta_1,\ldots,\eta_q)$ be a
    $(2n+q)$-dimensional almost cosymplectic manifold of order
    $q$, with Reeb vector fields $R_i$, $i=1,\ldots,q$, and
    associated bivector field $\Lambda$. Let
    $j:N\longrightarrow M$ be a submanifold. Then:
    \begin{enumerate}
        \item $N$ is isotropic if and only if
        $j^*\eta_i=0$, $i=1,\ldots,q$, and $j^*\omega=0$.

        \item $N$ is Legendrian if and only if it is isotropic
        and $\dim N=n$.
    \end{enumerate}
\end{theorem}

\begin{proof}
    \noindent\textbf{1. ($\Rightarrow$)}
    Suppose that $TN\subset TN^\perp$. Let $x\in N$ and
    $X\in T_xN$. Since $X\in T_xN^\perp$, by
    Definition~\ref{def:orthogonal_complement_almost_cosymplectic},
    there exists $\alpha\in T_xN^\circ$ such that
    \[
        \sharp_\Lambda(\alpha)=X.
    \]
    By Proposition~\ref{prop:ker_im_bunlde_maps},
    $\sharp_\Lambda(\eta_i)=0$. Using the skew-symmetry of
    $\Lambda$, we obtain
    \[
        \eta_i(X)
        =\eta_i(\sharp_\Lambda(\alpha))
        =-\alpha(\sharp_\Lambda(\eta_i))
        =0.
    \]
    Hence $j^*\eta_i=0$ for all $i=1,\ldots,q$.

    Now let $Y\in T_xN$. Since
    $\flat_\omega\circ\sharp_\Lambda(\alpha)
    =\alpha-\sum_{i=1}^q\alpha(R_i)\eta_i$, we have
    \begin{align*}
        \omega(X,Y)
        &=
        \bigl(\flat_\omega(X)\bigr)(Y)\\
        &=
        \alpha(Y)-\sum_{i=1}^q\alpha(R_i)\eta_i(Y)\\
        &=0.
    \end{align*}
    Indeed, $\alpha(Y)=0$ because $\alpha\in T_xN^\circ$,
    and $\eta_i(Y)=0$ by the preceding argument. Thus
    $j^*\omega=0$.

    \medskip
    \noindent\textbf{1. ($\Leftarrow$)}
    Conversely, suppose that $j^*\eta_i=0$ for every
    $i=1,\ldots,q$ and that $j^*\omega=0$.
    Let $x\in N$ and $X\in T_xN$. Set
    \[
        \alpha:=\flat_\omega(X).
    \]
    Since $\eta_i(X)=0$, $\alpha=\flat_\omega(X)=\flat(X)$. For every $Y\in T_xN$, we have
    \[
        \alpha(Y)=\omega(X,Y)=0,
    \]
    so $\alpha\in T_xN^\circ$. Moreover,
    \[
        \alpha(R_i)=\omega(X,R_i)=0
    \]
    because $\iota_{R_i}\omega=0$. By
    Corollary~\ref{cor:expressions_relating_covariant_contravariant},
    \[
        \sharp_\Lambda(\alpha)
        =\sharp(\alpha)
        =X.
    \]
    Therefore
    \[
        X=\sharp_\Lambda(\alpha)\in T_xN^\perp.
    \]
    Since $x$ and $X$ were arbitrary, $TN\subset TN^\perp$,
    and hence $N$ is isotropic.

    \medskip
    \noindent\textbf{2. ($\Rightarrow$)}
    Suppose that $N$ is Legendrian. Then $TN=TN^\perp$,
    so $N$ is isotropic. By the first part,
    $j^*\eta_i=0$ for every $i=1,\ldots,q$. Consequently,
    \[
        \langle\eta_1|_x,\ldots,\eta_q|_x\rangle
        \subset T_xN^\circ.
    \]
    Remark~\ref{rk:dimension_orthogonals_and_1forms} therefore
    gives
    \[
        \dim(T_xN^\perp)=2n-\dim(T_xN).
    \]
    Since $T_xN=T_xN^\perp$, it follows that
    \[
        \dim(T_xN)=2n-\dim(T_xN),
    \]
    and thus $\dim N=n$.

    \medskip
    \noindent\textbf{2. ($\Leftarrow$)}
    Conversely, suppose that $N$ is isotropic and
    $\dim N=n$. By the first part,
    $j^*\eta_i=0$ for all $i=1,\ldots,q$. Hence
    \[
        \langle\eta_1|_x,\ldots,\eta_q|_x\rangle
        \subset T_xN^\circ
    \]
    for every $x\in N$. By
    Remark~\ref{rk:dimension_orthogonals_and_1forms},
    \[
        \dim(T_xN^\perp)
        =2n-\dim(T_xN)=n.
    \]
    Since $N$ is isotropic, $T_xN\subset T_xN^\perp$.
    Both spaces have dimension $n$, so
    \[
        T_xN=T_xN^\perp
    \]
    for every $x\in N$. Therefore $N$ is Legendrian.
\end{proof}

Coisotropic submanifolds admit a similar description in terms
of the horizontal distribution $\xi$.

\begin{proposition}\label{prop:coisotropic}
    Let $(M,\omega,\eta_1,\ldots,\eta_q)$ be an almost
    cosymplectic manifold of order $q$ and let
    $j:N\longrightarrow M$ be a submanifold. For every $x\in N$,
    \[
        T_xN^\perp
        =
        \bigl(T_xN\cap\xi_x\bigr)^{\omega}
        :=
        \{v\in\xi_x \mid \omega(v,w)=0
        \text{ for all } w\in T_xN\cap\xi_x\}.
    \]
    Consequently, $N$ is coisotropic if and only if, for every
    $x\in N$, the subspace $T_xN\cap\xi_x$ is coisotropic in the
    symplectic vector space $(\xi_x,\omega_x|_{\xi_x})$.
\end{proposition}

\begin{proof}
    Let $\alpha\in T_xN^\circ$ and $v=\sharp_\Lambda(\alpha)$.
    By Proposition~\ref{prop:ker_im_bunlde_maps}, $v\in\xi_x$, and
    by Corollary~\ref{cor:expressions_relating_covariant_contravariant}
    and Proposition~\ref{prop:projectionFromStructure},
    $\iota_v\omega=\alpha-\sum_i\alpha(R_i)\eta_i$. Hence
    $\omega(v,w)=\alpha(w)=0$ for every $w\in T_xN\cap\xi_x$, so
    $T_xN^\perp\subseteq(T_xN\cap\xi_x)^{\omega}$.

    Conversely, let $v\in\xi_x$ with $\omega(v,w)=0$ for all
    $w\in T_xN\cap\xi_x$. The linear map
    $T_xN\to\mathbb R^q$, $w\mapsto(\eta_1(w),\ldots,\eta_q(w))$,
    has kernel $T_xN\cap\xi_x$, so the linear form
    $(\iota_v\omega)|_{T_xN}$ factors through it: there are
    $c_1,\ldots,c_q\in\mathbb R$ with
    $\omega(v,w)=-\sum_ic_i\eta_i(w)$ for all $w\in T_xN$. Then
    $\alpha=\iota_v\omega+\sum_ic_i\eta_i$ belongs to $T_xN^\circ$,
    and $\sharp_\Lambda(\alpha)=v$, since $\sharp_\Lambda$ vanishes
    on the $\eta_i$ and $\sharp_\Lambda(\iota_v\omega)=v$ for
    $v\in\xi_x$ (Proposition~\ref{prop:projectionFromStructure}).
    Thus $v\in T_xN^\perp$.

    Finally, since $T_xN^\perp\subseteq\xi_x$, the inclusion
    $T_xN^\perp\subseteq T_xN$ is equivalent to
    $(T_xN\cap\xi_x)^{\omega}\subseteq T_xN\cap\xi_x$.
\end{proof}

In the setting of uniform $m$-co-$q$-contact manifolds, the
characterization of isotropic and Legendrian submanifolds
simplifies further.

\begin{corollary}\label{cor:legendrian_uniform}
    Let $(M,\omega,\tau_1,\ldots,\tau_m,\lambda_1,\ldots,\lambda_q)$ be a
    $(2n+m+q)$-dimensional uniform $m$-co-$q$-contact manifold, with $q>0$, and let
    $j:N\longrightarrow M$ be a submanifold. Then:
    \begin{enumerate}
        \item $N$ is isotropic if and only if
        $j^*\lambda_i=0$, $i=1,\ldots,q$, and $j^*\tau_k=0$, $k=1,\ldots,m$.

        \item $N$ is Legendrian if and only if it is isotropic
        and $\dim N=n$.
    \end{enumerate}
\end{corollary}

\begin{proof}
Apply the preceding theorem to the almost cosymplectic structure of order
$m+q$ defined by $(\omega,\tau_1,\ldots,\tau_m,\lambda_1,\ldots,\lambda_q)$.
If $j^*\lambda_1=0$, then $j^*\omega=j^*\dd\lambda_1=\dd(j^*\lambda_1)=0$,
so the condition $j^*\omega=0$ is implied by the others.
\end{proof}

\begin{remark}
    For $m\geq1$, the condition $j^*\tau_k=0$ means that every
    isotropic submanifold lies, locally, in a level set
    $\{t_1=c_1,\ldots,t_m=c_m\}$ of the clocks, which is a
    uniform $q$-contact manifold. Thus isotropic and Legendrian
    submanifolds of a uniform $m$-co-$q$-contact manifold are
    those of its uniform $q$-contact slices; for cocontact
    manifolds ($m=q=1$), they are the Legendrian submanifolds of
    the contact slices $t=\mathrm{const}$.
\end{remark}

\section{Hamiltonian systems}\label{sec:hamiltonian}

In this section, we study Hamiltonian systems on almost
cosymplectic manifolds of order $q$ and on some distinguished subclasses.

\begin{definition}
    A \emph{$q$-order almost cosymplectic Hamiltonian system}
    is a tuple
    \[
        (M,\omega,\eta_1,\ldots,\eta_q,H),
    \]
    where $(M,\omega,\eta_1,\ldots,\eta_q)$ is an
    almost cosymplectic manifold of order $q$ and
    $H\in C^\infty(M)$ is a smooth function, called the
    \emph{Hamiltonian function}.
\end{definition}

We define the associated Hamiltonian vector field by means of
the bundle isomorphism $\flat$ introduced in
Proposition~\ref{prop:equiavelent_defs_almost_cosymp}.

\begin{definition}\label{def:almostHamVectorField}
    Let $(M,\omega,\eta_1,\ldots,\eta_q,H)$ be a
    $q$-order almost cosymplectic Hamiltonian system, and let
    $R_1,\ldots,R_q$ be the Reeb vector fields of its
    underlying almost cosymplectic structure. The
    \emph{$q$-order almost cosymplectic Hamiltonian vector
    field} associated with $H$ is the unique vector field
    $X_H$ satisfying
    \begin{equation}\label{eq:HamiltonianVectorField}
        \flat(X_H)
        =
        \dd H-\sum_{i=1}^q\bigl(R_i(H)+H\bigr)\eta_i.
    \end{equation}
\end{definition}
Equivalently, the
    Hamiltonian vector field $X_H$ is the unique vector field
    satisfying
    \begin{equation}\label{eq:HamiltonianVectorFieldEq}
        \begin{cases}
            \iota_{X_H}\omega
            =
            \dd H-\displaystyle\sum_{i=1}^q R_i(H)\eta_i,
            \\[6pt]
            \eta_k(X_H)=-H,
            \qquad k=1,\ldots,q.
        \end{cases}
    \end{equation}

We now focus on Hamiltonian vector fields on uniform
$q$-contact manifolds and relate them to Hamiltonian vector
fields on $k$-contact manifolds.

As described in \cite{Lucas}, a Hamiltonian vector field $X_{\mathbf h}$ on a
$k$-contact manifold $(M,\eta^1,\ldots,\eta^k)$, associated
with a Hamiltonian map
$\mathbf h=(h^1,\ldots,h^k)\in
C^\infty(M,\mathbb R^k)$, is characterized by
\begin{equation}\label{eq:k-contact-H}
    \iota_{X_{\mathbf h}}\eta^\alpha=-h^\alpha,
    \qquad
    \iota_{X_{\mathbf h}}\dd\eta^\alpha
    =
    \dd h^\alpha-\sum_{\beta=1}^k
    (R_\beta h^\alpha)\eta^\beta,
    \qquad \alpha=1,\ldots,k,
\end{equation}
where $R_1,\ldots, R_k$ are the Reeb vector fields of $M$.

The following proposition identifies the Hamiltonian vector
field defined above with a particular $k$-contact Hamiltonian
vector field, with $k=q$, when the underlying almost cosymplectic structure
is uniform. For uniform $q$-contact manifolds, this Hamiltonian
vector field associated with a scalar Hamiltonian was introduced
in \cite{zhao2026complete}; see also
\cite[Theorem~2.1 and Definition~2.3]{deLeon2026geometric}.

\begin{proposition}\label{prop:uniform_q_contact_hamiltonian}
    Let $(M,\omega,\lambda_1,\ldots,\lambda_q)$ be a uniform
    $q$-contact manifold of dimension $2n+q$, $n\geq1$, satisfying
    \[
        \dd\lambda_i=\omega,
        \qquad i=1,\ldots,q.
    \]
    Let $H\in C^\infty(M)$, and let $X_H$ be the
    $q$-order almost cosymplectic Hamiltonian vector field
    associated with $H$. Then $X_H$ satisfies
    \[
        \lambda_i(X_H)=-H,
        \qquad
        \iota_{X_H}\dd\lambda_i
        =
        \dd H-\sum_{\beta=1}^q
        R_\beta(H)\lambda_\beta,
        \qquad i=1,\ldots,q.
    \]
    Consequently, $X_H$ is the $k$-contact Hamiltonian vector
    field, with $k=q$, associated with
    \[
        \mathbf h=(H,\ldots,H)
        \in C^\infty(M,\mathbb R^q).
    \]
\end{proposition}

\begin{proof}
    By the characterization of the almost cosymplectic
    Hamiltonian vector field, we have
    \[
        \lambda_i(X_H)=-H,
        \qquad i=1,\ldots,q,
    \]
    and
    \[
        \iota_{X_H}\omega
        =
        \dd H-\sum_{\beta=1}^q
        R_\beta(H)\lambda_\beta.
    \]
    Since the structure is uniform, $\dd\lambda_i=\omega$ for
    every $i$. Therefore,
    \[
        \iota_{X_H}\dd\lambda_i
        =
        \dd H-\sum_{\beta=1}^q
        R_\beta(H)\lambda_\beta,
        \qquad i=1,\ldots,q.
    \]
    Taking $h^i=H$ for every $i$, these equations agree with
    \eqref{eq:k-contact-H}. Hence $X_H$ satisfies the defining
    equations of the $k$-contact Hamiltonian vector field
    associated with $\mathbf h=(H,\ldots,H)$.
\end{proof}

We next consider the uniform $m$-co-$q$-contact geometric
framework developed in the previous sections. This framework
extends the preceding uniform $q$-contact setting by including
the additional closed $1$-forms
$\tau_1,\ldots,\tau_m$, which allow us to formulate
Hamiltonian systems with explicit time dependence.

More precisely, a uniform $m$-co-$q$-contact Hamiltonian
system is a particular case of the almost cosymplectic
Hamiltonian systems introduced above, in which the underlying
geometric structure is required to be uniform
$m$-co-$q$-contact.

\begin{definition}\label{def:uniform_m_co_q_contact_hamiltonian}
    A \emph{uniform $m$-co-$q$-contact Hamiltonian system}
    is a tuple
    \[
        (M,\omega,\tau_1,\ldots,\tau_m,
        \lambda_1,\ldots,\lambda_q,H),
    \]
    where
    $(M,\omega,\tau_1,\ldots,\tau_m,
    \lambda_1,\ldots,\lambda_q)$ is a uniform
    $m$-co-$q$-contact manifold and
    $H\in C^\infty(M)$ is a smooth function, called the
    \emph{Hamiltonian function}.
\end{definition}

As in the almost cosymplectic setting, the bundle
isomorphism $\flat$ associated with the uniform
$m$-co-$q$-contact structure allows us to define a
distinguished vector field for each Hamiltonian system.

\begin{definition}\label{def:UniformHamVectorField}
    Let
    \[
        (M,\omega,\tau_1,\ldots,\tau_m,
        \lambda_1,\ldots,\lambda_q,H)
    \]
    be a uniform $m$-co-$q$-contact Hamiltonian system, and
    let
    $R_{\tau_1},\ldots,R_{\tau_m},R_1,\ldots,R_q$
    be its Reeb vector fields. Fix constants
    $a_1,\ldots,a_m\in\mathbb R$. The
    \emph{uniform $m$-co-$q$-contact Hamiltonian vector field}
    associated with $H$ is the unique vector field $X_H$ determined by
    \begin{equation}\label{eq:HamiltonianVectorFieldEqTogether}
        \flat(X_H)
        =
        \dd H-\sum_{i=1}^q
        \bigl(R_i(H)+H\bigr)\lambda_i
        +\sum_{j=1}^m
        \bigl(a_j-R_{\tau_j}(H)\bigr)\tau_j.
    \end{equation}
\end{definition}

Equivalently,  the uniform $m$-co-$q$-contact Hamiltonian vector
    field $X_H$  is the unique
    vector field satisfying
    \begin{equation}\label{eq:HamiltonianVectorFieldEqSeparated}
        \begin{cases}
            \displaystyle
            \iota_{X_H}\omega
            =
            \dd H-\sum_{i=1}^q R_i(H)\lambda_i
            -\sum_{j=1}^m R_{\tau_j}(H)\tau_j,
            \\[8pt]
            \lambda_k(X_H)=-H,
            \qquad k=1,\ldots,q,
            \\[4pt]
            \tau_l(X_H)=a_l,
            \qquad l=1,\ldots,m.
        \end{cases}
    \end{equation}

 In Darboux coordinates
    $(t_1,\ldots,t_m,q^1,\ldots,q^n,p_1,\ldots,p_n,
    s_1,\ldots,s_q)$, the uniform
    $m$-co-$q$-contact Hamiltonian vector field $X_H$
    has the local expression
    \begin{align}\label{eq:hamiltonian_vector_field_coordinates}
        X_H
        ={}&
        \sum_{j=1}^m a_j\frac{\partial}{\partial t_j}
        +\sum_{i=1}^n
        \frac{\partial H}{\partial p_i}
        \frac{\partial}{\partial q^i}
        -\sum_{i=1}^n
        \left(
            \frac{\partial H}{\partial q^i}
            +p_i\sum_{k=1}^q
            \frac{\partial H}{\partial s_k}
        \right)
        \frac{\partial}{\partial p_i}+\sum_{k=1}^q
        \left(
            \sum_{i=1}^n p_i\frac{\partial H}{\partial p_i}
            -H
        \right)
        \frac{\partial}{\partial s_k}
    \end{align}
for the fixed constants $a_1,\ldots,a_m\in\mathbb R$.
Hence, a smooth curve $\gamma:I\longrightarrow M$ is an
    integral curve of $X_H$ if and only if, in a Darboux
    chart, its coordinate functions
    \[
        \gamma(r)=
        \bigl(
            t_1(r),\ldots,t_m(r),
            q^1(r),\ldots,q^n(r),
            p_1(r),\ldots,p_n(r),
            s_1(r),\ldots,s_q(r)
        \bigr)
    \]
    satisfy
    \begin{equation}\label{eq:IntegralCurvesHamVectorField}
        \begin{cases}
            \displaystyle
            \dot q^i=\frac{\partial H}{\partial p_i},
            & i=1,\ldots,n,\\[8pt]
            \displaystyle
            \dot p_i
            =-\left(
                \frac{\partial H}{\partial q^i}
                +p_i\sum_{k=1}^q
                \frac{\partial H}{\partial s_k}
            \right),
            & i=1,\ldots,n,\\[10pt]
            \displaystyle
            \dot s_k
            =\sum_{i=1}^n p_i
            \frac{\partial H}{\partial p_i}-H,
            & k=1,\ldots,q,\\[10pt]
            \dot t_j=a_j,
            & j=1,\ldots,m.
        \end{cases}
    \end{equation}

\begin{remark}
    When $q=1$, $m=1$, and $a_1=1$, the system
    \eqref{eq:IntegralCurvesHamVectorField} reduces to the
    standard cocontact Hamilton equations. Indeed, since
    $\dot t=1$, we may locally identify the Darboux coordinate
    $t$ with the curve parameter. The equations then become
    \[
        \dot q^i=\frac{\partial H}{\partial p_i},
        \qquad
        \dot p_i
        =-\left(
            \frac{\partial H}{\partial q^i}
            +p_i\frac{\partial H}{\partial s}
        \right),
        \qquad
        \dot s
        =\sum_{i=1}^n p_i\frac{\partial H}{\partial p_i}-H.
    \]
\end{remark}

\begin{remark}\label{rem:hamiltonian_jacobi_relation}
    The uniform $m$-co-$q$-contact Hamiltonian vector field
    $X_H$ is related to the Hamiltonian vector field associated
    with the Jacobi structure $(\Lambda,\mathcal E)$ introduced in
    Proposition~\ref{prop:jacobi_structure}. More precisely,
    with the convention
    \[
        X_H^{\mathrm{Jacobi}}
        =\sharp_\Lambda(\dd H)+H\mathcal E,
        \qquad
        \mathcal E=-\sum_{k=1}^q R_k,
    \]
    we have
    \[
        X_H
        =
        X_H^{\mathrm{Jacobi}}
        +\sum_{j=1}^m a_jR_{\tau_j}.
    \]

\end{remark}
\begin{proposition}\label{Pro5}
    Let
    $(M,\omega,\tau_1,\ldots,\tau_m,\lambda_1,\ldots,\lambda_q)$
    be a uniform $m$-co-$q$-contact manifold, $q\geq 1$, and let
    $H\in C^\infty(M)$ with associated Hamiltonian vector
    field $X_H$. Set
    \[
        R_\Sigma:=\sum_{i=1}^q R_i.
    \]
    Then the following statements hold:
    \begin{enumerate}
        \item[(i)]
        The $1$-forms $\lambda_i-\lambda_1$,
        $i=2,\ldots,q$, are closed and pointwise linearly
        independent.

        \item[(ii)]
        The distribution
        \[
            \mathcal K:=
            \bigcap_{i=2}^q\ker(\lambda_i-\lambda_1)
        \]
        is involutive and has constant rank $2n+m+1$.
        Hence, it is integrable. Moreover,
        \begin{equation}\label{eq:splitting_K}
             \mathcal K
            =
            \xi\oplus
            \operatorname{span}
            \{R_{\tau_1},\ldots,R_{\tau_m},R_\Sigma\},
        \end{equation}
        where
        \[
            \xi=
            \bigcap_{j=1}^m\ker\tau_j
            \cap
            \bigcap_{i=1}^q\ker\lambda_i.
        \]

        \item[(iii)]
        Every leaf $N$ of $\mathcal K$, regarded as an
        immersed connected submanifold of $M$, inherits
        a uniform $m$-co-$1$-contact structure
        \[
            \bigl(
                \omega|_N,\tau_1|_N,\ldots,\tau_m|_N,
                \lambda_1|_N
            \bigr).
        \]
        Equivalently, this is a uniform $m$-clock cocontact structure.
        Its Reeb vector fields are
        \[
            R_{\tau_1}|_N,\ldots,R_{\tau_m}|_N,R_\Sigma|_N.
        \]
        Furthermore,
        \[
            \lambda_i|_N=\lambda_1|_N,
            \qquad i=1,\ldots,q,
        \]
        so the induced structure does not depend on the
        choice of $\lambda_i$.

        \item[(iv)]
        The vector field $X_H$ is tangent to $\mathcal K$.
        Consequently, it induces a vector field $Y$ on
        every leaf $N$, and $Y$ is precisely the
        uniform $m$-clock cocontact Hamiltonian vector field associated
        with $h:=H|_N$ and the induced structure.
    \end{enumerate}
\end{proposition}

\begin{proof}
    \noindent\textbf{(i)}
    This follows from the fact that $\dd\lambda_i=\omega$ for all $i$ and that the $\lambda_i$ are linearly independent.

    \medskip
    \noindent\textbf{(ii)}
    By part (i), $\mathcal K$ is the common kernel of
    $q-1$ pointwise linearly independent closed $1$-forms.
    Consequently, it is involutive.

    We now show the splitting \eqref{eq:splitting_K}. Since
    $\lambda_i-\lambda_1$ vanishes on $\xi$, we have
    $\xi\subset\mathcal K$. Moreover,
    \[
        \lambda_i(R_{\tau_j})=0
        \qquad
        \text{for all }i,j,
    \]
    and
    \[
        \lambda_i(R_\Sigma)
        =\sum_{k=1}^q\lambda_i(R_k)=1.
    \]
    Therefore,
    \[
        R_{\tau_j}\in\mathcal K,\qquad R_\Sigma\in\mathcal K,
    \]
    and $\xi+
            \operatorname{span}
            \{R_{\tau_1},\ldots,R_{\tau_m},R_\Sigma\}\subseteq \mathcal K$.
    The vector fields $R_{\tau_1},\ldots,R_{\tau_m},R_\Sigma$ are
    pointwise linearly independent: indeed,
    \[
        \tau_j(R_{\tau_\ell})=\delta_{j\ell},
        \qquad
        \tau_j(R_\Sigma)=0,
        \qquad
        \lambda_1(R_\Sigma)=1.
    \]
    Furthermore, $\xi\cap\ker\omega=\{0\}$, and all these
    vector fields belong to $\ker\omega$. Hence
    \[
        \xi\cap
        \operatorname{span}\{R_{\tau_1},\ldots,R_{\tau_m},R_\Sigma\}
        =\{0\}.
    \]
    Since $\dim\xi=2n$, the direct sum on the right-hand
    side of \eqref{eq:splitting_K} has rank $2n+m+1$, equal to the rank of
    $\mathcal K$. This proves the splitting of $\mathcal K$.

    \medskip
    \noindent\textbf{(iii)}
    Let $N$ be a leaf of $\mathcal K$, and let
    $i_N:N\hookrightarrow M$ denote its inclusion.
    By part (ii),
    \[
        \dim N=2n+m+1.
    \]
    Since $TN=\mathcal K|_N$, we have
    \[
        (\lambda_i-\lambda_1)|_{TN}=0,
    \]
    and consequently
    \[
        i_N^*\lambda_i=i_N^*\lambda_1,
        \qquad i=1,\ldots,q.
    \]
    The forms $\tau_1|_N,\ldots,\tau_m|_N$ are closed,
    and
    \[
        \dd(i_N^*\lambda_1)=i_N^*\omega.
    \]

    To verify the nondegeneracy condition, recall that
    \[
        TN
        =
        \xi|_N\oplus
        \operatorname{span}
        \{R_{\tau_1}|_N,\ldots,R_{\tau_m}|_N,R_\Sigma|_N\}.
    \]
    The restriction $\omega|_{\xi}$ is symplectic.
    Furthermore, $\omega$ vanishes whenever one of its
    arguments belongs to $\ker\omega$. Thus
    \[
        \ker(\omega|_{TN})
        =
        \operatorname{span}
        \{R_{\tau_1}|_N,\ldots,R_{\tau_m}|_N,R_\Sigma|_N\}.
    \]
    On these vector fields, the restricted $1$-forms satisfy
    \[
        \tau_j(R_{\tau_\ell})=\delta_{j\ell},
        \qquad
        \tau_j(R_\Sigma)=0,
        \qquad
        \lambda_1(R_{\tau_j})=0,
        \qquad
        \lambda_1(R_\Sigma)=1.
    \]
    It follows that
    \[
        \tau_1|_N\wedge\cdots\wedge\tau_m|_N
        \wedge\lambda_1|_N\wedge(i_N^*\omega)^n
    \]
    is nowhere vanishing. Hence the restricted forms
    define a uniform $m$-co-$1$-contact structure on $N$.

    The displayed normalization relations, together with
    the fact that all these vector fields lie in
    $\ker(\omega|_{TN})$, show that
    $R_{\tau_1}|_N,\ldots,R_{\tau_m}|_N,R_\Sigma|_N$ are exactly the
    Reeb vector fields of the induced structure.

    \medskip
    \noindent\textbf{(iv)}
    By the defining equations for $X_H$,
    \[
        \lambda_i(X_H)=-H,
        \qquad i=1,\ldots,q.
    \]
    Consequently,
    \[
        (\lambda_i-\lambda_1)(X_H)=0
    \]
    for every $i=2,\ldots,q$. Therefore,
    $X_H\in\Gamma(\mathcal K)$, so $X_H$ is tangent to
    every leaf $N$.

    Let $Y$ be the induced vector field on $N$, so that
    \[
        Ti_N\circ Y=X_H\circ i_N.
    \]
    Put $h=i_N^*H$. Pulling back the Hamiltonian equation
    \[
        \iota_{X_H}\omega
        =
        \dd H-\sum_{i=1}^q R_i(H)\lambda_i
        -\sum_{j=1}^m R_{\tau_j}(H)\tau_j
    \]
    along $i_N$, and using $i_N^*\lambda_i=i_N^*\lambda_1$, gives
    \begin{align*}
        \iota_Y(i_N^*\omega)
        &=
        \dd h
        -(R_\Sigma(H)\circ i_N)i_N^*\lambda_1\\
        &\qquad
        -\sum_{j=1}^m
        (R_{\tau_j}(H)\circ i_N)i_N^*\tau_j.
    \end{align*}
    Because $R_\Sigma$ and $R_{\tau_j}$ are tangent to $N$, this
    becomes
    \begin{align*}
        \iota_Y \dd(\lambda_1|_N)
        &=
        \dd h-(R_\Sigma|_N)(h)\lambda_1|_N\\
        &\qquad
        -\sum_{j=1}^m
        (R_{\tau_j}|_N)(h)\tau_j|_N.
    \end{align*}
    In addition,
    \[
        \lambda_1|_N(Y)=-h,
        \qquad
        \tau_j|_N(Y)=a_j,
        \quad j=1,\ldots,m.
    \]
    These are precisely the uniform $m$-clock cocontact Hamiltonian
    equations for the Hamiltonian $h$ on $N$.

    Finally, uniqueness follows from the induced
    nondegeneracy condition. Indeed, the difference $Z$
    of two solutions satisfies
    \[
        \iota_Z\dd(\lambda_1|_N)=0,\qquad
        \lambda_1|_N(Z)=0,\qquad
        \tau_j|_N(Z)=0
    \]
    for every $j$. The first equation implies that
    $Z$ belongs to the span of the induced Reeb fields.
    The remaining equations force all its coefficients
    to vanish. Thus $Z=0$, proving uniqueness.
\end{proof}
    
In Darboux coordinates, the geometric content of
Proposition~\ref{Pro5} becomes particularly transparent.
The integral-curve equations are
\begin{align}
    \dot{t}_j &= a_j,
    \qquad j=1,\ldots,m, \notag\\
    \dot{q}^a &= \frac{\partial H}{\partial p_a},
    \qquad a=1,\ldots,n, \notag\\
    \dot{p}_a
    &= -\left(
        \frac{\partial H}{\partial q^a}
        +p_a\sum_{k=1}^q
        \frac{\partial H}{\partial s_k}
    \right),
    \qquad a=1,\ldots,n, \notag\\
    \dot{s}_k
    &= \sum_{a=1}^n p_a\frac{\partial H}{\partial p_a}-H,
    \qquad k=1,\ldots,q.
    \label{mH}
\end{align}
Here, all partial derivatives of $H$ are evaluated along
the integral curve.

The last equation in \eqref{mH} is independent of $k$.
Consequently,
\[
    \frac{\dd}{\dd r}(s_k-s_1)=0,
    \qquad k=2,\ldots,q.
\]
Thus, the differences $s_k-s_1$ are local first integrals
of the Hamiltonian vector field. In a Darboux chart, the
leaves of $\mathcal K$ are locally described by the level
sets
\[
    s_k=s_1+c_k,
    \qquad k=2,\ldots,q,
\]
where $c_2,\ldots,c_q$ are constants. Indeed, in these
coordinates,
\[
    \lambda_k-\lambda_1=\dd(s_k-s_1),
    \qquad k=2,\ldots,q.
\]

To describe the dynamics on such a leaf, write
$s=s_1$ and define the reduced Hamiltonian
\[
    H_{\mathbf c}(t_1,\ldots,t_m,q,p,s)
    :=
    H(t_1,\ldots,t_m,q,p,s,s+c_2,\ldots,s+c_q),
\]
where $\mathbf c=(c_2,\ldots,c_q)$ and
$q=(q^1,\ldots,q^n)$, $p=(p_1,\ldots,p_n)$.
By the chain rule,
\[
    \frac{\partial H_{\mathbf c}}{\partial s}
    =
    \sum_{k=1}^q
    \frac{\partial H}{\partial s_k}
    \bigg|_{s_1=s,\ s_k=s+c_k},
\]
whereas
\[
    \frac{\partial H_{\mathbf c}}{\partial q^a}
    =
    \frac{\partial H}{\partial q^a}
    \bigg|_{s_1=s,\ s_k=s+c_k},
    \qquad
    \frac{\partial H_{\mathbf c}}{\partial p_a}
    =
    \frac{\partial H}{\partial p_a}
    \bigg|_{s_1=s,\ s_k=s+c_k}.
\]
Similarly, for each $j=1,\ldots,m$,
\[
    \frac{\partial H_{\mathbf c}}{\partial t_j}
    =
    \frac{\partial H}{\partial t_j}
    \bigg|_{s_1=s,\ s_k=s+c_k}.
\]
All these identities follow by differentiating the
restriction of $H$ while holding the remaining independent
coordinates fixed.

It follows that the restriction of \eqref{mH} to a local
leaf of $\mathcal K$ is precisely the uniform
$m$-co-$1$-contact Hamiltonian system associated with
$H_{\mathbf c}$. In particular, the reduced equations are
\begin{align*}
    \dot{t}_j &= a_j,
    \qquad j=1,\ldots,m,\\
    \dot{q}^a &= \frac{\partial H_{\mathbf c}}{\partial p_a},\\
    \dot{p}_a
    &= -\left(
        \frac{\partial H_{\mathbf c}}{\partial q^a}
        +p_a\frac{\partial H_{\mathbf c}}{\partial s}
    \right),\\
    \dot{s}
    &= \sum_{a=1}^n p_a
       \frac{\partial H_{\mathbf c}}{\partial p_a}
       -H_{\mathbf c}.
\end{align*}
Thus, the reduced system has one contact coordinate $s$
and retains all $m$ time coordinates $t_1,\ldots,t_m$.
When $m=1$, it reduces to the usual single-time
cocontact Hamiltonian system.

Globally, one must distinguish the integrability of
$\mathcal K$ from the existence of global first integrals.
The $1$-forms $\lambda_k-\lambda_1$ are closed, but they
need not be exact. Hence the local functions $s_k-s_1$
need not extend to globally defined functions on $M$.
A global function $F_k$ satisfying
$\dd F_k=\lambda_k-\lambda_1$ exists precisely when
$\lambda_k-\lambda_1$ is exact. In that case, $F_k$ is
a global first integral of $X_H$, since
\[
    \dd F_k(X_H)
    =(\lambda_k-\lambda_1)(X_H)=0.
\]
For closed uniform $q$-contact manifolds ($m=0$, $q\geq2$),
Finamore proved, using Tischler's argument \cite{Tischler1970},
that $M$ fibers over the torus $\mathbb T^{q-1}$ and that the
characteristic foliations are suspensions of
$\mathbb Z^{q-1}$-actions on a closed contact manifold
\cite[Thm.~2.37]{finamore2024contact};
this is the global counterpart of the closedness of the
differences $\lambda_k-\lambda_1$ used here.
Without any exactness assumption, however, the foliation
$\mathcal K$ and the tangency property
$X_H\in\Gamma(\mathcal K)$ established in
Proposition~\ref{Pro5} remain valid. The local reduction
above therefore does not require global exactness. For first
integrals and dissipated quantities of time-dependent contact
systems, see also
\cite{GasetLopezGordonRivas2023,deLeonLainzLopezGordonRivas2023}.

\begin{remark}[Non-constant rates]\label{rem:nonconstant_rates}
    The constants $a_1,\ldots,a_m$ in
    Definition~\ref{def:UniformHamVectorField} can be replaced by
    arbitrary functions $a_j\in C^\infty(M)$: equation
    \eqref{eq:HamiltonianVectorFieldEqTogether} still defines a unique vector
    field $X_H$, now with $\tau_j(X_H)=a_j$. Since
    $\lambda_i(X_H)=-H$ for every $i$, Proposition~\ref{Pro5}
    holds without changes, with $a_j|_N$ as rates on each leaf.
    The energy balance becomes
    $X_H(H)=-H\sum_iR_i(H)+\sum_ja_jR_{\tau_j}(H)$, and the
    contraction rate of the volume form
    $\omega^n\wedge\tau_1\wedge\cdots\wedge\tau_m\wedge
    \lambda_1\wedge\cdots\wedge\lambda_q$ acquires the additional
    term $\sum_jR_{\tau_j}(a_j)$, because
    $\mathcal L_{X_H}\tau_j=\dd a_j$. This covers driving
    protocols with variable speed.
\end{remark}

\begin{remark}[Vector-valued Hamiltonians]\label{rem:vector_Hamiltonians}
    In $k$-contact geometry one also considers Hamiltonian vector
    fields associated with vector-valued Hamiltonians
    \cite{Lucas}. In the uniform setting, given
    $H_1,\ldots,H_q\in C^\infty(M)$, consider the equations
    \[
        \iota_X\omega
        =\dd H_i-\sum_{k=1}^qR_k(H_i)\lambda_k
        -\sum_{j=1}^mR_{\tau_j}(H_i)\tau_j,
        \qquad
        \lambda_i(X)=-H_i,
        \qquad
        \tau_j(X)=a_j,
    \]
    for $i=1,\ldots,q$ and $j=1,\ldots,m$. Since
    $\dd\lambda_i=\omega$ for every $i$, the right-hand sides of
    the first equations must coincide. Equivalently, the
    differences $F_i=H_i-H_1$ satisfy
    $\dd F_i|_\xi=0$. Under this compatibility condition there is
    a unique solution $X$, determined by
    \[
        \flat(X)
        =\dd H_1-\sum_{k=1}^q\bigl(R_k(H_1)+H_k\bigr)\lambda_k
        +\sum_{j=1}^m\bigl(a_j-R_{\tau_j}(H_1)\bigr)\tau_j.
    \]
    Now $(\lambda_i-\lambda_1)(X)=-F_i$, so $\mathcal K$ is no
    longer invariant unless all $F_i$ vanish: in Darboux
    coordinates, $\frac{\dd}{\dd r}(s_i-s_1)=-F_i$, while the
    equations for $(q,p)$ are those of the scalar Hamiltonian
    $H_1$. For instance, since $\xi$ is spanned by
    $\partial_{p_a}$ and $\partial_{q^a}+p_a\sum_k\partial_{s_k}$,
    any functions $F_i$ of $t$ and of the differences
    $s_k-s_1$ satisfy the compatibility condition, and then the
    parameters $c_i=s_i-s_1$ evolve according to the closed
    system $\dot c_i=-F_i(t(r),c)$, decoupled from $(q,p)$; it is autonomous
    when the $F_i$ do not depend on $t$. Vector-valued Hamiltonians thus
    allow the parameters of Section~\ref{sec:parameters} to drift;
    a systematic study is left for future work.
\end{remark}
\begin{corollary}\label{cor:reduction_and_derivative_dependence}
    Let $(M,\omega,\tau_1,\ldots,\tau_m,
    \lambda_1,\ldots,\lambda_q)$ be a uniform
    $m$-co-$q$-contact manifold, and let
    $H\in C^\infty(M)$ with associated Hamiltonian
    vector field $X_H$. Set
    \[
        R_\Sigma:=\sum_{k=1}^q R_k.
    \]
    Then the following statements hold.
    \begin{enumerate}
        \item[(a)]
        The foliation $\mathcal K$ defined in
        Proposition~\ref{Pro5} is invariant under $X_H$.
        Every leaf carries an induced uniform
        $m$-co-$1$-contact Hamiltonian system.
        Locally, these systems are parametrized by
        the constants
        \[
            c_k=s_k-s_1,\qquad k=2,\ldots,q.
        \]
        The local functions $s_k-s_1$ are first integrals,
        but they need not extend to global functions on $M$.

        \item[(b)]
        In Darboux coordinates, the dependence of the
        components of $X_H$ on the derivatives
        $\partial H/\partial s_k$ occurs only through
        their sum
        \[
            R_\Sigma(H)=\sum_{k=1}^q R_k(H)
            =\sum_{k=1}^q\frac{\partial H}{\partial s_k}.
        \]

        \item[(c)]
        On each local leaf, the reduced dynamics are
        governed by the Hamiltonian $H_{\mathbf c}$
        defined above. The coordinates $s_k$ have the
        same evolution, and their differences remain
        constant. Different leaves may, however, have
        different reduced Hamiltonians.
    \end{enumerate}
\end{corollary}

\begin{proof}
    Part (a) follows from
    Proposition~\ref{Pro5}(iii)--(iv) and the local
    description of the foliation given above.

    For (b), recall that the Hamiltonian vector field
    has the coordinate expression
    \[
        X_H =
        \sum_{j=1}^m a_j\frac{\partial}{\partial t_j}
        +\sum_{a=1}^n\frac{\partial H}{\partial p_a}
            \frac{\partial}{\partial q^a}
        -\sum_{a=1}^n
        \left(
            \frac{\partial H}{\partial q^a}
            +p_a\sum_{k=1}^q
            \frac{\partial H}{\partial s_k}
        \right)
        \frac{\partial}{\partial p_a}
        +\sum_{k=1}^q
        \left(
            \sum_{a=1}^n p_a\frac{\partial H}{\partial p_a}
            -H
        \right)
        \frac{\partial}{\partial s_k}.
    \]
    Thus, the derivatives with respect to the variables
    $s_k$ enter only through their sum $R_\Sigma(H)$. For $m=0$
    this agrees with the Lagrangian observation of
    \cite{leok2026noether} that the $q$-contact Herglotz
    equations depend only on $\sum_k\partial L/\partial z_k$.

    Part (c) follows from the local reduction established
    above: on each leaf, $s_k=s_1+c_k$, and the reduced
    Hamiltonian is $H_{\mathbf c}$. Consequently, all
    the coordinates $s_k$ have the same derivative,
    while the constants $\mathbf c$ distinguish the
    reduced systems.
\end{proof}

\section{Two applications: driving protocols and parameter families}
\label{sec:applications}

In this section we develop in detail two of the applications
mentioned in the introduction. They show that the two kinds of
additional one-forms of a uniform $m$-co-$q$-contact structure
have a direct physical meaning. The closed forms
$\tau_1,\ldots,\tau_m$, together with the prescribed rates
$a_1,\ldots,a_m$, describe the driving protocols of the
thermodynamics of small systems (Section~\ref{sec:protocols}),
while the additional primitives $\lambda_2,\ldots,\lambda_q$
describe families of dissipative systems depending on conserved
parameters (Section~\ref{sec:parameters}). In each case we
single out which of the structures introduced in this paper is
the appropriate one.

\subsection{Driving protocols in the thermodynamics of small systems}
\label{sec:protocols}

\subsubsection{Protocols and the first law}

In the thermodynamics of small systems (colloidal particles in
optical traps, biomolecules pulled by optical tweezers or atomic
force microscopes, micro-electromechanical devices), the energy
of the system depends on a number of external control
parameters
\[
    \boldsymbol\varpi=(\varpi^1,\ldots,\varpi^m),
\]
such as the stiffness and the position of an optical trap, the
length of a stretched molecule or the temperature of the
surrounding fluid. An experiment is described by a
\emph{protocol}, that is, by a prescribed time dependence
$r\mapsto\boldsymbol\varpi(r)$ of these parameters, and the
central object of the theory is the energy balance along the
resulting trajectories
\cite{Sekimoto1998,Sekimoto2010,Seifert2012}. Following
Sekimoto, if $E(\boldsymbol\varpi,q,p)$ denotes the energy of
the system, its change along a trajectory splits as
\begin{equation}\label{eq:first_law_Sekimoto}
    \dd E=\dbar W+\dbar\mathcal Q,
    \qquad
    \dbar W
    =\sum_{j=1}^m\frac{\partial E}{\partial\varpi^j}\,
    \dd\varpi^j,
\end{equation}
where $\dbar W$ is the work performed on the system by the
external agent that changes the parameters, and
$\dbar\mathcal Q=\dd E-\dbar W$ is the heat absorbed by the
system from the surrounding medium (negative when energy is
dissipated). The work is precisely the part of the energy
change due to the explicit dependence of $E$ on the control
parameters. Typical protocols move each parameter on its own
time scale: for instance, the trap position may be dragged at
constant speed while the stiffness is ramped slowly, and in
microscopic heat engines the stiffness and the temperature are
varied periodically \cite{SchmiedlSeifert2008,BlickleBechinger2012}.

\subsubsection{The appropriate geometric structure}

The protocol is encoded in a uniform $m$-co-$1$-contact
structure, that is, a uniform $m$-co-$q$-contact structure with
$q=1$ (a uniform $m$-clock cocontact structure), in which each control
parameter is assigned its own clock. 
Let $Q$ be the
configuration manifold of the system, $\dim Q=n$, and consider
\[
    M=C\times T^*Q\times\mathbb R,
    \qquad
    \tau_j=\dd t_j,
    \qquad
    \lambda=\dd s-\theta_Q,
    \qquad
    \omega=-\dd\theta_Q=\dd\lambda,
\]
where $\theta_Q$ is the pullback of the tautological $1$-form
of $T^*Q$, and $C$ is the manifold of clocks, with coordinates
$(t_1,\ldots,t_m)$. Two cases are relevant:
\begin{itemize}
    \item $C=\mathbb R^m$, for protocols with a beginning and an
    end (ramps, dragging, quenches);

    \item $C=\mathbb T^m$, with $t_j$ an angle and $\tau_j=\dd t_j$
    closed but not exact, for periodic protocols. If the
    periods of the different parameters are incommensurate,
    there is no global time function compatible with all of
    them, and the intrinsic definition of uniform
    $m$-co-$q$-contact structures, which only requires the
    $\tau_j$ to be closed, is essential.
\end{itemize}
In both cases
$(M,\omega,\tau_1,\ldots,\tau_m,\lambda)$ is a uniform
$m$-co-$1$-contact manifold. For every chart of $Q$, with induced
cotangent coordinates $(q^a,p_a)$, the functions $(t_j,q^a,p_a,s)$ are
Darboux coordinates (with $t_j$ angular when $C=\mathbb T^m$); they are
global when $Q$ admits a global chart, for instance $Q=\mathbb R^n$.
The Reeb vector fields are $R_{\tau_j}=\pder{}{t_j}$ and $R=\pder{}s$. 
A protocol is specified by smooth functions $\varphi_j$
on the corresponding clock factors and rates $a_j$, through
\[
    \varpi^j(r)=\phi_j\bigl(t_j(r)\bigr),
    \qquad
    t_j(r)=t_j(0)+a_jr,
\]
which is exactly the prescription $\tau_j(X_H)=a_j$ of
Definition~\ref{def:UniformHamVectorField}. Dissipation is
described, as in contact mechanics, by the dependence of the
Hamiltonian on the action variable $s$. We consider
Hamiltonians of the form
\begin{equation}\label{eq:protocol_Hamiltonian}
    H(t,q,p,s)=E(t,q,p)+\Gamma(t)\,s,
\end{equation}
where $E$ is the energy of the system, depending on the clocks
through the control parameters, and $\Gamma\geq0$ is a
dissipation rate, which may itself be controlled (for instance,
through the temperature dependence of the viscosity of the
fluid).

\begin{remark}\label{rem:why_structure}
    We comment on the reasons for this choice.
    \begin{enumerate}
        \item[(a)] \emph{Why several clocks ($m\geq1$).} All the
        parameters could be absorbed into a single time,
        producing a cocontact system ($m=q=1$) with Hamiltonian
        $H(t,q,p,s)$. The description with $m$ clocks keeps each
        parameter as a separate geometric direction, with its
        own Reeb vector field $R_{\tau_j}$ and rate $a_j$. As a
        consequence, the work splits canonically into the
        contributions of the individual parameters
        (Proposition~\ref{prop:protocol_first_law}), different
        time scales are kept apart (the quasi-static limit of
        one parameter is $a_j\to0$ with the others fixed), and
        periodic protocols with incommensurate periods are
        described globally on $\mathbb T^m$.

        \item[(b)] \emph{Why one action variable ($q=1$).}
        Several action variables with the uniform condition
        $\dd\lambda_i=\omega$ do not provide new local
        dynamics: by Proposition~\ref{Pro5} and
        Corollary~\ref{cor:reduction_and_derivative_dependence},
        all the $s_i$ evolve identically, the dynamics only
        depends on $\sum_iR_i(H)$, and every leaf of the
        foliation $\mathcal K$ carries a uniform
        $m$-co-$1$-contact system. For instance, two
        dissipation mechanisms $\Gamma_1s_1+\Gamma_2s_2$ act
        exactly as a single one with rate $\Gamma_1+\Gamma_2$:
        on the leaf $s_2=s_1+c$ the reduced Hamiltonian is
        $E+(\Gamma_1+\Gamma_2)s+\Gamma_2c$, and the constant
        $\Gamma_2c$ only affects $\dot s$.
        The heat exchanged through each mechanism can be
        computed along the trajectories, but it is not encoded
        in the separate variables $s_i$. What several action
        variables do describe is a family of systems depending
        on conserved parameters; see
        Section~\ref{sec:parameters}.

        \item[(c)] \emph{Limitations.} Baths acting on
        different degrees of freedom (for instance, two
        reservoirs at different temperatures coupled to
        different modes, or Nos\'e--Hoover chains
        \cite{Nose1984,Hoover1985,MartynaKleinTuckerman1992})
        are not described by the uniform condition, and require non-uniform structures such as
        the $q$-general structures of
        Definition~\ref{def:qgeneral}. Moreover, the present
        framework is deterministic: the fluctuating force,
        whose intensity is fixed by the temperature of the bath
        through the fluctuation--dissipation relation, is not
        included. The description therefore applies to the
        deterministic part of the dynamics, which governs the mean position and momentum in linear systems and the low-temperature regime (the energetics, being quadratic in the state, also involves the fluctuations). Within it, the temperature
        enters only through the dissipation rate $\Gamma$.
    \end{enumerate}
    In the language of Section~\ref{sec:Gstructures}, the
    structure is a $G_{n,m+1}$-structure with group
    $\Sp(2n,\mathbb R)\times\{\Id_{m+1}\}$, locally modeled on
    $H_{2n+1}\times\mathbb R^m$.
\end{remark}

\subsubsection{Energy balances}

The first result is intrinsic and holds for any uniform
$m$-co-$q$-contact Hamiltonian system.

\begin{proposition}\label{prop:energy_balance_H}
    Let
    $(M,\omega,\tau_1,\ldots,\tau_m,\lambda_1,\ldots,\lambda_q,H)$
    be a uniform $m$-co-$q$-contact Hamiltonian system, with
    rates $a_1,\ldots,a_m$. Then
    \begin{equation}\label{eq:energy_balance_H}
        X_H(H)
        =-H\sum_{i=1}^qR_i(H)
        +\sum_{j=1}^ma_j\,R_{\tau_j}(H).
    \end{equation}
    Moreover, the volume form
    $\Omega=\omega^n\wedge\tau_1\wedge\cdots\wedge\tau_m
    \wedge\lambda_1\wedge\cdots\wedge\lambda_q$ satisfies
    \begin{equation}\label{eq:contraction_rate}
        \mathcal L_{X_H}\Omega
        =-(n+1)\Bigl(\sum_{i=1}^qR_i(H)\Bigr)\Omega.
    \end{equation}
\end{proposition}

\begin{proof}
    Contracting the first equation of
    \eqref{eq:HamiltonianVectorFieldEqSeparated} with $X_H$
    gives
    \[
        0=\omega(X_H,X_H)
        =X_H(H)-\sum_{i=1}^qR_i(H)\lambda_i(X_H)
        -\sum_{j=1}^mR_{\tau_j}(H)\tau_j(X_H),
    \]
    and \eqref{eq:energy_balance_H} follows from
    $\lambda_i(X_H)=-H$ and $\tau_j(X_H)=a_j$.

    For \eqref{eq:contraction_rate}, we work in Darboux
    coordinates. Since every term of $\omega^n$ contains all
    the factors $\dd q^a$, the terms $p_a\,\dd q^a$ of the
    $\lambda_i$ do not contribute to $\Omega$, so $\Omega$ is a
    constant multiple of the coordinate volume form. Hence
    $\mathcal L_{X_H}\Omega=(\operatorname{div}X_H)\,\Omega$,
    where $\operatorname{div}$ is the coordinate divergence.
    From the local expression in
    Equation~\eqref{eq:hamiltonian_vector_field_coordinates},
    \begin{align*}
        \operatorname{div}X_H
        ={}&
        \sum_{a=1}^n\frac{\partial^2H}{\partial q^a\partial p_a}
        -\sum_{a=1}^n\left(
        \frac{\partial^2H}{\partial p_a\partial q^a}
        +\sum_{k=1}^q\frac{\partial H}{\partial s_k}
        +p_a\sum_{k=1}^q
        \frac{\partial^2H}{\partial p_a\partial s_k}\right)\\
        &+\sum_{k=1}^q\left(
        \sum_{a=1}^np_a
        \frac{\partial^2H}{\partial s_k\partial p_a}
        -\frac{\partial H}{\partial s_k}\right)
        =-(n+1)\sum_{k=1}^q\frac{\partial H}{\partial s_k},
    \end{align*}
    which is \eqref{eq:contraction_rate}, since
    $R_k=\pder{}{s_k}$.
\end{proof}

Equation~\eqref{eq:energy_balance_H} separates the change of $H$
into a dissipative term and a sum of contributions
$a_jR_{\tau_j}(H)$, one for each clock. However, $H$ includes
the term $\Gamma s$, which is not part of the energy of the
system. The physically meaningful balance is the one for $E$,
which takes exactly the form \eqref{eq:first_law_Sekimoto}.

\begin{proposition}[First law]\label{prop:protocol_first_law}
    Let $H=E(t,q,p)+\Gamma(t)\,s$ be as in
    \eqref{eq:protocol_Hamiltonian}, with rates
    $a_1,\ldots,a_m$. Along every integral curve of $X_H$,
    \begin{equation}\label{eq:protocol_first_law}
        \frac{\dd E}{\dd r}
        =\dot W+\dot{\mathcal Q},
        \qquad
        \dot W=\sum_{j=1}^m\dot W_j,
        \quad
        \dot W_j=a_j\frac{\partial E}{\partial t_j},
        \qquad
        \dot{\mathcal Q}=-\Gamma\sum_{a=1}^np_a\frac{\partial E}{\partial p_a}.
    \end{equation}
    Here $\dot W_j$ is the power supplied through the $j$-th
    control parameter, and $\dot{\mathcal Q}=\frac{\dd E}{\dd r}-\dot W$ is,
    by \eqref{eq:first_law_Sekimoto}, the rate of heat absorbed
    by the system. If, moreover,
    $E=K+V$ with
    $K=\frac12\sum_{a,b}g^{ab}(q)p_ap_b$ for a Riemannian metric
    $g$ on $Q$ (the inverse mass tensor) and $V=V(t,q)$, then
    \[
        \dot{\mathcal Q}=-2\,\Gamma K\leq0,
    \]
    that is, heat is always released to the medium. Finally,
    $R_{\tau_j}(H)=\partial E/\partial t_j
    +s\,\partial\Gamma/\partial t_j$, so the clock terms in
    \eqref{eq:energy_balance_H} coincide with the work terms
    $\dot W_j$ when the dissipation rate does not depend on the
    clocks.
\end{proposition}

\begin{proof}
    Since $E$ does not depend on $s$, the local expression of
    $X_H$ (Equation~\eqref{eq:hamiltonian_vector_field_coordinates}),
    with $\partial H/\partial p_a=\partial E/\partial p_a$,
    $\partial H/\partial q^a=\partial E/\partial q^a$ and
    $\partial H/\partial s=\Gamma$, gives
    \[
        X_H(E)
        =\sum_{j=1}^ma_j\frac{\partial E}{\partial t_j}
        +\sum_{a=1}^n\frac{\partial E}{\partial p_a}
        \frac{\partial E}{\partial q^a}
        -\sum_{a=1}^n\left(
        \frac{\partial E}{\partial q^a}+\Gamma p_a\right)
        \frac{\partial E}{\partial p_a}
        =\sum_{j=1}^ma_j\frac{\partial E}{\partial t_j}
        -\Gamma\sum_{a=1}^np_a\frac{\partial E}{\partial p_a}.
    \]
    If $E=K+V$, then $\sum_ap_a\,\partial E/\partial p_a
    =\sum_ap_a\,\partial K/\partial p_a=2K$ by Euler's theorem
    for homogeneous functions. The last assertion is immediate
    from \eqref{eq:protocol_Hamiltonian}, since $R_{\tau_j}=
    \pder{}{t_j}$ in Darboux coordinates.
\end{proof}

\begin{corollary}[Passivity: a Kelvin--Planck-type inequality]
\label{cor:protocol_second_law}
    In the situation of Proposition~\ref{prop:protocol_first_law},
    with $E=K+V$ and $\Gamma\geq0$, let $\gamma$ be an integral
    curve of $X_H$ and write
    $W(r_1)=\int_0^{r_1}\dot W\,\dd r$ and
    $\mathcal Q(r_1)=\int_0^{r_1}\dot{\mathcal Q}\,\dd r$. Then:
    \begin{enumerate}
        \item[(a)] $W(r_1)\geq E(\gamma(r_1))-E(\gamma(0))$ for every
        $r_1\geq0$;

        \item[(b)] if $E\circ\gamma$ is periodic with period
        $r_0$ (for instance, a periodic steady response to a
        periodic protocol), then the work performed on the
        system over one period is
        $W(r_0)=-\mathcal Q(r_0)=\int_0^{r_0}2\Gamma K\,\dd r\geq0$;

        \item[(c)] if $E\circ\gamma$ is bounded on $[0,\infty)$
        (for instance, a quasi-periodic steady response to a
        protocol on $\mathbb T^m$), then
        $\liminf_{r_1\to\infty}W(r_1)/r_1\geq0$.
    \end{enumerate}
Consequently, every cyclic process has nonnegative net
work over one period. For processes with bounded energy,
the long-time lower average work rate is nonnegative.
Thus, although transient work extraction may occur,
sustained work extraction is excluded within the
deterministic model considered here. This statement uses only $\Gamma\geq0$ and the form $E=K+V$ of the energy: in this deterministic model the heat is always released, $\dot{\mathcal Q}=-2\Gamma K\leq0$, and the temperature of the bath enters only through the function $\Gamma$.
\end{corollary}

\begin{proof}
    Integrating \eqref{eq:protocol_first_law} gives
    $E(\gamma(r_1))-E(\gamma(0))=W(r_1)+\mathcal Q(r_1)$, and $\mathcal Q(r_1)\leq0$
    because $\dot{\mathcal Q}=-2\Gamma K\leq0$. This proves (a); (b)
    follows by taking $r_1=r_0$; and (c) follows from (a) by
    dividing by $r_1$.
\end{proof}

\begin{remark}
    By \eqref{eq:contraction_rate}, the volume form
    $\Omega$ contracts at the rate $(n+1)\Gamma$; the
    $(q,p)$-directions contribute $n\Gamma$ and the auxiliary
    action direction contributes $\Gamma$. The physically
    meaningful quantity is the contraction rate $n\Gamma$ of the
    phase space $(q,p)$ of the system: in deterministic
    thermostatted dynamics (for instance, Nos\'e--Hoover
    thermostats \cite{Nose1984,Hoover1985}), it is the phase-space
    contraction rate of the physical variables that is related to
    entropy production \cite{EvansSearles2002,BravettiTapias2016}. Here it is
    determined by the dissipation rate alone; it depends on the
    protocol only through a possible clock dependence of
    $\Gamma$, as for a temperature protocol.
\end{remark}

\subsubsection{Example: a colloidal particle in a moving optical trap}\label{subsec:colloidal_trap}

Consider a particle of mass $\mu$ in a harmonic optical trap
immersed in a fluid, a standard system in experimental
stochastic thermodynamics
\cite{SchmiedlSeifert2008,BlickleBechinger2012,Seifert2012}.
We control three parameters: the stiffness $\kappa$ of the trap,
the position $q_0$ of its center, and the temperature $T$ of the
fluid, which affects the friction coefficient. Take $Q=\mathbb R$
and $m=3$, so that
\[
    M=C\times T^*\mathbb R\times\mathbb R,
    \qquad
    C=\mathbb R^3\ \text{or}\ \mathbb T^3,
\]
with the uniform $3$-co-$1$-contact structure described above,
and the Hamiltonian
\[
    H=\frac{p^2}{2\mu}
    +\frac12\,\kappa(t_1)\bigl(q-q_0(t_2)\bigr)^2
    +\zeta(t_3)\,s,
\]
where $\kappa(t_1)>0$, $q_0(t_2)$ and $\zeta(t_3)=\zeta(T(t_3))>0$
are the protocol functions, and $a=(a_1,a_2,a_3)$ are their
rates. The Hamilton equations
\eqref{eq:IntegralCurvesHamVectorField} are
\begin{gather*}
    \dot t_j=a_j,
    \qquad
    \dot q=\frac p\mu,
    \qquad
    \dot p=-\kappa(t_1)\bigl(q-q_0(t_2)\bigr)-\zeta(t_3)\,p,
    \\
    \dot s=\frac{p^2}{2\mu}
    -\frac12\kappa(t_1)\bigl(q-q_0(t_2)\bigr)^2-\zeta(t_3)\,s,
\end{gather*}
that is, with $t_j(0)=0$,
\[
    \mu\ddot q+\mu\zeta(a_3r)\,\dot q
    +\kappa(a_1r)\bigl(q-q_0(a_2r)\bigr)=0,
\]
the deterministic equation of a damped particle in a trap whose
stiffness, position, and friction follow the protocol. By
Proposition~\ref{prop:protocol_first_law}, with
$E=p^2/(2\mu)+\frac12\kappa(t_1)(q-q_0(t_2))^2$, the energy balance
splits as
\[
    \frac{\dd E}{\dd r}
    =\underbrace{\frac{a_1}{2}\,\kappa'(t_1)\bigl(q-q_0(t_2)\bigr)^2}
    _{\dot W_1\ (\text{stiffness})}
    \;\underbrace{-\,a_2\,\kappa(t_1)\,q_0'(t_2)\bigl(q-q_0(t_2)\bigr)}
    _{\dot W_2\ (\text{position})}
    \;\underbrace{-\,\zeta(t_3)\frac{p^2}{\mu}}
    _{\dot{\mathcal Q}\ (\text{heat})},
\]
and $\dot W_3=0$: changing the temperature does no work on the
particle, and it affects the energy only through the heat term.
These are exactly the expressions of the work for the stiffness
and the position of the trap used in stochastic energetics
\cite{Sekimoto2010,Seifert2012}, here obtained from the
geometry: each contribution is $a_jR_{\tau_j}(E)$, associated
with the Reeb vector field of the corresponding clock. On the
other hand, the balance \eqref{eq:energy_balance_H} for $H$
contains the additional term
$a_3\,\zeta'(t_3)\,s=a_3R_{\tau_3}(H)-a_3R_{\tau_3}(E)$,
which is due to the dependence of the dissipation rate on the
clock $t_3$ and has no interpretation as work.

Two particular protocols illustrate the role of the clocks.
\begin{itemize}
    \item \emph{Dragging the trap.} With $\kappa$ and $\zeta$
    constant and $q_0(t_2)=t_2$, the trap moves at speed $a_2$.
    The steady state is $q=a_2r-\mu\zeta a_2/\kappa$, $p=\mu a_2$,
    along which the work rate
    $\dot W_2=\mu\zeta a_2^2$ equals minus the heat rate
    $-\dot{\mathcal Q}=\zeta p^2/\mu$: the work supplied by the moving
    trap is entirely dissipated into the fluid, and it vanishes
    in the quasi-static limit $a_2\to0$.

    \item \emph{Periodic modulation.} If the stiffness and the
    temperature are modulated periodically, as in the
    micrometer-sized heat engine of \cite{BlickleBechinger2012},
    the clocks $t_1$ and $t_3$ are angles, $C$ contains a torus
    factor, and the forms $\tau_1,\tau_3$ are not exact. When the
    two periods are incommensurate, the protocol lives on a
    $2$-torus and has no global time. By
    Corollary~\ref{cor:protocol_second_law}, in the
    deterministic description every bounded response absorbs
    nonnegative net work on average, consistent with the fact that the extraction of
    work by such an engine relies on the thermal fluctuations,
    which are not included in this framework
    (Remark~\ref{rem:why_structure}(c)).
\end{itemize}


\subsection{Parameter-dependent families of dissipative systems (\texorpdfstring{$q>1$}{q>1})}
\label{sec:parameters}

By Proposition~\ref{Pro5}, several action variables with the
uniform condition $\dd\lambda_i=\omega$ produce no new local
dynamics: every leaf of the foliation $\mathcal K$ carries a
uniform $m$-co-$1$-contact system, and the leaves are labeled
by the local first integrals $c_i=s_i-s_1$. We now show that
this is exactly what is needed to describe a whole family of
dissipative systems depending on $q-1$ conserved parameters by
means of a single geometric object. This is the geometric
counterpart of a standard device in the study of
parameter-dependent systems, namely, regarding the parameters
as additional state variables with $\dot c=0$. It is used in
the reduction to a center manifold in the presence of
parameters, in numerical continuation of bifurcations, and in
uncertainty quantification and parameter estimation
\cite{Kuznetsov2004}.

\subsubsection{Parameters as leaves of the foliation \texorpdfstring{$\mathcal K$}{K}}
Let $C=\mathbb R^m$ or $\mathbb T^m$, and consider
\[
M=C\times T^*Q\times\mathbb R^q.
\]
Using the canonical one-form $\theta_Q$ on $T^*Q$,
we define
\[
\tau_j=\pi_C^*\vartheta_j,\qquad
\lambda_i=ds_i-\pi_{T^*Q}^*\theta_Q,\qquad
\omega=-\pi_{T^*Q}^*(d\theta_Q).
\]
Here $\vartheta_j=\dd t_j$, $j=1,\ldots,m$, where
$t_1,\ldots,t_m$ are the standard coordinates on $C$
(circle-valued if $C=\mathbb T^m$), so that the
$\vartheta_j$ are closed, pointwise linearly independent
one-forms on $C$.
These forms are globally defined and determine a
uniform $m$-co-$q$-contact structure.

The variables $s_1,\ldots,s_q$ are global coordinates
on the $\mathbb R^q$ factor. In contrast, the cotangent
coordinates $(q^a,p_a)$ are only local in general.
In any local cotangent chart, the structural forms
have the standard Darboux expressions
\[
\tau_j=dt_j,\qquad
\lambda_i=ds_i-\sum_{a=1}^n p_a\,dq^a,\qquad
\omega=\sum_{a=1}^n dq^a\wedge dp_a.
\]

Each leaf of $\mathcal K$ is globally described by
\[
L_c=\{s_i-s_1=c_i,\quad i=2,\ldots,q\},
\]
where $c=(c_2,\ldots,c_q)\in\mathbb R^{q-1}$.
It is identified with $C\times T^*Q\times\mathbb R$
through the map
\[
\Phi_c(x,s)=(x,s,s+c_2,\ldots,s+c_q).
\]
On this leaf, the induced structure is the uniform
$m$-clock cocontact structure determined by
$(\tau_1,\ldots,\tau_m,ds-\theta_Q)$.
\begin{proposition}\label{prop:parameter_families}
    Let $F\colon C\times T^*Q\times\mathbb R\times
    \mathbb R^{q-1}\to\mathbb R$,
    $(t,q,p,s,c)\mapsto F_c(t,q,p,s)$, be a smooth family of
    uniform $m$-clock cocontact Hamiltonians depending on parameters
    $c=(c_2,\ldots,c_q)$, and define $H\in C^\infty(M)$ by
    \begin{equation}\label{eq:family_Hamiltonian}
        H(t,q,p,s_1,\ldots,s_q)
        =F_{(s_2-s_1,\ldots,s_q-s_1)}(t,q,p,s_1).
    \end{equation}
    Then, for every $c\in\mathbb R^{q-1}$ and every choice of
    rates $a_1,\ldots,a_m$, the restriction of $X_H$ to the
    leaf $\{s_i-s_1=c_i\}$ is the uniform $m$-clock cocontact Hamiltonian
    vector field of $F_c$. Conversely, every $H\in C^\infty(M)$
    is of the form \eqref{eq:family_Hamiltonian} for a unique
    family $F$, namely
    $F_c(t,q,p,s)=H(t,q,p,s,s+c_2,\ldots,s+c_q)$.
\end{proposition}

\begin{proof}
    By Proposition~\ref{Pro5} and the discussion that follows
    it, the restriction of $X_H$ to the leaf $c$ is the
    uniform $m$-clock cocontact Hamiltonian vector field of the reduced
    Hamiltonian
    \[
        H_{\mathbf c}(t,q,p,s)=H(t,q,p,s,s+c_2,\ldots,s+c_q).
    \]
    By
    \eqref{eq:family_Hamiltonian},
    $H_{\mathbf c}(t,q,p,s)=F_c(t,q,p,s)$. The converse follows
    from the same identity, since the map
    $(s_1,\ldots,s_q)\mapsto(s_1,s_2-s_1,\ldots,s_q-s_1)$ is a
    linear isomorphism.
\end{proof}

Thus a single uniform $m$-co-$q$-contact Hamiltonian system is
the same thing as a $(q-1)$-parameter family of $m$-clock cocontact
Hamiltonian systems. Note that the momentum equations only
involve $\sum_iR_i(H)=\partial F_c/\partial s$, in agreement
with Corollary~\ref{cor:reduction_and_derivative_dependence}.
The parameters $c_i=s_i-s_1$ are global real-valued
first integrals, linear in the global coordinates of
the $\mathbb R^q$ factor.
 Hence every Runge--Kutta method preserves them
exactly, and the whole family can be integrated with a single
vector field without any drift of the parameters. Moreover,
the sensitivity of a trajectory with respect to $c_i$ is
obtained by applying the linearized flow of $X_H$ to the
initial variation $R_i=\pder{}{s_i}$, $i\geq2$, which changes
$c_i$ by one unit and leaves the other initial data unchanged.

\subsubsection{Parameters as frozen clocks}

The regauging of Proposition~\ref{prop:Gregauging} gives a
second interpretation, which relates this subsection to the
previous one.

\begin{proposition}\label{prop:frozen_clocks}
    Let $(M,\omega,\tau_1,\ldots,\tau_m,\lambda_1,\ldots,
    \lambda_q)$ be a uniform $m$-co-$q$-contact manifold, and put
    $\sigma_i=\lambda_i-\lambda_1$, $i=2,\ldots,q$. Then
    \[
        (M,\omega,\tau_1,\ldots,\tau_m,\sigma_2,\ldots,\sigma_q,
        \lambda_1)
    \]
    is a uniform $(m+q-1)$-co-$1$-contact manifold, with Reeb
    vector fields $R_{\tau_j}$, $R_{\sigma_i}=R_i$
    $(i\geq2)$ and $R'=\sum_{k=1}^qR_k$. For every
    $H\in C^\infty(M)$, the uniform $m$-co-$q$-contact
    Hamiltonian vector field of $H$ with rates
    $(a_1,\ldots,a_m)$ coincides with the uniform
    $(m+q-1)$-co-$1$-contact Hamiltonian vector field of $H$
    with rates $(a_1,\ldots,a_m,0,\ldots,0)$.
\end{proposition}

\begin{proof}
    The forms $\sigma_i$ are closed, and the new family of
    one-forms is obtained from the old one by an invertible
    constant matrix, so the nondegeneracy condition is
    preserved. The Reeb vector fields are checked directly:
    $\sigma_j(R_i)=\lambda_j(R_i)-\lambda_1(R_i)=\delta_{ji}$ and
    $\lambda_1(R_i)=0$ for $i,j\geq2$, while $\sigma_j(R')=0$ and
    $\lambda_1(R')=1$. The Hamiltonian equations of the new
    structure with rates $(a,0)$ are
    \[
        \iota_X\omega
        =\dd H-R'(H)\lambda_1
        -\sum_{i=2}^qR_i(H)\sigma_i
        -\sum_{j=1}^mR_{\tau_j}(H)\tau_j,
        \]
        \[
        \lambda_1(X)=-H,
        \quad
        \sigma_i(X)=0,
        \quad
        \tau_j(X)=a_j.
    \]
    Since $R'(H)\lambda_1+\sum_{i\geq2}R_i(H)(\lambda_i-\lambda_1)
    =\sum_{i=1}^qR_i(H)\lambda_i$, and the conditions
    $\lambda_1(X)=-H$, $\sigma_i(X)=0$ are equivalent to
    $\lambda_i(X)=-H$ for every $i$, these are exactly the
    equations \eqref{eq:HamiltonianVectorFieldEqSeparated}.
\end{proof}

Hence the parameters $c_i$ are clocks whose rate is zero, while
the protocols of Section~\ref{sec:protocols} are clocks with
nonzero rates. This suggests a natural extension: prescribing
a small nonzero rate $\sigma_i(X)=\varepsilon_i$ for the new
clocks produces slowly drifting parameters
$c_i(r)=c_i(0)+\varepsilon_ir$. This is the setting of the slow
passage through a bifurcation (dynamic bifurcations), now with
dissipation and within a single uniform structure.

\subsubsection{Example: an uncertain damping coefficient}

Take $m=0$, $q=2$, and $Q=\mathbb R$. Assume
$\zeta_0>0$, and consider the Hamiltonian
\[
H=\frac{p^2}{2\mu}+V(q)
+\zeta_0s_1+(s_2-s_1)s_1.
\]
Let
\[
c=s_2-s_1.
\]
The full geometric model is defined on
$T^*\mathbb R\times\mathbb R^2$. For the
dissipative family, we restrict to the open invariant
subset
\[
M_+=\{(q,p,s_1,s_2):s_2-s_1>-\zeta_0\}.
\]
This restriction is again a uniform $2$-contact
manifold.

The Hamiltonian is the family
\[
F_c(q,p,s)=\frac{p^2}{2\mu}+V(q)+(\zeta_0+c)s.
\]
Indeed,
\[
R_1(H)+R_2(H)=\zeta_0+(s_2-s_1),
\]
and the Hamiltonian equations give
\[
\mu\ddot q+\mu(\zeta_0+c)\dot q+V'(q)=0,
\qquad
c=s_2-s_1=\mathrm{const}.
\]
Thus every leaf is a damped oscillator with strictly
positive damping coefficient $\zeta_0+c$.

The whole dissipative family, with
$c\in(-\zeta_0,\infty)$, is described by one
Hamiltonian vector field on $M_+$. By Proposition \ref{prop:protocol_first_law}, applied on each leaf to $F_c$,
the energy
\[
E=\frac{p^2}{2\mu}+V(q)
\]
satisfies
\[
\dot E=-(\zeta_0+c)\frac{p^2}{\mu}\leq0.
\]
Moreover, by
Proposition~\ref{prop:energy_balance_H}, the volume form of the full four-dimensional
uniform $2$-contact manifold contracts at the rate
$2(\zeta_0+c)$, whereas the physical $(q,p)$
phase-space area contracts at the rate $\zeta_0+c$.
Both rates are positive on $M_+$.

\subsubsection{Example: the relative phase of a biharmonic driving}

When the parameter is a phase, the corresponding one-form is
closed but not exact, and the parameter is circle-valued. A
physically relevant instance is the directed transport of a
damped particle in a symmetric periodic potential driven by a
biharmonic force, whose direction and magnitude are controlled
by the relative phase of the two harmonics (the ratchet effect)
\cite{FlachYevtushenkoZolotaryuk2000,DenisovFlachHanggi2014}.

Let $\mathbb S^1_\nu=\mathbb R/(2\pi/\nu)\mathbb Z$ and
consider the $5$-dimensional manifold
\[
    M=\mathbb S^1_\nu\times T^*\mathbb R\times\mathbb R\times
    \mathbb S^1,
\]
with coordinates $(t,q,p,s,\varphi)$, where $t$ and
$\varphi$ are angular, and the one-forms
\[
    \tau=\dd t,
    \qquad
    \lambda_1=\dd s-p\,\dd q,
    \qquad
    \lambda_2=\dd s+\dd\varphi-p\,\dd q,
    \qquad
    \omega=\dd q\wedge\dd p.
\]
Then $\dd\tau=0$, $\dd\lambda_1=\dd\lambda_2=\omega$, and
$\omega\wedge\tau\wedge\lambda_1\wedge\lambda_2$ is a volume
form, so this is a uniform $1$-co-$2$-contact manifold, with
Reeb vector fields
\[
    R_\tau=\pder{}{t},
    \qquad
    R_1=\pder{}{s}-\pder{}{\varphi},
    \qquad
    R_2=\pder{}{\varphi}.
\]
Locally, $(t,q,p,s_1=s,s_2=s+\varphi)$ are Darboux
coordinates, but $\lambda_2-\lambda_1=\dd\varphi$ and
$\tau=\dd t$ are not exact: neither the time nor the parameter
$\varphi$ is a global real function. Consider the Hamiltonian
\[
H=\frac{p^2}{2\mu}+V(q)-qF_1\cos(\nu t)-qF_2\cos(2\nu t+\varphi)+\zeta s,
\]
with $V$ periodic (for instance, $V(q)=-V_0\cos q$), and rate
$a=1$. Then $R_1(H)+R_2(H)=\zeta$, and the Hamiltonian
equations give $\dot\varphi=0$ and
\[
    \mu\ddot q+\mu\zeta\,\dot q+V'(q)
    =F_1\cos(\nu r)+F_2\cos(2\nu r+\varphi),
\]
where we have taken $t(0)=0$. The leaves of $\mathcal K$ are
$\{\varphi=\text{const}\}$, and each of them is the
biharmonically driven damped particle with relative phase
$\varphi$. The entire family over the circle of phases is a
single uniform $1$-co-$2$-contact Hamiltonian system, on a
manifold in which both the time and the phase are angular
variables. Here, $\varphi$ is a first
integral only as a circle-valued function: there is no global
function $F$ with $\dd F=\lambda_2-\lambda_1$. This is a
concrete instance of the distinction between the global
foliation $\mathcal K$ and the existence of global first
integrals discussed after Proposition~\ref{Pro5}. The average
velocity of the particle, which measures the directed current,
is a function on the circle of phases, and its dependence on
$\varphi$ is the object of study in the theory of ratchets
\cite{DenisovFlachHanggi2014}.

\begin{remark}
    The two subsections of this section correspond to the two
    kinds of additional one-forms of a uniform
    $m$-co-$q$-contact structure: the closed forms $\tau_j$,
    with nonzero rates, describe driving protocols, while the
    extra primitives $\lambda_i$, $i\geq2$, describe conserved
    parameters, that is, clocks with zero rate. By
    Proposition~\ref{prop:Gregauging}, the distinction between
    the two depends only on the choice of rates, and not on the
    underlying $G_{n,m+q}$-structure. Physically distinct
    dissipation mechanisms acting on different degrees of
    freedom remain outside the uniform theory
    (Remark~\ref{rem:why_structure}(c)).
\end{remark}

\section{Almost cosymplectic structures of order \texorpdfstring{$q$}{q} as \texorpdfstring{$G$}{G}-structures}
\label{sec:Gstructures}

In this section we interpret the geometric structures
considered in the paper as $G$-structures. For each of them we
determine whether it is a $G$-structure, compute its structure
group and, where relevant, describe the defining differential
conditions in terms of the intrinsic torsion. Since the
uniform $m$-co-$q$-contact structures involve $m+q$ one-forms,
throughout this section we denote by $N$ the total order of an
almost cosymplectic structure, so that $\dim M=2n+N$ and the
structural one-forms are $\eta_1,\ldots,\eta_N$.

\subsection{Preliminaries on \texorpdfstring{$G$}{G}-structures}

Let $M$ be a smooth manifold of dimension $D$, and let
$V=\mathbb R^D$. A \emph{linear frame} at $x\in M$ is a
linear isomorphism $u:V\to T_xM$. The collection of all
linear frames forms the frame bundle
$\operatorname{Fr}(M)\to M$, which is a principal
$\operatorname{GL}(V)$-bundle with right action
$u\cdot a=u\circ a$.

Let $G\subset\operatorname{GL}(V)$ be a closed Lie subgroup.
A \emph{$G$-structure} on $M$ is a principal $G$-subbundle
$P\subset\operatorname{Fr}(M)$, or equivalently, a reduction
of the structure group of the tangent bundle from
$\operatorname{GL}(V)$ to $G$. We refer to
\cite{Sternberg1964,Kobayashi1972,Fujimoto1972}
for general background on $G$-structures.

\medskip
\noindent\textbf{Structures defined by tensors.}

Let $\sigma_0$ be a fixed collection of tensors of prescribed
types on $V$. The group $\operatorname{GL}(V)$ acts naturally
on the corresponding tensor spaces. We denote by
\[
    G=\operatorname{Stab}(\sigma_0)
    =
    \{a\in\operatorname{GL}(V):a\cdot\sigma_0=\sigma_0\}
\]
the stabilizer of the model $\sigma_0$.

Suppose that $\sigma$ is a collection of smooth tensor fields
of the same types on $M$ and that, at every point $x\in M$,
the tensor collection $\sigma_x$ belongs to the
$\operatorname{GL}(V)$-orbit of $\sigma_0$. Equivalently,
for every $x\in M$, there exists a linear frame
$u:V\to T_xM$ such that
\[
    u^*\sigma_x=\sigma_0,
\]
where the pullback is understood componentwise according
to the tensor types.

The corresponding set of adapted frames is
\[
    P_\sigma
    =
    \{u\in\operatorname{Fr}(M):u^*\sigma_x=\sigma_0,
    \text{ where }x=\pi(u)\}.
\]
When $P_\sigma$ is a smooth subbundle of
$\operatorname{Fr}(M)$, it is a $G$-structure on $M$.
In the situations considered below, the existence of smooth
local adapted frames guarantees this regularity.

Conversely, a $G$-structure $P$ determines a collection
of tensor fields of the prescribed types by transporting
the model $\sigma_0$ to each tangent space. More precisely,
for $u\in P_x$, we define
\[
    \sigma_x=(u^{-1})^*\sigma_0.
\]
This definition is independent of the choice of $u$,
because $\sigma_0$ is invariant under the action of $G$.

Thus, a smooth tensor structure of constant linear type
determines a reduction of the frame bundle to the stabilizer
of its linear model, and conversely such a reduction
determines the corresponding tensor structure.

An important point is that the linear type must be constant.
If the tensor collection has pointwise invariants that vary
from point to point, its values may belong to different
$\operatorname{GL}(V)$-orbits. In that case, the collection
need not define a $G$-structure for a single fixed subgroup
$G$.

\medskip
\noindent\textbf{Intrinsic torsion.}

Let $\mathfrak g\subset\mathfrak{gl}(V)$ be the Lie algebra
of $G$. Consider the alternation map
\[
    \partial:
    \operatorname{Hom}(V,\mathfrak g)
    \longrightarrow
    \operatorname{Hom}(\Lambda^2V,V),
\]
defined by
\[
    (\partial S)(u,v)=S(u)v-S(v)u.
\]
Its kernel
\[
    \mathfrak g^{(1)}=\ker\partial
\]
is called the \emph{first prolongation} of $\mathfrak g$.
The quotient
\[
    H^{0,2}(\mathfrak g)
    =
    \frac{\operatorname{Hom}(\Lambda^2V,V)}
    {\partial\operatorname{Hom}(V,\mathfrak g)}
\]
is called the \emph{intrinsic torsion space} of the
$G$-structure.

To explain this construction, let $P$ be a $G$-structure
on $M$ and let $\nabla$ be a linear connection compatible
with $P$, that is, a $G$-connection. Its torsion tensor is
\[
    T^\nabla(X,Y)
    =
    \nabla_XY-\nabla_YX-[X,Y].
\]
Using a frame $u\in P_x$, the torsion at $x$ determines
an element of $\operatorname{Hom}(\Lambda^2V,V)$.
Its equivalence class modulo
$\partial\operatorname{Hom}(V,\mathfrak g)$
does not depend on the choice of the compatible
connection.

Indeed, if $\nabla$ and $\widetilde\nabla$ are two
$G$-connections, their difference is a tensor
$A\in\Omega^1(M,\mathfrak g_P)$, where
$\mathfrak g_P=P\times_G\mathfrak g$ is the adjoint
bundle associated with the $G$-structure. Their torsions
therefore differ by
\[
\begin{aligned}
    T^{\widetilde\nabla}(X,Y)-T^\nabla(X,Y)
    &=
    A(X)Y-A(Y)X.
\end{aligned}
\]
In a frame of $P$, this difference belongs to
$\partial\operatorname{Hom}(V,\mathfrak g)$.
Consequently, the corresponding classes in
$H^{0,2}(\mathfrak g)$ coincide.

The resulting connection-independent class is called
the \emph{intrinsic torsion} of the $G$-structure.
More precisely, it defines a section of the associated
bundle
\[
    P\times_G H^{0,2}(\mathfrak g)
    \longrightarrow M.
\]
Its vanishing is equivalent to the existence of a
torsion-free connection compatible with $P$.
Thus intrinsic torsion measures the obstruction to
the existence of a torsion-free $G$-connection.
It does not, in general, measure the full curvature
of a compatible connection or the flatness of the
$G$-structure. These are additional geometric
properties; see
\cite{Sternberg1964,Fujimoto1972,Salamon1989}.

For $G$-structures defined by differential forms,
intrinsic torsion also provides a useful way to express
their differential conditions. Let $\varphi_0$ be a
$G$-invariant $r$-form on $V$, and let $\varphi$ be
the corresponding differential form on $M$.
Since $\nabla$ is compatible with the $G$-structure,
we have
\[
    \nabla\varphi=0.
\]
The exterior derivative of $\varphi$ is therefore
determined algebraically by the torsion of $\nabla$.
More precisely, for vector fields
$X_0,\ldots,X_r$, we have
\[
\begin{aligned}
    \dd\varphi(X_0,\ldots,X_r)
    =
    \sum_{0\leq a<b\leq r}
    (-1)^{a+b+1}
    \varphi\bigl(
        T^\nabla(X_a,X_b),
        X_0,\ldots,\widehat X_a,\ldots,
        \widehat X_b,\ldots,X_r
    \bigr),
\end{aligned}
\]
where the omitted arguments are indicated by hats,
and the remaining arguments retain their original order.
Here the sign corresponds to the torsion convention
adopted above.

In particular, the exterior derivatives of the
$G$-invariant forms depend only on the intrinsic torsion.
This observation is useful in the present setting because
the differential conditions
\[
    \dd\omega=0,\qquad
    \dd\tau_j=0,\qquad
    \dd\lambda_i=\omega
\]
can be studied as algebraic restrictions on the
intrinsic torsion of the associated $G$-structure.

Thus the intrinsic torsion provides a common algebraic
framework for examining the differential properties
of the geometric structures considered in this paper.

\subsection{The linear model and the structure group}

Throughout, $n\geq1$ and $N\geq0$. Consider the vector space
\[
    V=V_{n,N}=V_\xi\oplus V_{\mathcal R},
    \qquad
    V_\xi=\mathbb R^{2n},
    \qquad
    V_{\mathcal R}=\mathbb R^N,
\]
with basis
\[
    (e_1,\ldots,e_n,f_1,\ldots,f_n,r_1,\ldots,r_N)
\]
and dual basis
$(e^1,\ldots,e^n,f^1,\ldots,f^n,r^1,\ldots,r^N)$. The
\emph{model almost cosymplectic structure of order $N$} is
\begin{equation}\label{eq:Gmodel}
    \omega_0=\sum_{a=1}^ne^a\wedge f^a,
    \qquad
    \eta_A^0=r^A,
    \quad A=1,\ldots,N.
\end{equation}
Clearly
$\omega_0^n\wedge\eta_1^0\wedge\cdots\wedge\eta_N^0\neq0$,
$\omega_0^{n+1}=0$, $\ker\omega_0=V_{\mathcal R}$ and
$\bigcap_A\ker\eta_A^0=V_\xi$.

\begin{lemma}\label{lem:Gnormalform}
    Let $U$ be a real vector space of dimension $2n+N$, let
    $\omega\in\wedge^2U^*$, and let
    $\eta_1,\ldots,\eta_N\in U^*$ satisfy
    $\omega^n\wedge\eta_1\wedge\cdots\wedge\eta_N\neq0$ and
    $\omega^{n+1}=0$. Then there is a linear isomorphism
    $u\colon V\to U$ such that $u^*\omega=\omega_0$ and
    $u^*\eta_A=\eta_A^0$ for every $A$.
\end{lemma}

\begin{proof}
    By Proposition~\ref{prop:equiavelent_defs_almost_cosymp},
    $U=\xi\oplus\mathcal R$, with
    $\xi=\bigcap_A\ker\eta_A$ and $\mathcal R=\ker\omega$,
    the restriction $\omega|_\xi$ is symplectic, and there is a
    unique basis $R_1,\ldots,R_N$ of $\mathcal R$ with
    $\eta_A(R_B)=\delta_{AB}$. Choose a symplectic basis
    $(\epsilon_a,\phi_a)$ of $(\xi,\omega|_\xi)$ and define $u$ by
    $u(e_a)=\epsilon_a$, $u(f_a)=\phi_a$, $u(r_A)=R_A$.
\end{proof}

\begin{theorem}\label{thm:Ggroup}
    The stabilizer of the model \eqref{eq:Gmodel} in $\GL(V)$
    is
    \[
        G_{n,N}
        :=\Stab(\omega_0,\eta_1^0,\ldots,\eta_N^0)
        =\left\{
        \begin{pmatrix}B&0\\0&\Id_N\end{pmatrix}
        \;\middle|\;
        B\in\Sp(2n,\mathbb R)\right\}
        \cong\Sp(2n,\mathbb R).
    \]
    Its Lie algebra is
    $\gfrak_{n,N}=\spfrak(2n,\mathbb R)\oplus0$, of dimension
    $n(2n+1)$.
\end{theorem}

\begin{proof}
    Let $a\in\GL(V)$ satisfy $a^*\omega_0=\omega_0$ and
    $a^*\eta_A^0=\eta_A^0$. Since
    $\omega_0(av,aw)=\omega_0(v,w)$ for all $w$ and $a$ is
    onto, $a(\ker\omega_0)=\ker\omega_0$, i.e.,
    $a(V_{\mathcal R})=V_{\mathcal R}$. Since
    $\eta_A^0(aw)=\eta_A^0(w)$, $a$ preserves
    $\bigcap_A\ker\eta_A^0=V_\xi$. For each $r_B$ we have
    $ar_B\in V_{\mathcal R}$ and
    $\eta_A^0(ar_B)=\delta_{AB}$, hence $ar_B=r_B$, so
    $a|_{V_{\mathcal R}}=\Id_N$. Finally,
    $B:=a|_{V_\xi}$ preserves the symplectic form
    $\omega_0|_{V_\xi}$, so $B\in\Sp(2n,\mathbb R)$.
    Conversely, every such block matrix preserves $\omega_0$
    and the $\eta_A^0$.
\end{proof}

\begin{theorem}\label{thm:Gequivalence}
    Let $M$ be a manifold of dimension $2n+N$. There is a
    natural bijection between almost cosymplectic structures
    of order $N$ on $M$ and $G_{n,N}$-structures on $M$.
    To $(\omega,\eta_1,\ldots,\eta_N)$ corresponds the bundle
    of \emph{adapted frames}
    \[
        P=\bigl\{u=(\epsilon_1,\ldots,\epsilon_n,
        \phi_1,\ldots,\phi_n,R_1,\ldots,R_N)\bigr\},
    \]
    where $(\epsilon_a,\phi_a)$ runs over the symplectic bases
    of $(\xi,\omega|_\xi)$ and $R_1,\ldots,R_N$ are the Reeb
    vector fields. In particular, the Reeb vector fields
    $R_A=u(r_A)$, the horizontal distribution $\xi=u(V_\xi)$
    and the Reeb distribution $\mathcal R=u(V_{\mathcal R})$
    are the objects canonically associated with the
    $G_{n,N}$-structure.
\end{theorem}

\begin{proof}
    Lemma~\ref{lem:Gnormalform} shows that
    $(\omega,\eta_A)$ is pointwise of constant type
    \eqref{eq:Gmodel}. Smooth local adapted frames exist:
    take the Reeb vector fields and a local symplectic frame
    of the symplectic vector bundle $(\xi,\omega|_\xi)$.
    The result follows from the general principle recalled
    above and Theorem~\ref{thm:Ggroup}.
\end{proof}

\begin{remark}
    For $N=0$ we recover almost symplectic structures, with
    $G=\Sp(2n,\mathbb R)$. For $N=1$ we obtain the classical
    group $\Sp(2n,\mathbb R)\times\{1\}$ of almost
    cosymplectic structures, which after imposing the
    corresponding torsion conditions gives cosymplectic or
    contact structures
    \cite{libermann1987symplectic,Blair2010}.
\end{remark}

\begin{remark}\label{rem:Gprolongation}
    The structures considered here are of infinite type.
    Indeed, let $S\in\gfrak_{n,N}^{(1)}$. For
    $r\in V_{\mathcal R}$ and $v\in V$, we have $S(v)r=0$,
    because $\gfrak_{n,N}$ annihilates $V_{\mathcal R}$;
    hence $S(r)v=S(v)r=0$ and $S(r)=0$. Thus $S$ is determined
    by its restriction to $V_\xi$, which lies in
    $\spfrak(2n,\mathbb R)^{(1)}$, and
    \[
        \gfrak_{n,N}^{(k)}
        \cong\spfrak(2n,\mathbb R)^{(k)}
        \cong S^{k+2}(V_\xi^*),
        \qquad k\geq1.
    \]
    The nonvanishing of all higher prolongations shows that
the $G_{n,N}$-structure is of infinite type in the formal
sense. Consequently, its local equivalence problem is not
of finite type. This is consistent with the infinite-dimensional
local symmetry pseudogroup of the standard symplectic model.
\end{remark}

\begin{remark}
    Since $\Sp(2n,\mathbb R)$ deformation retracts onto
    $\Un(n)$, a manifold $M$ of dimension $2n+N$ admits an
    almost cosymplectic structure of order $N$ if and only if
    $TM\cong\xi\oplus\varepsilon^N$, where $\varepsilon^N$ is
    the trivial bundle of rank $N$ and $\xi$ is a vector
    bundle admitting a complex structure. For instance, every
    parallelizable manifold of dimension $2n+N$, in particular
    every Lie group of that dimension, admits such a
    structure. The differential conditions defining the
    uniform structures impose additional, genuinely global,
    restrictions.
\end{remark}

\begin{remark}\label{rem:Gmetric}
    The maximal compact subgroup of $G_{n,N}$ is
    $\Un(n)\times\{\Id_N\}$. A further reduction to this group
    always exists, and it is equivalent to the choice of a
    Riemannian metric $g$ and a $(1,1)$-tensor field
    $\varphi$ such that
    \begin{gather*}
        \varphi^2=-\Id+\sum_A\eta_A\otimes R_A,
        \qquad
        \omega(X,Y)=g(X,\varphi Y),\\
        g(\varphi X,\varphi Y)
        =g(X,Y)-\sum_A\eta_A(X)\eta_A(Y).
    \end{gather*}
    This is a \emph{metric $f$-structure with complemented
    frames} in the sense of Yano, Goldberg--Yano, and Blair
    \cite{Yano1963,GoldbergYano1970,Blair1970}. Thus every
    almost cosymplectic manifold of order $N$ carries
    compatible metric $f$-structures. Up to the usual
    normalization conventions, a uniform $q$-contact structure
    with a compatible metric is a metric $f$-structure with
    complemented frames whose fundamental $2$-form satisfies
    $\dd\eta_1=\cdots=\dd\eta_q=\omega$ (an almost
    $\mathcal S$-structure), and it is one of Blair's
    $\mathcal S$-structures when normality is added
    \cite{Blair1970}. Similarly, $q$-cosymplectic structures
    with compatible metrics correspond to almost
    $\mathcal C$-structures. This provides a bridge between
    the present setting and the Riemannian literature on
    $\mathcal S$- and $\mathcal C$-manifolds.
\end{remark}

\subsection{Intrinsic torsion and the differential conditions}

Let
\[
    V=V_\xi\oplus V_{\mathcal R},
    \qquad
    \dim V_\xi=2n,\quad
    \dim V_{\mathcal R}=N,
\]
be the linear model of an almost cosymplectic structure
of order $N$. We denote by $\omega_0$ the model
presymplectic form and by
$\eta_1^0,\ldots,\eta_N^0$ the corresponding independent
one-forms. Thus
\[
    \ker\omega_0=V_{\mathcal R},
    \qquad
    V_\xi=\bigcap_{A=1}^N\ker\eta_A^0,
\]
and $\omega_0|_{V_\xi}$ is symplectic.

We first identify the intrinsic torsion space of the
associated $G_{n,N}$-structure in terms of the exterior
derivatives of its defining forms. This will allow us
to express the differential conditions defining the
different geometric structures of the paper in terms
of intrinsic torsion.

Denote by $\Lambda^3_0V^*$ the subspace of
$\Lambda^3V^*$ consisting of the three-forms whose
restriction to $\Lambda^3V_{\mathcal R}$ vanishes.
Define
\[
    \Phi:
    \operatorname{Hom}(\Lambda^2V,V)
    \longrightarrow
    \Lambda^3_0V^*
    \oplus(\Lambda^2V^*)^{\oplus N}
\]
by
\[
    \Phi(T)=
    \left(
        \mathfrak S_{x,y,z}
        \omega_0(T(x,y),z),
        \bigl(\eta_A^0\circ T\bigr)_{A=1}^N
    \right),
\]
where $\mathfrak S$ denotes the cyclic sum.

\begin{proposition}\label{prop:Gtorsion}
    The following statements hold:
    \begin{enumerate}
        \item[(a)]
        The map $\Phi$ vanishes on
        $\partial\operatorname{Hom}(V,\mathfrak g_{n,N})$.
        Consequently, it induces a linear map
        \[
            \overline\Phi:
            H^{0,2}(\mathfrak g_{n,N})
            \longrightarrow
            \Lambda^3_0V^*
            \oplus(\Lambda^2V^*)^{\oplus N}.
        \]

        \item[(b)]
        The map $\Phi$ is surjective.

        \item[(c)]
        The induced map $\overline\Phi$ is a
        $G_{n,N}$-equivariant linear isomorphism.

        \item[(d)]
        Let $P$ be the $G_{n,N}$-structure determined
        by an almost cosymplectic structure
        $(\omega,\eta_1,\ldots,\eta_N)$ of order $N$.
        If $\nabla$ is any $G_{n,N}$-connection with
        torsion $T$, then
        \[
        \begin{aligned}
            \dd\omega(X,Y,Z)
            &=
            \mathfrak S_{X,Y,Z}
            \omega(T(X,Y),Z),\\
            \dd\eta_A(X,Y)
            &=\eta_A(T(X,Y)).
        \end{aligned}
        \]
    \end{enumerate}
    Consequently, the intrinsic torsion of an almost
    cosymplectic structure of order $N$ is completely
    determined by
    \[
        \bigl(\dd\omega,(\dd\eta_A)_{A=1}^N\bigr).
    \]
\end{proposition}

\begin{proof}
    \noindent\textbf{(a)}
    Recall that
    \[
        \mathfrak g_{n,N}
        =
        \left\{
            \begin{pmatrix}
                A&0\\
                0&0
            \end{pmatrix}
            :
            A\in\mathfrak{sp}(V_\xi,\omega_0)
        \right\}.
    \]
    In particular, every
    $b\in\mathfrak g_{n,N}$ satisfies
    \[
        b(V)\subset V_\xi,
        \qquad
        b|_{V_{\mathcal R}}=0,
    \]
    and
    \[
        \omega_0(bu,v)+\omega_0(u,bv)=0.
    \]

    Let $S\in\operatorname{Hom}(V,\mathfrak g_{n,N})$.
    For any $x,y\in V$, we have
    \[
        \eta_A^0(S(x)y-S(y)x)=0,
        \qquad A=1,\ldots,N,
    \]
    because the image of every element of
    $\mathfrak g_{n,N}$ lies in $V_\xi$.

    For the first component, expand the cyclic sum:
    \[
    \begin{aligned}
        \mathfrak S_{x,y,z}
        \omega_0(S(x)y-S(y)x,z)
        =&
        \omega_0(S(x)y,z)-\omega_0(S(x)z,y)\\
        &+\omega_0(S(y)z,x)-\omega_0(S(y)x,z)+\omega_0(S(z)x,y)-\omega_0(S(z)y,x).
    \end{aligned}
    \]
    The two terms involving $S(x)$ add up to
    \[
        \omega_0(S(x)y,z)+\omega_0(y,S(x)z)=0.
    \]
    The same argument applies to the terms involving
    $S(y)$ and $S(z)$. Therefore
    \[
        \Phi(\partial S)=0.
    \]
    This proves that $\Phi$ descends to the quotient
    $H^{0,2}(\mathfrak g_{n,N})$.

    \medskip
    \noindent\textbf{(b)}
    We first observe that the first component of
    $\Phi(T)$ always vanishes on
    $\Lambda^3V_{\mathcal R}$.
    Indeed, if $r_1,r_2,r_3\in V_{\mathcal R}$,
    then
    \[
    \begin{aligned}
        &\mathfrak S_{r_1,r_2,r_3}
        \omega_0(T(r_1,r_2),r_3)=0,
    \end{aligned}
    \]
    because $\omega_0$ annihilates
    $V_{\mathcal R}$ in either argument.
    Thus
    \[
        \operatorname{Im}\Phi
        \subset
        \Lambda^3_0V^*
        \oplus(\Lambda^2V^*)^{\oplus N}.
    \]

    We now prove the reverse inclusion.
    Let
    \[
        \alpha\in\Lambda^3_0V^*,
        \qquad
        \beta_A\in\Lambda^2V^*,
        \quad A=1,\ldots,N.
    \]
    Since $\omega_0|_{V_\xi}$ is nondegenerate,
    it identifies $V_\xi$ with $V_\xi^*$.
    We use this identification to construct
    a skew-symmetric bilinear map
    \[
        T_\xi:\Lambda^2V\longrightarrow V_\xi.
    \]

    The decomposition
    \[
    \begin{aligned}
        \Lambda^3V^*
        ={}&
        \Lambda^3V_\xi^*
        \oplus
        (\Lambda^2V_\xi^*\otimes V_{\mathcal R}^*)\\
        &\oplus
        (V_\xi^*\otimes\Lambda^2V_{\mathcal R}^*)
        \oplus\Lambda^3V_{\mathcal R}^*
    \end{aligned}
    \]
    shows that $\alpha$ has three possibly nonzero
    components, since its restriction to
    $\Lambda^3V_{\mathcal R}$ vanishes.

    Define $T_\xi$ by the following conditions:
    for $x,y,z\in V_\xi$ and $r,r_1,r_2\in V_{\mathcal R}$,
    \[
    \begin{aligned}
        \omega_0(T_\xi(x,y),z)
        &=\frac13\alpha(x,y,z),\\
        \omega_0(T_\xi(r,x),z)
        &=\frac12\alpha(x,z,r),\\
        \omega_0(T_\xi(r_1,r_2),z)
        &=\alpha(r_1,r_2,z).
    \end{aligned}
    \]
    These equations uniquely determine the corresponding
    values of $T_\xi$, by nondegeneracy of
    $\omega_0|_{V_\xi}$. Extend them bilinearly and
    skew-symmetrically to all of $\Lambda^2V$.

    We verify that the first component of $\Phi(T_\xi)$
    equals $\alpha$.

    First, for $x,y,z\in V_\xi$,
    \[
    \begin{aligned}
        \mathfrak S_{x,y,z}
        \omega_0(T_\xi(x,y),z)
        &=
        \frac13\bigl(
        \alpha(x,y,z)+\alpha(y,z,x)
        +\alpha(z,x,y)\bigr)\\
        &=\alpha(x,y,z).
    \end{aligned}
    \]

    Next, for $x,y\in V_\xi$ and $r\in V_{\mathcal R}$,
    \[
    \begin{aligned}
        \mathfrak S_{x,y,r}\,
        \omega_0(T_\xi(x,y),r)
        &=
        \omega_0(T_\xi(x,y),r)
        +\omega_0(T_\xi(y,r),x)
        +\omega_0(T_\xi(r,x),y)\\
        &=0+\frac12\alpha(x,y,r)
        +\frac12\alpha(x,y,r)\\
        &=\alpha(x,y,r).
    \end{aligned}
    \]

    Finally, for $x\in V_\xi$ and
    $r_1,r_2\in V_{\mathcal R}$,
    \[
    \begin{aligned}
        \mathfrak S_{x,r_1,r_2}\,
        \omega_0(T_\xi(x,r_1),r_2)
        &=\omega_0(T_\xi(x,r_1),r_2)
        +\omega_0(T_\xi(r_1,r_2),x)
        +\omega_0(T_\xi(r_2,x),r_1)\\
        &=0+\alpha(r_1,r_2,x)+0\\
        &=\alpha(x,r_1,r_2).
    \end{aligned}
    \]
    When all three arguments belong to
    $V_{\mathcal R}$, both sides vanish.
    Therefore the first component of $\Phi(T_\xi)$
    is exactly $\alpha$.

    To realize the second component, let
    $r_1,\ldots,r_N$ be the basis of
    $V_{\mathcal R}$ dual to the model one-forms
    $\eta_1^0,\ldots,\eta_N^0$, and define
    \[
        T_{\mathcal R}(x,y)
        =
        \sum_{A=1}^N\beta_A(x,y)r_A.
    \]
    Then
    \[
        \eta_B^0(T_{\mathcal R}(x,y))
        =
        \beta_B(x,y).
    \]
    Furthermore, the first component of
    $\Phi(T_{\mathcal R})$ vanishes, since
    $T_{\mathcal R}$ takes values in
    $V_{\mathcal R}=\ker\omega_0$.

    Consequently, for
    $T=T_\xi+T_{\mathcal R}$, we obtain
    \[
        \Phi(T)=
        \bigl(\alpha,(\beta_A)_{A=1}^N\bigr).
    \]
    This proves the surjectivity of $\Phi$.

    \medskip
    \noindent\textbf{(c)}
    By (a), the induced linear map $\overline\Phi$ is well defined,
    and by (b) it is surjective.

    We now compare dimensions. Put $D=2n+N$.
    Since
    \[
        \dim\mathfrak g_{n,N}=n(2n+1),
    \]
    and, by Remark~\ref{rem:Gprolongation},
    \[
        \dim\mathfrak g_{n,N}^{(1)}
        =\binom{2n+2}{3},
    \]
    the dimension of the intrinsic torsion space is
    \[
    \begin{aligned}
        \dim H^{0,2}(\mathfrak g_{n,N})
        ={}&
        \frac12D^2(D-1)
        -Dn(2n+1)+\binom{2n+2}{3}.
    \end{aligned}
    \]
    On the other hand,
    \[
    \begin{aligned}
        \dim\left(
        \Lambda^3_0V^*
        \oplus(\Lambda^2V^*)^{\oplus N}
        \right)=
        \binom D3-\binom N3
        +N\binom D2.
    \end{aligned}
    \]
    A direct expansion, using $D=2n+N$, shows
    that these two dimensions coincide.
    Thus $\overline\Phi$ is an isomorphism.
    
    Moreover, the defining forms $\omega_0$ and
    $\eta_A^0$ are invariant under $G_{n,N}$.
    Hence $\Phi$ and the induced map
    $\overline\Phi$ are $G_{n,N}$-equivariant.

    \medskip
    \noindent\textbf{(d)}
    Let $\nabla$ be a $G_{n,N}$-connection.
    Since the defining forms are $G_{n,N}$-invariant,
    \[
        \nabla\omega=0,
        \qquad
        \nabla\eta_A=0.
    \]
    For the one-forms, the definition of torsion gives
    \[
    \begin{aligned}
        \dd\eta_A(X,Y)
        ={}&
        (\nabla_X\eta_A)(Y)
        -(\nabla_Y\eta_A)(X)+\eta_A(T^\nabla(X,Y)).
    \end{aligned}
    \]
    Hence
    \[
        \dd\eta_A(X,Y)
        =
        \eta_A(T^\nabla(X,Y)).
    \]

    Similarly, the exterior derivative of a two-form
    satisfies
    \[
    \begin{aligned}
        \dd\omega(X,Y,Z)
        ={}&
        \mathfrak S_{X,Y,Z}
        (\nabla_X\omega)(Y,Z)\\
        +&
        \mathfrak S_{X,Y,Z}
        \omega(T^\nabla(X,Y),Z).
    \end{aligned}
    \]
    Since $\nabla\omega=0$, we obtain
    \[
        \dd\omega(X,Y,Z)
        =
        \mathfrak S_{X,Y,Z}
        \omega(T^\nabla(X,Y),Z).
    \]
    This completes the proof.
\end{proof}

\begin{corollary}\label{cor:Gclasses}
    The cosymplectic-type structures considered in the
    following table, all defined by one two-form and a
    family of $N$ pointwise linearly independent one-forms
    satisfying the same algebraic nondegeneracy conditions,
    determine $G_{n,N}$-structures with
    \[
        G_{n,N}
        =
        \operatorname{Sp}(2n,\mathbb R)
        \times\{\operatorname{Id}_N\},
    \]
    embedded as in Theorem~\ref{thm:Ggroup}.

    Under the identification in
    Proposition~\ref{prop:Gtorsion}, their differential
    conditions are expressed as follows:
    \begin{center}
    \small
    \renewcommand{\arraystretch}{1.25}
    \begin{tabular}{@{}lll@{}}
    \hline
    Structure & Structure group & Intrinsic torsion\\
    \hline
    Almost cosymplectic of order $N$
    & $\operatorname{Sp}(2n,\mathbb R)\times\{\operatorname{Id}_N\}$
    & arbitrary\\

    Partially cosymplectic of order $N$
    & $\operatorname{Sp}(2n,\mathbb R)\times\{\operatorname{Id}_N\}$
    & $\dd\omega=0$\\

    $N$-cosymplectic
    & $\operatorname{Sp}(2n,\mathbb R)\times\{\operatorname{Id}_N\}$
    & $\dd\omega=0,\ \dd\eta_A=0$\\

    Uniform $q$-contact ($N=q$)
    & $\operatorname{Sp}(2n,\mathbb R)\times\{\operatorname{Id}_q\}$
    & $\dd\eta_A=\omega$\\

    Uniform $m$-co-$q$-contact ($N=m+q$)
    & $\operatorname{Sp}(2n,\mathbb R)\times\{\operatorname{Id}_{m+q}\}$
    & $\dd\tau_j=0,\ \dd\lambda_i=\omega$\\

    Cocontact ($m=q=1$)
    & $\operatorname{Sp}(2n,\mathbb R)\times\{\operatorname{Id}_2\}$
    & $\dd\tau=0,\ \dd\lambda=\omega$\\
    \hline
    \end{tabular}
    \end{center}
    In the last three cases, the condition $\dd\omega=0$
    follows automatically from $\dd^2\lambda_i=0$.
\end{corollary}

\begin{remark}\label{rem:torsion_Reebs}
    Proposition~\ref{prop:properties_Reebs} gives
    \[
        [R_A,R_B]
        =
        -\sum_{C=1}^N
        \dd\eta_C(R_A,R_B)R_C
    \]
    whenever $\dd\omega=0$.
    Thus the restrictions of the second component of
    the intrinsic torsion to
    $\Lambda^2\mathcal R$ determine the vertical
    component of the brackets of the Reeb vector fields.
\end{remark}

\begin{remark}\label{rem:Ncosymplectic_flat}
    For an $N$-cosymplectic structure, the intrinsic
    torsion vanishes because
    \[
        \dd\omega=0,\qquad \dd\eta_A=0.
    \]
    In this particular case, the associated
    $G_{n,N}$-structure is not only torsion-free
    but also locally equivalent to its standard
    constant model. Note that Theorem~\ref{thm:darboux}
    concerns the uniform case; for $N$-cosymplectic
    structures the Darboux theorem is the standard one
    for $k$-cosymplectic manifolds (see
    \cite{deLeonMerinoOubinaRodriguesSalgado1998,deLeonSalgadoVilarino2016}),
    and it can be obtained directly as follows. Since
    $\dd\eta_A=0$, locally $\eta_A=\dd x^A$. Since
    $\dd\omega=0$ and $\dd\eta_A=0$, the Reeb vector
    fields commute, and $\iota_{R_A}\omega=0$,
    $\mathcal L_{R_A}\omega=0$. Flowing out by the commuting
    $R_A$ from a level set of $(x^1,\ldots,x^N)$, we obtain
    local coordinates $(x^A,y^\mu)$ with $R_A=\partial/\partial x^A$.
    Then $\omega$ is basic, that is, a closed nondegenerate
    two-form in the variables $y^\mu$ alone, and the
    classical Darboux theorem gives coordinates
    $(q^a,p_a)$ with $\omega=\sum_a\dd q^a\wedge\dd p_a$ and
    $\eta_A=\dd x^A$.


    By Proposition~\ref{prop:Gtorsion}, for the group
    $G_{n,N}$ the vanishing of the intrinsic torsion is
    equivalent to the $N$-cosymplectic conditions
    $\dd\omega=0$, $\dd\eta_A=0$, and hence, by the argument
    above, it implies flatness. For general $G$-structures of
    infinite type, torsion-freeness need not imply flatness.
\end{remark}

\subsection{Uniform structures: constant intrinsic torsion and the local model}

Let
\[
    (M,\omega,\tau_1,\ldots,\tau_m,\lambda_1,\ldots,\lambda_q)
\]
be a uniform $m$-co-$q$-contact manifold, and put $N=m+q$.
For convenience, write
\[
    (\eta_1,\ldots,\eta_N)
    =
    (\tau_1,\ldots,\tau_m,\lambda_1,\ldots,\lambda_q).
\]
Then
\[
    \dd\eta_A=c_A\omega,
    \qquad
    c=(0_m,1_q)\in\mathbb R^N,
    \qquad
    \dd\omega=0.
\]

By Proposition~\ref{prop:Gtorsion}, the intrinsic torsion
of the associated $G_{n,N}$-structure is represented,
in adapted frames, by the fixed element
\[
    \overline\Phi^{-1}
    (0,c_1\omega_0,\ldots,c_N\omega_0)
    \in H^{0,2}(\mathfrak g_{n,N}).
\]
Here constancy refers to its components in adapted frames,
rather than to arbitrary local frames.

This observation motivates the following terminology.
We call a $G_{n,N}$-structure \emph{uniform of type $c$}
if its defining forms satisfy
\[
    \dd\omega=0,
    \qquad
    \dd\eta_A=c_A\omega,
    \qquad A=1,\ldots,N,
\]
for a fixed vector $c\in\mathbb R^N$.
The case $c=0$ gives the $N$-cosymplectic structures.
For the uniform $m$-co-$q$-contact structures considered
in this paper, the vector is $c=(0_m,1_q)$.

We next examine how these structures change under
constant linear transformations of the defining
one-forms. This will show that the splitting into
time forms and contact forms is not intrinsic to the
underlying $G_{n,N}$-structure.

\begin{proposition}\label{prop:Gregauging}
    Let $\mathsf T\in\operatorname{GL}(N,\mathbb R)$ and put
    \[
        g_{\mathsf T}
        =
        \operatorname{diag}(\operatorname{Id}_{2n},\mathsf T)
        \in\operatorname{GL}(V).
    \]
    Then $g_{\mathsf T}$ centralizes $G_{n,N}$.
    Consequently, if $P$ is a $G_{n,N}$-structure,
    then $P\cdot g_{\mathsf T}$ is again a
    $G_{n,N}$-structure.

    Under this transformation, the defining one-forms
    and the Reeb frame transform according to
    \[
        \eta'=\mathsf T^{-1}\eta,
        \qquad
        (R'_1,\ldots,R'_N)
        =
        (R_1,\ldots,R_N)\mathsf T.
    \]
    Moreover, a uniform structure of type $c$
    is transformed into a uniform structure of type
    $\mathsf T^{-1}c$.

    In particular, the following statements hold:
    \begin{enumerate}
        \item[(i)]
        Since $\operatorname{GL}(N,\mathbb R)$ acts
        transitively on $\mathbb R^N\setminus\{0\}$,
        every uniform structure of nonzero type $c$
        can be transformed into one of type $e_N$.
        In particular, for $c=(0_m,1_q)$ with $q\geq1$,
        the resulting coframe can be chosen as
        \[
        \begin{aligned}
            (&\tau_1,\ldots,\tau_m,
            \lambda_2-\lambda_1,\ldots,
            \lambda_q-\lambda_1,\lambda_1).
        \end{aligned}
        \]
        Thus every uniform $m$-co-$q$-contact structure
        is obtained, up to constant regauging, from a
        uniform $(N-1)$-co-$1$-contact structure.
        This is the same change of one-forms used in
        Section~\ref{sec:hamiltonian}.

        \item[(ii)]
        The vector field
        \[
            R_c:=\sum_{A=1}^N c_AR_A
            =
            \sum_{i=1}^q R_i
        \]
        is invariant under regauging. In particular,
        it is the negative of the vector field $\mathcal E$
        defining the Jacobi structure in
        Proposition~\ref{prop:jacobi_structure}.

        \item[(iii)]
        The constant linear combinations
        \[
            \eta_b=\sum_{A=1}^N b_A\eta_A,
            \qquad b\in\mathbb R^N,
        \]
        are closed if and only if $b\cdot c=0$.
        They form an $(N-1)$-dimensional vector space
        when $c\neq0$. Their common kernel is
        \[
            \mathcal F
            =
            \xi\oplus\langle R_c\rangle
            =
            \xi\oplus
            \left\langle\sum_{i=1}^qR_i\right\rangle.
        \]
        In particular, $\mathcal F$ is an integrable
        distribution of rank $2n+1$, independent of
        the choice of regauging.
    \end{enumerate}
\end{proposition}

\begin{proof}
    Since
    \[
        g_{\mathsf T}
        =
        \begin{pmatrix}
            \operatorname{Id}_{2n}&0\\
            0&\mathsf T
        \end{pmatrix}
    \]
    and every element of $G_{n,N}$ has the form
    \[
        \begin{pmatrix}
            A&0\\
            0&\operatorname{Id}_N
        \end{pmatrix},
        \qquad
        A\in\operatorname{Sp}(2n,\mathbb R),
    \]
    the two matrices commute. Hence $g_{\mathsf T}$
    centralizes $G_{n,N}$, and right multiplication
    by $g_{\mathsf T}$ preserves the $G_{n,N}$-reduction.

    To determine the transformation of the defining
    forms, let $u'=u\circ g_{\mathsf T}$.
    The coframe of $u'$ is
    \[
        (u')^{-1}=g_{\mathsf T}^{-1}\circ u^{-1}.
    \]
    Therefore
    \[
        \eta'=\mathsf T^{-1}\eta.
    \]
    Similarly, if $r_A$ denotes the standard basis
    of $V_{\mathcal R}$, then
    \[
        u'(r_B)=\sum_{A=1}^N R_A\mathsf T_{AB},
    \]
    which gives
    \[
        (R'_1,\ldots,R'_N)
        =(R_1,\ldots,R_N)\mathsf T.
    \]

    Since $\mathsf T$ is constant,
    \[
        \dd\eta'
        =
        \mathsf T^{-1}\dd\eta
        =
        (\mathsf T^{-1}c)\omega.
    \]
    Thus the transformed structure has type
    $\mathsf T^{-1}c$.

    \medskip
    \noindent\textbf{(i)}
    If $c\neq0$, the transitivity of
    $\operatorname{GL}(N,\mathbb R)$ on nonzero vectors
    allows us to choose $\mathsf T$ such that
    $\mathsf T^{-1}c=e_N$.
    For the particular vector $c=(0_m,1_q)$,
    the displayed coframe is obtained by taking the
    first $N-1$ rows of $\mathsf T^{-1}$ to be
    \[
        e_1^T,\ldots,e_m^T,
        \ e_{m+2}^T-e_{m+1}^T,\ldots,
        e_{m+q}^T-e_{m+1}^T,
    \]
    and the last row to be $e_{m+1}^T$.
    The resulting matrix is invertible and sends
    $c$ to $e_N$.

    The first $N-1$ transformed one-forms are closed,
    while the last one has exterior derivative $\omega$.
    This is precisely the uniform
    $(N-1)$-co-$1$-contact condition.

    \medskip
    \noindent\textbf{(ii)}
    Using the transformation laws,
    \[
    \begin{aligned}
        R'_{\mathsf T^{-1}c}
        &=
        \sum_{B=1}^N
        (\mathsf T^{-1}c)_B R'_B\\
        &=
        \sum_{A,B=1}^N
        (\mathsf T^{-1}c)_B R_A\mathsf T_{AB}\\
        &=
        \sum_{A=1}^N c_AR_A
        =
        R_c.
    \end{aligned}
    \]
    Hence $R_c$ is invariant under regauging.

    \medskip
    \noindent\textbf{(iii)}
    For a constant vector $b\in\mathbb R^N$,
    \[
        \dd\eta_b
        =
        \sum_{A=1}^N b_A\,\dd\eta_A
        =
        (b\cdot c)\omega.
    \]
    Since $\omega$ is nowhere zero, $\eta_b$ is closed
    if and only if $b\cdot c=0$.
    Thus the space of such combinations has dimension
    $N-1$.

    Let $v\in TM$. The condition that $v$ belongs
    to the common kernel of all these closed
    combinations is
    \[
        b\cdot(\eta_A(v))_{A=1}^N=0
        \qquad\text{for every }b\in c^\perp.
    \]
    Equivalently,
    \[
        (\eta_A(v))_{A=1}^N\in\langle c\rangle.
    \]
    Using the decomposition
    $TM=\xi\oplus\mathcal R$, we conclude that
    \[
        v\in\xi\oplus\langle R_c\rangle.
    \]
    Hence the common kernel is precisely $\mathcal F$.

    Finally, $\mathcal F$ is the common kernel of
    $N-1$ pointwise independent closed one-forms.
    The Frobenius theorem therefore implies that
    $\mathcal F$ is integrable. Its rank is
    $(2n+N)-(N-1)=2n+1$.
\end{proof}

The preceding proposition identifies a distribution
that is intrinsic to the uniform structure, independently
of the splitting into time and contact forms.
We now compare it with the larger invariant distribution
that appears in the Hamiltonian reduction.

\begin{remark}\label{rem:Gfoliations}
    Recall the distribution
    \[
        \mathcal K
        =
        \bigcap_{i=2}^q\ker(\lambda_i-\lambda_1)
        =
        \xi\oplus
        \langle R_{\tau_1},\ldots,R_{\tau_m},R_c\rangle
    \]
    from Proposition~\ref{Pro5}, where
    $R_c=\sum_{i=1}^qR_i=-\mathcal E$ is the vector field of
    Proposition~\ref{prop:Gregauging}(ii).
    It has rank $2n+m+1$ and depends on the chosen
    splitting $N=m+q$, since this splitting specifies
    which closed one-forms are regarded as time forms.

    In contrast, the distribution
    \[
        \mathcal F
        =
        \xi\oplus\langle R_c\rangle
        \subset\mathcal K
    \]
    has rank $2n+1$ and is invariant under constant
    regauging. It is also the characteristic distribution
    of the Jacobi structure considered in
    Section~\ref{subsec:Gjacobi}.

    Each leaf of $\mathcal F$ is a contact manifold.
    Indeed, $R_c$ is tangent to $\mathcal F$ and satisfies
    \[
        \lambda_1(R_c)=1,
        \qquad
        \iota_{R_c}\omega=0.
    \]
    Moreover, $\omega|_\xi$ is nondegenerate.
    Therefore
    \[
        \left.
        \lambda_1\wedge(\dd\lambda_1)^n
        \right|_{\mathcal F}
        \neq0.
    \]
    Thus the restriction of $\lambda_1$ defines a
    contact form on every leaf of $\mathcal F$.

    The Hamiltonian vector field $X_H$ is always tangent
    to $\mathcal K$, since
    \[
        (\lambda_i-\lambda_1)(X_H)=0.
    \]
    Furthermore, because
    \[
        \tau_j(X_H)=a_j,
        \qquad
        \lambda_i(X_H)=-H,
    \]
    it is tangent to $\mathcal F$ if and only if
    \[
        a_1=\cdots=a_m=0.
    \]
    Consequently, $\mathcal F$ is the regauging-invariant
    contact foliation, whereas $\mathcal K$ is the
    invariant foliation selected by the prescribed
    Hamiltonian time evolution.
\end{remark}

We next identify the local homogeneous model corresponding
to the constant intrinsic torsion of a uniform structure.
The structure equations suggest a two-step nilpotent
Lie algebra whose center contains all the Reeb directions
and whose derived algebra is generated by the distinguished
combination $R_c$.

\begin{theorem}\label{thm:Glocalmodel}
    Let $\mathbf N_{n,N}$ be the simply connected Lie group
    whose Lie algebra has basis
    \[
        X_1,\ldots,X_n,\quad
        Y_1,\ldots,Y_n,\quad
        Z_1,\ldots,Z_N,
    \]
    with the only nonzero brackets
    \[
        [X_a,Y_b]
        =
        -\delta_{ab}\sum_{A=1}^N c_AZ_A,
        \qquad
        c=(0_m,1_q),
        \quad q\geq1.
    \]
    Then
    \[
        \mathbf N_{n,N}
        \cong
        H_{2n+1}\times\mathbb R^{N-1},
    \]
    where $H_{2n+1}$ is the $(2n+1)$-dimensional
    Heisenberg group.

    The left-invariant frame
    $(X_a,Y_a,Z_A)$ determines a left-invariant
    uniform $m$-co-$q$-contact
    $G_{n,N}$-structure.
    Moreover, every uniform
    $m$-co-$q$-contact $G_{n,N}$-structure
    is locally isomorphic to this model.
\end{theorem}

\begin{proof}
    We first construct the group explicitly.
    On
    \[
        \mathbb R^m\times\mathbb R^n
        \times\mathbb R^n\times\mathbb R^q,
    \]
    with coordinates $(t,\xr,p,s)$ (in this proof we denote
    the position coordinates by $x^a$ instead of $q^a$, to avoid
    confusion with the integer $q$), define
    \[
    \begin{aligned}
        &(t,\xr,p,s)\cdot(t',\xr',p',s')\\
        &\quad=
        \left(
            t+t',\,
            \xr+\xr',\,
            p+p',\,
            s+s'+p\cdot \xr'
        \right),
    \end{aligned}
    \]
    where
    \[
        p\cdot \xr'=\sum_{a=1}^n p_a\xr'^a.
    \]
    The bilinearity of $(p,\xr')\mapsto p\cdot \xr'$
    guarantees associativity. The identity is the
    origin, and inverses are obtained by solving
    the group product with the origin. Thus this
    defines a simply connected Lie group.

    We show that the one-forms
    \[
        \tau_j=\dd t_j,\qquad
        \lambda_i=\dd s_i-\sum_{a=1}^n p_a\,\dd \xr^a
    \]
    are left invariant.
    Left translation by $(t_0,\xr_0,p_0,s_0)$
    gives
    \[
    \begin{aligned}
        t&\longmapsto t_0+t,\\
        \xr&\longmapsto \xr_0+\xr,\\
        p&\longmapsto p_0+p,\\
        s_i&\longmapsto s_{0i}+s_i+p_0\cdot \xr.
    \end{aligned}
    \]
    Consequently,
    \[
    \begin{aligned}
        L_{(t_0,\xr_0,p_0,s_0)}^*\lambda_i
        &=
        \dd s_i+\sum_a p_{0a}\,\dd \xr^a
        -\sum_a(p_{0a}+p_a)\,\dd \xr^a\\
        &=\dd s_i-\sum_a p_a\,\dd \xr^a\\
        &=\lambda_i.
    \end{aligned}
    \]
    Similarly,
    \[
        L_{(t_0,\xr_0,p_0,s_0)}^*\tau_j=\tau_j.
    \]
    Hence the two families of one-forms are left invariant.
    Their common exterior derivative is
    \[
        \dd \lambda_i
        =
        \sum_{a=1}^n \dd \xr^a\wedge \dd p_a
        =:\omega,
        \qquad
        \dd\tau_j=0.
    \]
    The two-form $\omega$ is also left invariant.

    The dual left-invariant frame is
    \[
    \begin{aligned}
        X_a
        &=
        \frac{\partial}{\partial \xr^a}
        +p_a\sum_{i=1}^q
        \frac{\partial}{\partial s_i},\\
        Y_a
        &=
        \frac{\partial}{\partial p_a},\\
        Z_A
        &=
        \begin{cases}
            \displaystyle\frac{\partial}{\partial t_A},
            &1\leq A\leq m,\\[6pt]
            \displaystyle\frac{\partial}{\partial s_{A-m}},
            &m+1\leq A\leq m+q.
        \end{cases}
    \end{aligned}
    \]
    A direct calculation gives
    \[
        [X_a,Y_b]
        =
        -\delta_{ab}\sum_{i=1}^q
        \frac{\partial}{\partial s_i}
        =
        -\delta_{ab}\sum_{A=1}^N c_AZ_A.
    \]
    All other brackets vanish.

    Thus the derived algebra is the one-dimensional
    central subspace generated by
    \[
        \sum_{A=1}^N c_AZ_A
        =
        \sum_{i=1}^q\frac{\partial}{\partial s_i}.
    \]
    The remaining $N-1$ central directions are abelian
    factors. Hence
    \[
        \mathbf N_{n,N}
        \cong H_{2n+1}\times\mathbb R^{N-1}.
    \]

    Finally, the displayed left-invariant forms satisfy
    \[
        \dd\tau_j=0,\qquad
        \dd\lambda_i=\omega,\qquad
        \dd\omega=0.
    \]
    Their algebraic nondegeneracy follows from the
    nondegeneracy of $\omega$ on the span of the
    $X_a,Y_a$ directions and the duality of the
    auxiliary one-forms with the $Z_A$ directions.
    They therefore define a uniform
    $m$-co-$q$-contact $G_{n,N}$-structure.

    By Theorem~\ref{thm:darboux}, every uniform
    $m$-co-$q$-contact structure admits local Darboux
    coordinates in which its defining forms have
    exactly the expressions above (with $q^a$ in place
    of $x^a$). The resulting
    coordinate map is consequently a local
    isomorphism with the left-invariant model.
    This proves the theorem.
\end{proof}

\begin{remark}\label{rem:uniformLocalHomogeneity}
    The preceding theorem shows that every uniform
    $m$-co-$q$-contact structure is locally homogeneous
    and locally equivalent to the left-invariant
    structure on
    $H_{2n+1}\times\mathbb R^{N-1}$.
    Its intrinsic torsion is the fixed algebraic
    element corresponding to
    \[
        \bigl(0,c_1\omega_0,\ldots,c_N\omega_0\bigr).
    \]
    The local homogeneity, however, follows from the
    Darboux theorem and the resulting local model,
    not merely from the constancy of intrinsic torsion.

    In the special case $c=0$, the corresponding
    $N$-cosymplectic structures have vanishing
    intrinsic torsion and are locally equivalent
    to the standard constant model on
    $\mathbb R^{2n+N}$ (Remark~\ref{rem:Ncosymplectic_flat}).
    Thus the uniform and $N$-cosymplectic cases
    correspond, respectively, to the Heisenberg-type
    and abelian local models.

    Finally, the commutativity of all the Reeb vector
    fields in the uniform case reflects the fact that
    the vectors $Z_A$ are central in the nilpotent
    Lie algebra above.

    The model also provides compact examples. The integer
    points $\mathbf N_{n,N}(\mathbb Z)$ of the group constructed in the proof of
    Theorem~\ref{thm:Glocalmodel} form a lattice, since
    $p\cdot \xr'\in\mathbb Z$ for integer $p,\xr'$ (notation of the proof of Theorem~\ref{thm:Glocalmodel}). As the forms
    $\tau_j$, $\lambda_i$, and $\omega$ are left invariant, they
    descend to the compact nilmanifold
    $\mathbf N_{n,N}(\mathbb Z)\backslash\mathbf N_{n,N}$, which is therefore a
    compact uniform $m$-co-$q$-contact manifold. On it the closed
    forms $\tau_j=\dd t_j$ and, for $q\geq2$,
    $\lambda_i-\lambda_1=\dd(s_i-s_1)$ are not exact, since $t_j$
    and $s_i-s_1$ only descend as circle-valued functions. For
    $m=0$ this is consistent with the fibration over
    $\mathbb T^{q-1}$ of \cite[Thm.~2.37]{finamore2024contact}.
\end{remark}

\subsection{The contravariant description: bivector and Jacobi structure}
\label{subsec:Gjacobi}

Let $\Lambda$ be the bivector field of an almost cosymplectic
structure of order $N$ (Definition~\ref{def:bivector}). At each
point, $\Lambda$ is the nondegenerate bivector on $\xi$ dual to
$\omega|_\xi$, and in adapted frames it takes the model value
$\Lambda_0=\sum_af_a\wedge e_a$, a nondegenerate element of
$\wedge^2V_\xi$.

\begin{proposition}\label{prop:Gjacobi}
    \begin{enumerate}
        \item[(a)] $\Stab(\Lambda_0,r_1,\ldots,r_N)=G_{n,N}$.
        Hence the pair $(\Lambda;R_1,\ldots,R_N)$ defines
        exactly the same $G_{n,N}$-structure as
        $(\omega;\eta_1,\ldots,\eta_N)$, in agreement with
        Proposition~\ref{prop:dualvectorspace}.

        \item[(b)] Consider the Jacobi pair $(\Lambda,\mathcal E)$ of
        a uniform $m$-co-$q$-contact structure, where
        $\mathcal E=-\sum_{i=1}^qR_i$. Its linear model is
        $(\Lambda_0,e_0)$ with $e_0=-\sum_{A=1}^Nc_Ar_A$, and
        \[
            G_{\mathrm{Jac}}=\Stab(\Lambda_0,e_0)
            =\left\{
            \begin{pmatrix}B&C\\0&D\end{pmatrix}
            \;\middle|\;
            \begin{array}{l}
            B\in\Sp(2n,\mathbb R),\ D\in\GL(N,\mathbb R),\\
            De_0=e_0,\ Ce_0=0
            \end{array}\right\},
        \]
        which has dimension $n(2n+1)+N(N-1)+2n(N-1)$. For
        $N=1$ (the contact case) $G_{\mathrm{Jac}}=G_{n,1}$,
        while for $N\geq2$ it is strictly larger than
        $G_{n,N}$.
    \end{enumerate}
\end{proposition}

\begin{proof}
    (a) If $a_*\Lambda_0=\Lambda_0$, then $a$ maps
    $\operatorname{im}\Lambda_0^\sharp=V_\xi$ onto itself, and
    $a|_{V_\xi}$ preserves the nondegenerate bivector
    $\Lambda_0$, i.e., $a|_{V_\xi}\in\Sp(2n,\mathbb R)$. Fixing
    the $r_A$ forces $a|_{V_{\mathcal R}}=\Id_N$.
    (b) As in (a), $a(V_\xi)=V_\xi$ and
    $a|_{V_\xi}\in\Sp(2n,\mathbb R)$, but $\Lambda_0$ imposes no
    condition on $a|_{V_{\mathcal R}}$, which can be any map
    $r\mapsto Cr+Dr$ with $C\colon V_{\mathcal R}\to V_\xi$ and
    $D$ invertible. Fixing $e_0$ gives $Ce_0=0$ and $De_0=e_0$.
\end{proof}

\begin{remark}
    Part (b) shows that, for $N\geq2$, the Jacobi structure
    forgets part of the geometry: it only sees $\xi$,
    $\omega|_\xi$ and the single direction $\mathcal E$, and not the
    individual forms $\tau_j$ and $\lambda_i$. Its
    characteristic distribution
    $\sharp_\Lambda(T^*M)+\langle \mathcal E\rangle
    =\xi\oplus\langle \mathcal E\rangle=\mathcal F$ has rank
    $2n+1<\dim M$, so the Jacobi structure is not transitive;
    its leaves are the contact leaves of the
    regauging-invariant foliation of
    Proposition~\ref{prop:Gregauging}(iii). In Darboux
    coordinates, these leaves are
    $\{t=\text{const},\ s_i-s_1=\text{const}\}$.
\end{remark}

\subsection{\texorpdfstring{$q$}{q}-general structures}

Recall that a $q$-general structure
(Definition~\ref{def:qgeneral}) consists of one-forms
$\lambda_1,\ldots,\lambda_q$, two-forms
$\Omega_1,\ldots,\Omega_n$ with $\ker\Omega_j=\mathcal R$, $\xi=\bigcap_{k=1}^q\ker \lambda_k$ and
$\Omega_j|_\xi$ nondegenerate, and the splitting
$TM=\mathcal R\oplus\xi$.

\begin{proposition}\label{prop:Gqgeneral}
    \begin{enumerate}
        \item[(a)] In general, a $q$-general structure is
        \emph{not} a $G$-structure: the pointwise linear type
        of the family $(\Omega_1|_\xi,\ldots,\Omega_n|_\xi)$
        has continuous invariants, for instance the
        eigenvalues of the $\Omega_1$-self-adjoint
        endomorphisms $S_j=(\Omega_1|_\xi)^{-1}\circ\Omega_j|_\xi$,
        which may vary from point to point.

        \item[(b)] If all the $\Omega_j$ coincide, which is
        the case associated with an almost cosymplectic
        structure (Remark~\ref{rem:qgeneral_almost_cosymplectic}),
        the structure group is
        $G_{n,q}=\Sp(2n,\mathbb R)\times\{\Id_q\}$.

        \item[(c)] More generally, assume that the structure is
        of \emph{constant diagonal type}, i.e., there are local
        frames in which
        $\Omega_j=\sum_{a=1}^nc_{ja}\,e^a\wedge f^a$ for a fixed
        real matrix $(c_{ja})$ with no zero column (automatic by nondegeneracy). Group the
        indices $a$ into classes $I_1,\ldots,I_\ell$ of mutually
        proportional columns, with $|I_k|=n_k$. Then the
        structure group is
        \[
            \bigl(\Sp(2n_1,\mathbb R)\times\cdots\times
            \Sp(2n_\ell,\mathbb R)\bigr)\times\{\Id_q\}.
        \]
        In particular, for a generic constant matrix $c$
        (pairwise non-proportional columns) it is
        $\SL(2,\mathbb R)^n\times\{\Id_q\}$.
    \end{enumerate}
\end{proposition}

\begin{proof}
    (a) For $n=1$ there is a single $2$-form and the question
    does not arise. Already for $n=2$, the endomorphism $S_2$ has (doubly
    degenerate) eigenvalues, which are pointwise invariants
    under $\GL$. These invariants can indeed vary: on
    $M=\mathbb R^{4}\times\mathbb R^q$ with coordinates
    $(x^1,y^1,x^2,y^2,s)$, take
    $\lambda_i=\dd s_i$, $\Omega_1=\dd x^1\wedge\dd y^1+\dd x^2\wedge\dd y^2$
    and $\Omega_2=e^{x^1}\dd x^1\wedge\dd y^1+\dd x^2\wedge\dd y^2$.
    Then $S_2$ has eigenvalues $e^{x^1}$ and $1$, so no
    frame can bring $(\Omega_1,\Omega_2)$ simultaneously to
    a fixed linear model near points with different
    values of $x^1$. (b) is Theorem~\ref{thm:Ggroup}.
    (c) As in the proof of Theorem~\ref{thm:Ggroup}, every
    element $a$ of the stabilizer preserves $V_{\mathcal R}$
    (the common kernel of the $\Omega_j$) and $V_\xi$ (the
    common kernel of the one-forms), and fixes the Reeb frame.
    Its restriction $B$ to $V_\xi$ preserves every $\Omega_j$.
    After replacing $\Omega_1$ by a generic linear combination,
    which does not change the stabilizer, we may assume that
    $c_{1a}\neq0$ for all $a$. Then $B$ commutes with every
    $S_j$, whose joint eigenspaces are
    $U_k=\bigoplus_{a\in I_k}\langle e_a,f_a\rangle$. Hence
    $B=\bigoplus_kB_k$ with
    $B_k\in\Sp(U_k,\Omega_1|_{U_k})$; on $U_k$ every $\Omega_j$
    is a multiple of $\Omega_1$, so it is automatically
    preserved.
\end{proof}

\subsection[\texorpdfstring{$k$}{k}-contact, \texorpdfstring{$k$}{k}-cocontact, and generalized \texorpdfstring{$(m,k)$}{(m,k)}-cocontact structures]{$k$-contact, $k$-cocontact, and generalized\\ $(m,k)$-cocontact structures}

These structures (Section~\ref{subsec:generalized_cocontact}) are defined by rank
conditions on kernels, and in general they are not of constant
linear type: the two-forms $\dd\eta^\alpha|_{\ker\boldsymbol\eta}$
can be in many non-equivalent relative positions. Two linear
types are relevant.

\medskip
\noindent\textbf{(1) The uniform type.} Here $\dim M=2n+k$
(respectively $2n+m+k$) and all the $\dd\eta^\alpha$ coincide.
This is the uniform $k$-contact (respectively uniform
$m$-co-$k$-contact) case, with structure group
$\Sp(2n,\mathbb R)\times\{\Id_k\}$ (respectively
$\Sp(2n,\mathbb R)\times\{\Id_{m+k}\}$); see
Proposition~\ref{prop:uniform_generalized_cocontact} and
Corollary~\ref{cor:uniform_kcontact}.

\medskip
\noindent\textbf{(2) The standard (field-theoretic) type.}
Here $\dim M=n+nk+k$ for $k$-contact structures, $n+nk+2k$ for
$k$-cocontact structures and $m+n+nk+k$ for generalized
$(m,k)$-cocontact structures, with Darboux model
\[
    \eta^\alpha=\dd s^\alpha-\sum_ip^\alpha_i\,\dd q^i,
    \qquad
    \tau^j=\dd t^j;
\]
see \cite{Gaset,Lucas,Rivas1}, and \cite{deLeonMulticontact2023} for the related multicontact formulation. On
$V_D=\mathbb R^n\oplus(\mathbb R^n)^k$, with coordinates
$(q^i,p_i^\alpha)$, the model consists of the $k$-symplectic
(polysymplectic) forms
$\omega^\alpha=\sum_i\dd q^i\wedge\dd p_i^\alpha$; the same linear
model underlies $k$-cosymplectic geometry
\cite{deLeonMerinoOubinaRodriguesSalgado1998,deLeonSalgadoVilarino2016}.

\begin{proposition}\label{prop:Gksymplectic}
    Let $k\geq2$. The stabilizer of
    $(\omega^1,\ldots,\omega^k)$ in $\GL(V_D)$ is the
    \emph{$k$-symplectic group}
    \[
        \Sp_k(n)=\left\{
        \begin{pmatrix}
        A&0&\cdots&0\\
        C_1&A^{-T}&&\\
        \vdots&&\ddots&\\
        C_k&&&A^{-T}
        \end{pmatrix}
        \;\middle|\;
        A\in\GL(n,\mathbb R),\
        A^TC_\alpha\in\Sym(n)\right\},
    \]
    of dimension $n^2+k\,\frac{n(n+1)}2$
    \cite{Awane1992,deLeonMendezSalgado1988a,deLeonMendezSalgado1988b}.
    Consequently, the structure groups of the standard types
    are
    \begin{gather*}
        k\text{-contact: }\Sp_k(n)\times\{\Id_k\},
        \qquad
        k\text{-cocontact: }\Sp_k(n)\times\{\Id_{2k}\},\\
        \text{generalized }(m,k)\text{-cocontact: }
        \Sp_k(n)\times\{\Id_{m+k}\}.
    \end{gather*}
\end{proposition}

\begin{proof}
    Write $V^\beta=\langle\pder{}{p^\beta_i}\rangle$. Since, in $V_D$,
    $\ker\omega^\alpha=\bigoplus_{\gamma\neq\alpha}V^\gamma$ and
    $k\geq2$, the subspaces
    $V^\beta=\bigcap_{\alpha\neq\beta}\ker\omega^\alpha$ are
    intrinsic, so every element of the stabilizer preserves
    each $V^\beta$ and is block lower triangular, with diagonal
    blocks $(A,B_1,\ldots,B_k)$. The condition
    $\omega^\alpha(a\,\pder{}q,a\,\pder{}{p^\alpha})
    =\omega^\alpha(\pder{}q,\pder{}{p^\alpha})$ gives
    $A^TB_\alpha=\Id$, and
    $\omega^\alpha(a\,\pder{}{q^i},a\,\pder{}{q^j})=0$ gives
    the symmetry of $A^TC_\alpha$. The Reeb frames are fixed as
    in the proof of Theorem~\ref{thm:Ggroup}.
\end{proof}

\begin{remark}\label{rem:Guniform_vs_standard}
    Proposition~\ref{prop:uniform_generalized_cocontact} and
    Corollary~\ref{cor:uniform_kcontact} embed uniform
    structures into the world of $k$-contact and $k$-cocontact
    structures. The $G$-structure viewpoint makes the
    difference sharp: for $k\geq2$, the uniform type and the
    standard type are \emph{different linear types}. They have
    horizontal parts of different dimensions, $2n$ versus
    $n(k+1)$, and non-isomorphic structure groups,
    $\Sp(2n,\mathbb R)$ versus $\Sp_k(n)$, the latter being
    non-reductive and preserving a polarization of rank $nk$.
    The two strata meet only for $k=1$, where $\Sp_1(n)$ has to
    be replaced by $\Sp(2n,\mathbb R)$ and both notions reduce
    to contact or cocontact (respectively uniform
    $m$-co-$1$-contact) geometry.
\end{remark}

\subsection{Summary}

The results of this section are collected in
Table~\ref{tab:Gstructures}.

\begingroup
\small
\setlength{\tabcolsep}{4pt}
\renewcommand{\arraystretch}{1.3}
\begin{longtable}{@{}
    >{\raggedright\arraybackslash}p{0.27\textwidth}
    >{\raggedright\arraybackslash}p{0.33\textwidth}
    >{\raggedright\arraybackslash}p{0.34\textwidth}
    @{}}
\caption{The structures of the paper as $G$-structures.}
\label{tab:Gstructures}\\
\hline
\textbf{Structure} & \textbf{Structure group}
& \textbf{Comments}\\
\hline
\endfirsthead
\hline
\textbf{Structure} & \textbf{Structure group}
& \textbf{Comments}\\
\hline
\endhead
\hline
\endlastfoot
Almost cosymplectic of order $N$
& $\Sp(2n,\mathbb R)\times\{\Id_N\}\subset\GL(2n+N,\mathbb R)$
& intrinsic torsion $\leftrightarrow(\dd\omega,\dd\eta_A)$\\
Partially cosymplectic of order $N$
& same
& torsion condition $\dd\omega=0$\\
$N$-cosymplectic
& same
& torsion-free and flat\\
Uniform $q$-contact
& $\Sp(2n,\mathbb R)\times\{\Id_q\}$
& constant torsion; model $H_{2n+1}\times\mathbb R^{q-1}$\\
Uniform $m$-co-$q$-contact
& $\Sp(2n,\mathbb R)\times\{\Id_{m+q}\}$
& constant torsion; model $H_{2n+1}\times\mathbb R^{m+q-1}$;
$\GL(m+q,\mathbb R)$ relates all types $c\neq0$; $\{T:Tc=c\}$ preserves the class\\
Cocontact ($m=q=1$)
& $\Sp(2n,\mathbb R)\times\{\Id_2\}$
& model $H_{2n+1}\times\mathbb R$\\
Compatible metric reduction
& $\Un(n)\times\{\Id_N\}$
& metric $f$-structures with complemented frames\\
Bivector and Reeb frame $(\Lambda,R_A)$
& $\Sp(2n,\mathbb R)\times\{\Id_N\}$
& equivalent to $(\omega,\eta_A)$\\
Jacobi pair $(\Lambda,\mathcal E)$
& $\begin{psmallmatrix}B&C\\0&D\end{psmallmatrix}$ with
$B\in\Sp(2n,\mathbb R)$, $De_0=e_0$, $Ce_0=0$
& larger for $N\geq2$; the leaves of
$\mathcal F=\xi\oplus\langle \mathcal E\rangle$ are contact\\
$q$-general
& not a $G$-structure in general;
$\prod_k\Sp(2n_k,\mathbb R)\times\{\Id_q\}$ in constant
diagonal type
& $\Sp(2n,\mathbb R)\times\{\Id_q\}$ when all $\Omega_j$
coincide\\
$k$-contact (standard type)
& $\Sp_k(n)\times\{\Id_k\}$
& $k$-symplectic group; different stratum from the uniform
type for $k\geq2$\\
$k$-cocontact (standard type)
& $\Sp_k(n)\times\{\Id_{2k}\}$
& idem\\
Generalized $(m,k)$-cocontact (standard type)
& $\Sp_k(n)\times\{\Id_{m+k}\}$
& idem\\
\hline
\end{longtable}
\endgroup

\section*{Acknowledgements}

M.~de León acknowledges financial support from the Spanish Ministry of Science, Innovation and Universities under grant PID2022-137909NB-C21 and the Severo Ochoa Program for Centers of Excellence in R\&D (CEX2023-001347-S). M.~de León also gratefully acknowledges partial support from the National Natural Science Foundation of China (NSFC, Grant No.~W2541005), the Guangdong Provincial Key Laboratory of Mathematical and Neural Dynamical Systems (Grant No.~2024B1212010004), and a Distinguished Visiting Professorship at Great Bay University, China. J.~Bajo received the support of a fellowship from ``La Caixa'' Foundation (ID 100010434) with code LCF/BQ/PFA25/\linebreak 11000023. X.~Zhao acknowledges financial support from the National Natural Science Foundation of China (NSFC) under grant 12401234.

\bigskip

\noindent {\bf Authors' contributions:} All authors contributed to the study conception and design. The manuscript was written and revised by all authors. All authors read and approved the final version.

\bigskip

\noindent {\bf Competing Interests:} The authors have no competing interests to declare. 

\bigskip

\noindent {\bf AI disclosure:} Generative AI tools were used to assist with the
literature review, the drafting and checking of parts of the text and
computations, and language editing. The authors have verified all content and
take full responsibility for the paper.

\bibliographystyle{plain}
\bibliography{bibliography}

\end{document}